\documentclass[reprint,twocolumn,aps,prb,superscriptaddress]{revtex4-2}
\usepackage[T1]{fontenc}
\usepackage[utf8]{inputenc}
\usepackage{lmodern}
\usepackage{graphicx}
\usepackage{amsmath}
\usepackage{xcolor}
\usepackage{float}
\usepackage{siunitx}
\usepackage{hyperref}
\usepackage{braket}
\usepackage{amssymb,amsmath,amsthm, array}
\usepackage{mdframed}
\usepackage{systeme,mathtools}
\usepackage{yfonts}
\usepackage{comment}
\usepackage{bm}

\DeclareUnicodeCharacter{0301}{-}

\begin{document}
\renewcommand{\vec}[1]{\mathbf{#1}}
\newcommand{\ii}{\mathrm{i}}
\def\ya#1{{\color{orange}{#1}}}

\title{Entanglement and quantum synchronization in chiral antiferromagnets}

\author{M. Wanic}
\affiliation{Department of Physics and Medical Engineering, Rzesz\'ow University of Technology, 35-959 Rzesz\'ow, Poland}

\author{W. Rudziński}
\affiliation{Faculty of Physics and Astronomy, Adam Mickiewicz University in Poznań,  ul. Uniwersytetu Poznańskiego 2, 61-614 Poznań, Poland}

\author{C. Jasiukiewicz}
\affiliation{Department of Physics and Medical Engineering, Rzesz\'ow University of Technology, 35-959 Rzesz\'ow, Poland}

\author{A. Ernst}

\affiliation{Max Planck Institute of Microstructure Physics, 06120 Halle (Saale), Germany}

\affiliation{Institute for Theoretical Physics, Johannes Kepler University, Altenberger Stra\ss e 69, 4040 Linz, Austria}

\author{Z. Toklikishvili}
\affiliation{Faculty of Exact and Natural Sciences, Tbilisi State University, Chavchavadze av.3, 0128 Tbilisi, Georgia}



\author{Xi-guang Wang}
\affiliation{School of Physics and Electronics, Central South University, Changsha 410083, China}

\author{J. Berakdar}
\affiliation{
Institut f\"ur Physik, Martin-Luther-Universit\"at Halle-Wittenberg, D-06099 Halle, Germany}

\author{M. Trybus}
\affiliation{Department of Physics and Medical Engineering, Rzesz\'ow University of Technology, 35-959 Rzesz\'ow, Poland}

\author{L. Chotorlishvili}
\affiliation{Department of Physics and Medical Engineering, Rzesz\'ow University of Technology, 35-959 Rzesz\'ow, Poland}

\date{\today}

\begin{abstract}
We develop a Gaussian open-system description of magnon--magnon and magnon--photon correlations in a chiral antiferromagnetic bilayer coupled linearly to quantized resonant cavity modes. In contrast to uniform-mode cavity magnonics, we retain finite-wave-vector magnons whose propagation is nonreciprocal because of broken inversion symmetry and the Dzyaloshinskii--Moriya interaction (DMI). The analytical calculations employ a van der Waals antiferromagnet parameter set, whereas micromagnetic simulations of a synthetic antiferromagnet demonstrate the corresponding nonreciprocal dispersion and realistic excitation of finite- $\bm k$ modes in the GHz regime which can be excited in the whole selected magnetic layer via microwave field or excite locally through nano-antenna. The linear Zeeman interaction considered here describes resonant single-photon--single-magnon conversion. By solving the complete multimode Langevin problem and reducing the resulting covariance matrix, we show that DMI makes the correlations direction selective and strongly modifies their wave-vector dependence. For the van der Waals parameter set, finite-wave-vector magnon pairs retain steady-state entanglement up to a higher critical temperature than the strict uniform mode.  The uniform-mode entanglement survives over a finite low-temperature interval but is more rapidly suppressed by thermal noise. We showed that the synchronization diagnostic can remain appreciable in regions where the logarithmic negativity vanishes.  This shows that the two quantities depend on different combinations of covariance-matrix elements; it does not imply residual entanglement or, by itself, certify a nonclassical resource. The formalism is applicable to van der Waals and synthetic antiferromagnets at their respective material, cavity, and temperature scales.
\end{abstract}

\maketitle

\section{introduction}

The enhanced interest in high-speed, low-power technologies has led to intensive research on antiferromagnetic materials, especially on bilayer synthetic antiferromagnets (SAF) \cite{PhysRevB.105.184405, PhysRevB.110.094430, PhysRevB.109.054416,fernandez2019symmetry, PhysRevB.109.134437, PhysRevB.105.094436,bhukta2024homochiral,duine2018synthetic,han2019long,PhysRevB.94.064406,jungwirth2016antiferromagnetic,legrand2020room,PhysRevB.83.224429,yan2020electric} and van der Waals (vdW) antiferromagnets
\cite{rahman2021recent,afanasiev2021controlling,hu2020van,zhang2019magnetism,zhang2019magnetism,PhysRevB.102.075124,
wang2021spin,PhysRevLett.122.107202,sivadas2018stacking,PhysRevLett.125.247201}. 
A prototype synthetic SAF consists of two ferromagnetic layers, e.g., Co, Fe, NiFe (the standard metallic SAFs used in spintronics: CoFeB/Ru/CoFeB) separated by a thin, non-magnetic metallic spacer (e.g., Ru, Ir, Cr). The non-magnetic metallic spacer mediates an interlayer exchange coupling, i.e., Ruderman-Kittel-Kasuya-Yosida (RKKY) interaction, that can be tuned from ferromagnetic to antiferromagnetic depending on the spacer's thickness. The vdW antiferromagnets are typically formed by stacking two monolayers of a 2D magnetic material held together by weak van der Waals forces. The effective gap distance is rather small, e.g., 0.3nm for CrI$_3$, with intralayer exchange $J_1$ -2 to -3 meV, interlayer exchange +0.2 to +0.7 meV  leading to the strong coupling and higher magnon frequencies of the THz range and timescale of picosecond (ps) order. Our interest here concerns the case when the interlayer exchange coupling $J_2$  is antiferromagnetic. The magnon frequency and timescale of the problem can be defined via the formula: $f\approx(\gamma/2\pi )(2|J_2|/M_st_\text{FM})$, where $\gamma$ is the gyromagnetic ratio (about 28GHz/T), $M_s$ is the saturation magnetization of one FM layer, $t_\text{FM}$ is the thickness of one FM layer. This leads to the THz time scale for vdW antiferromagnets. In turn,
the standard SAFs (e.g., CoFeB/Ru) --15-30GHz and nanosecond time scale, high-frequency SAF (e.g., Co/Ir, with perpendicular magnetic anisotropy) -- 50 – 300 GHz and still nanosecond time scale. SAFs possess natural advantages, such as a switching frequency up to 300 GHz, compensated spin angular momentum, and negligible stray fields \cite{qaiumzadeh2017spin,cheng2018giant,hals2011phenomenology,
jungwirth2016antiferromagnetic,khymyn2016transformation,gomonay2018spin,gomonay2010spin,
rezende2016diffusive,
PhysRevB.95.014434,takashima2018nonreciprocal,seki2015thermal,wu2016antiferromagnetic,
lin2016enhancement,lin2016enhancement,PhysRevLett.124.053602}. 
Properties of antiferromagnetic materials  are useful from both fundamental and device perspectives.  The compensation of the magnetic moments suppresses stray fields in antiferromagnets, while the interlayer exchange and the DMI provide electrical, structural, and materials-based control of the mode frequencies and propagation direction.  Spatially separated layers and counterpropagating finite-$\bm k$ modes also provide natural subsystem labels for local excitation and detection.  Possible applications include frequency conversion between magnetic and electromagnetic excitations, direction-selective routing of quantum correlations, and the distribution of correlated propagating modes between spatially separated nodes.  The purpose of the present work is to establish the underlying covariance structure and its dependence on wave vector, DMI, and temperature; a complete device-level transduction protocol we postpone for future works. Here, we are mainly interested in vdW AFMs in the context of the interaction of an electromagnetic wave with a magnetic material, specifically enhanced magnon-photon interactions. In addition, we do micromagnetic simulations and consider SAF material to analyze layer-resolved excitations in SAF through the applied microwave and layer-resolved local excitations through a nano-antenna, which is a realistic and physically accurate approach. The formalism we develop for vdW AFMs can be extended to SAF systems with structurally similar Hamiltonians, i.e., Hamiltonians including structurally identical interaction terms. Cavity magnonics has a plethora of fundamental and technological goals \cite{PhysRevLett.111.127003, PhysRevLett.113.083603, PhysRevLett.113.156401, PhysRevB.91.104410, PhysRevResearch.3.013277}. 
Using microwave spectroscopy techniques, a strong interaction between magnons and resonant photons was detected in a yttrium iron garnet (YIG) sphere \cite{PhysRevB.93.144420}. Microwave photons provide a better frequency match with magnons and a large momentum mismatch. Photons provide a better momentum match with finite-momentum magnons. In different regimes of the magnon-photon coupling strength, systematic measurements of spin pumping have been performed \cite{PhysRevB.94.054433}. Optical manipulation of a magnon-photon hybrid system has been studied in \cite{PhysRevLett.118.107205}. During the last decade, the effort has been concentrated on the ferrimagnetic YIG coupled to microwave and optical cavities \cite{PhysRevB.93.174427,hidki2023enhanced, PhysRevB.109.L041301, PhysRevA.108.063704}. Recent research is focused mainly on antiferromagnetic cavity magnonics and antiferromagnetic magnon pairs \cite{PhysRevB.111.014416}.

In ferromagnetic cavity magnonic systems, the relevant photons are typically microwave cavity photons with a frequency order of $\omega_\text{ph}\approx 20$GHz. They have small wave vectors inside the magnetic material $\textbf{k}_{\text{ph}}\approx10^3\text{m}^{-1}$ as compared to wave vectors of the exchange magnons in FM materials: $\omega_\text{FM}(\textbf{k}_{\text{FM}})\approx 100$GHz, and $\textbf{k}_{\text{FM}}\approx 10^8\text{m}^{-1}$. 
The  Kittel mode, i.e., $\textbf{k}_\text{FM}=0$, $\omega_\text{FM}(0)\approx 10$GHz, has no spatial phase variation. However, in antiferromagnets (AFM), and particularly in SAFs, even the lowest mode involves out-of-phase precession of the two sublattices. The magnetic order parameter is the Néel vector. Therefore, coupling to light or microwaves involves gradients in the Néel order and non-uniform magnetization precession.  Finite-momentum magnons in a vdW bi-layered antiferromagnet have wave vectors $\textbf{k}_\text{AFM}\sim10^{6}$--$10^{8}\,\mathrm{m^{-1}}$, which are of comparable order of magnitude to optical photon wave vectors in solids $\textbf{k}_\text{opt}\approx 10^7\text{m}^{-1}$, thereby substantially reducing the momentum mismatch compared to microwave--ferromagnet systems.

\begin{figure}[hbt!]
\centering
\includegraphics[width=\columnwidth]{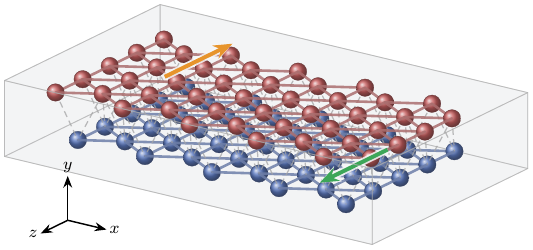}
\caption{The structural schematic plot of the prototype vdW antiferromagnetic material, i.e., antiferromagnetically coupled two ferromagnetic monolayers. Ground state spin orientation of the bottom layer is assumed along the $\textbf{z}$-axis (the green arrow) while that of the top layer is along $-\textbf{z}$ axis (the yellow arrow).}
    \label{Fig:1}
\end{figure}

In the present work we mainly consider materials characterized by THz range magnon excitation frequencies (prototype materials are vdW bi-layered antiferromagnets) see Fig.\ref{Fig:1}. The interaction studied below is the linear magnetic-dipole (Zeeman) coupling between a quantized resonant electromagnetic mode and the spin system.  It is the standard interaction for microwave cavity magnonics and can, in principle, also describe a quantized THz resonator whose frequency is resonant with a THz magnon mode. The vdW and synthetic-antiferromagnet realizations also operate at different absolute energy and temperature scales. The quantum-correlation plots below use the vdW parameter set stated explicitly in Sec.~V.  A SAF realization has the same quadratic Hamiltonian structure but requires its own cavity frequency, coupling, linewidths, and bath temperature.  A formal rescaling gives identical dimensionless dynamics only if all frequency scales, including $\omega_c$, $G$, and the damping rates, are rescaled together with the magnetic parameters and $k_BT$.  We therefore do not interpret the vdW plots as room-temperature predictions for synthetic antiferromagnets; the latter require lower temperatures for the corresponding microwave quantum regime. We consider SAFs for micromagnetic calculations and demonstrate the layer resolved non-reciprocal dispersion relations for magnons excited locally, through micrtowave and nano-anttena.

We note that the proposed formalism is applicable to both types of materials under microwave-frequency driving and under cavity photons and electromagnetic waves. Due to the importance of non-uniform magnetization precession for antiferromagnetic systems, we focus on the finite-$\textbf{k}$ coupling. Considering non-uniform magnon modes hybridized with the cavity-confined electromagnetic modes is important for exploiting the unique features of magnon band structures in vdW AFMs. Those features can be very beneficial for exploring entanglement between travelling magnons and photons; e.g., non-reciprocal (due to DMI) spin waves can entangle differently with photons, and the propagation direction may substantially impact entanglement properties. On the other hand, such a program may encounter the technical and mathematical difficulties that we plan to overcome in the current work. AFMs are actually better suited than ferromagnets for nonzero-$\textbf{k}$ magnon–photon entanglement, both conceptually and practically, and there are several arguments for that: AFM magnons involve two sublattices. Therefore, magnon–photon entanglement can simultaneously involve different sorts of entanglement, such as intra- and inter-layer magnon-magnon entanglements and magnon-photon entanglements; $\pm \textbf{k}$ mode pairing, AFM Hamiltonians contain $\hat a_\mathbf{k}\hat a_{-\mathbf{k}}$ terms, and the long-distance entanglement between particles propagating in opposite directions. All these factors motivate us to go ahead for novel and more involved formulation of the magnon-photon entanglement problem. In this paper, we consider the magnon-magnon and magnon-photon entanglement in a chiral antiferromagnetic bilayer system with broken inversion symmetry. The lack of inversion symmetry leads to the antisymmetric exchange coupling, also known as the Dzyaloshinskii–Moriya interaction (DMI). It is well known that DMI causes a Doppler-like effect in the dispersion relation of left- and right-propagating magnons, i.e., it leads to nonreciprocal spin-wave propagation. We show that DMI in a layered antiferromagnetic system has a significant impact on magnon-magnon and magnon-photon entanglement. Besides, we will study quantum synchronization of magnetic modes. 
The structural schematic plot of the prototype vdW antiferromagnetic material 
is shown in Fig.\ref{Fig:1}. An important property of these materials is the ability to tune DMI with external forces, e.g., strain or a vertical electric field induced by a gate voltage. This material is placed in a cavity to enhance the magnon-photon coupling. 

Our central result is that finite-wave-vector in chiral vdWs AFMs support robust and relatively large steady-state entanglement of travelling magnons and photons at finite temperature, while entanglement in the case of the zero-wave-vector magnons is much smaller. Besides, we calculated layer-resolved magnon entanglement for the magnons in the top and bottom layers and showed that its values depend on the direction of magnon propagation. This behaviour has no counterpart in uniform-mode cavity magnonics. We also discovered an important difference between quantum synchronization and logarithmic negativity when used as measures of quantum correlations. In particular, at finite temperature, quantum synchronization of magnons of different layers is finite for the $\bm k=0$ case, whereas entanglement is zero. Paper is organized as follows: In section \textbf{II}, we consider analytic results for magnetic vdW materials. In sections \textbf{III} and \textbf{IV}, we consider the formalism of the multimode magnon-photon entanglement and synchronization based on two different approaches: the approach based on tracing extra modes from the covariance matrix, referred to in what follows as the "$V$-case", and the second method based on the elimination of interaction terms from the Hamiltonian referred to in what follows as the "$A$-case". The critical difference is that the $A$-case calculates interaction-resolved entanglement, i.e., magnon-magnon and magnon-photon entanglements originating from the particular interaction terms when other interaction terms are neglected. In sections \textbf{V} and \textbf{VI} we present results for entanglement, synchronization, and critical temperatures (the maximal temperature when entanglement is still non-zero), for different sorts of entanglement between selected modes. In section \textbf{VII} we consider a micromagnetic realization in the GHz regime relevant to SAF. The common physics with vdW AFMs is the finite-$\bm{k}$, DMI-induced non-reciprocal bilayer magnon structure. We present non-reciprocal magnon dispersion relations obtained in SAF for an excited locally layer-resolved magnon spectrum. In section \textbf{VIII}, we conclude the work. The technical details are presented in the appendix.

\section{Model}

Density-functional calculations have been crucial for moving bilayer AFMs
from a phenomenological description to materials design. First-principles work quantified the interlayer exchange, magnetic anisotropy, spin stiffness, and Dzyaloshinskii--Moriya interaction on the same footing \cite{PhysRevB.98.144427}. The key result is not only that these quantities are interface dominated, but that composition and layer number can move the system between ferromagnetic, ferrimagnetic, and synthetic-antiferromagnetic regimes. Among intrinsic vdW antiferromagnets, FePS$_3$ remains a benchmark because it demonstrated that true two-dimensional antiferromagnetic order can be observed without a net magnetic moment. Raman measurements detected zone-folded phonons associated with antiferromagnetic ordering all the way down to the monolayer, consistent with Ising-like order in the 2D limit \cite{lee2016ising}. On the theory side, DFT+$U$ calculations for single-layer FePS$_3$ recover the zigzag antiferromagnetic ground state and show that orbital ordering is accompanied by an Fe--Fe bond disproportionation of about 0.14~\AA, emphasizing that the magnetism is entangled with local lattice distortions and electronic correlations rather than being a purely Heisenberg local-moment problem \cite{PhysRevB.107.024401}. CrI$_3$ illustrates a different and subtler form of vdW antiferromagnetism. Each CrI$_3$ layer is ferromagnetic, but the interlayer alignment in the bilayer can be antiferromagnetic. Electron-tunneling experiments on atomically thin barriers revealed a field-driven metamagnetic transition and large resistance changes, providing one of the clearest transport signatures of layered antiferromagnetism in a 2D crystal \cite{klein2018probing}. For GHz vdW antiferromagnets with meV exchange energies the time scale of the problem corresponds to picosecond dynamics.

The system we consider includes the photonic cavity and a narrow stripe of the antiferromagnetic bilayer inside the cavity. Hamiltonian of the whole system studied here consists of three terms:  (i) Hamiltonian describing the microwave electromagnetic field (photons) associated with the cavity, $\hat H_{\text{ph}}$, (ii) Hamiltonian of the layered antiferromagnetic system,  $\hat H_{\text{AF}}$, and (iii) the interaction term, $\hat V$, standing for coupling between the cavity photons and spin waves \cite{ PhysRevLett.124.053602,PhysRevB.101.014419,yuan2017magnon}:
\begin{eqnarray}\label{totalzero}
\hat H=\hat H_{\text{ph}} +\hat H_{\text{AF}}+\hat V.
\end{eqnarray}
The general forms of the Hamiltonians describing the electromagnetic field in the cavity and the interaction terms read: 
\begin{eqnarray}\label{field part}
&&\hat H_{\text{ph}}=\frac{1}{2}\int\left(\varepsilon_0\textbf{E}_f^2+\frac{1}{\mu_0}\textbf{B}_f^2\right)dxdydz,\nonumber\\
&&\hat V=-\sum\limits_{\alpha,i} \hat{\mathbf{S}}_{\alpha\, i}\cdot \mathbf{H}_f.
\end{eqnarray}
Here $\hat{\mathbf{S}}_{\alpha\, i}$ is the spin on-site $i$ of the $\alpha=T,B$ layers, $\textbf{E}_f$ and $\textbf{B}_f$ stand for the electric field and magnetic induction of the electromagnetic field, $\textbf{H}_f$ is the corresponding  magnetic field, $\varepsilon_{0}$  is the vacuum permittivity and $\mu_{0}$ is the vacuum permeability.

\subsection{Magnons}

In general, the bilayer can be described by the following spin Hamiltonian:
\begin{eqnarray}\label{magneticzero}
&&\hat H_{\text{AF}}= \hat H_{\text{B}}+\hat H_{\text{T}}+\hat H_{\text{\rm int}},
\end{eqnarray}
where $\hat H_{\text{B}}$ and $\hat H_{\text{T}}$ represent the bottom and top monolayers, respectively, while $H_{\rm int}$ describes the coupling between the two (B and T) monolayers. 
The relevant system is a bilayer of two ferrmagnetic monolayers coupled antiferromagnatically. We assume that both monolayers possess trigonal ($D_{3h}$) structural symmetry in the $H$ configuration \cite{rudzinski2024spin}. The wave vector is taken along the high-symmetry in-plane direction perpendicular to the ground-state N\'eel vector (the $\hat{\bm x}$ axis), for which the intralayer DMI contribution is maximal.  We assume a zero external constant magnetic field, as we consider a strictly antiferromagnetic state when DMI vanishes.  The model Hamiltonian $\hat H_{\text{AF}}$ includes intralayer and interlayer exchange  interactions, Dzyaloshinskii term, and the magnetic anisotropy. Description of this Hamiltonian  and  of the relevant parameters have been presented and discussed in detail in Ref~\cite{rudzinski2024spin}. As shown there, upon the Holstein-Primakoff transformation followed by the Fourier transformation, this Hamiltonian can be written in the linearized form as~\cite{rudzinski2024spin}:
\begin{equation}
   \hat H_{\rm AF}=\sum_{k\in{\rm BZ}}\hat h_k,
\end{equation}
with
\begin{eqnarray}\label{magneticthird}
&& \hat h_k={}\sum_{\alpha=T,B}A_k^{\alpha}\hat a_{k,\alpha}^{\dagger}\hat a_{k,\alpha}+\nonumber\\
&&  \left[B_k\hat a_{-k,T}\hat a_{k,B}+C\sum_{\alpha=T,B}\hat a_{k,\alpha}\hat a_{-k,\alpha}+{\rm H.c.}\right]. 
\end{eqnarray}
Here, $k\in{\rm BZ}$ means summation over the full-Brillouin-zone, $a_{k,\alpha}^\dag$  ($a_{k,\alpha}$) are the bosonic  creation (annihilation) operators, while the coefficients in case of hexagonal ferromagnetic monolayers read \cite{rudzinski2024spin}: $A_{k}^{B/T}$, $B_{k}$ and $C$  are given by the following formulas: $A_{k}^{B/T}=S\big[2J_1\big(\gamma_k-6\big)+6J_2+\frac{D_y}{2}+D_z\pm 4\sqrt{3}d_{||}\gamma_{k}^{DM}\big]$, $B_{k}=2{\eta}^*_{k}J_2S$, and $C=-\frac{D_yS}{4}$. The signs $+$ ($-$) in the formula for $A_{k}^{B/T}$ corresponds to the bottom (top) layers, respectively. Here,  $J_1$ is the ferromagnetic exchange coupling of magnetic atoms in each monolayer, $J_1<0$, while $J_2$ is the antiferromagnetic exchange parameter, $J_2>0$. For the sake of convenience, hereafter, in what follows, all interaction constants are quantified either in energy units, or in frequency units if Planck constant $\hbar=1$. Note, here $J_1$ and $J_2$ are defined in this way, that negative $J_1$ corresponds to ferromagnetic coupling while positive $J_2$ to antiferromagnetic one. The easy-plane and in-plane easy-axis anisotropy constants, $D_y$ and $D_z$, are both defined as positive, as well. 
The equilibrium N\'eel vector is parallel to $\bm e_z$.  Throughout the analytical part we take the one-dimensional cut $k_z=0$ and $\bm k=k\bm e_x$, i.e., propagation in the layer plane and perpendicular to the N\'eel vector. In turn, the structure factors $\gamma_k$,  $\gamma_{k}^{DM}$ and $\eta_k$ are defined  as follows~\cite{rudzinski2024spin}:
 $\gamma_k=2\bigg(1+2\cos \left(\frac{\sqrt{3}}{2}ka\right) \bigg)$, $\gamma_{k}^{DM}=\sin\bigg(\frac{\sqrt{3}}{2}ka\bigg)$, and $\eta_{k} =\exp \bigg(i\frac{ka}{\sqrt{3}}\bigg)+2\exp \biggl(-i\frac{ka}{2\sqrt{3}}\bigg)$.
Here $a=3.59$~\AA{} is the in-plane lattice constant used in the numerical calculations. From the expressions of  $\gamma_k$,  $\gamma_{k}^{DM}$, it is clear that  $\gamma_k=\gamma_{-k}$ while $\gamma^{DM}_k=-\gamma^{DM}_{-k}$. This fact is related to the broken inversion symmetry due to the DMI term and leads to non-reciprocal magnon dispersion relations \cite{PhysRevB.94.104410,PhysRevB.106.014417}
$\omega_\textbf{k}\neq\omega_{-\textbf{k}}$. Accordingly, it eventually also influences the entanglement of magnons propagating in opposite directions. 

To get the exact spin-wave eigenmodes, one can diagonalize the Hamiltonian given by Eq.(\ref{magneticthird})  with Bogoliubov's transformation~\cite{PhysRevB.96.020411}: $(\hat a_{\textbf{k}, T}, \hat a_{\textbf{k}, B}, \hat a^\dag_{-\textbf{k}, T}, \hat a^\dag_{-\textbf{k}, B} )^T=\textbf{F}(\hat\Theta_{\textbf{k}, T}, \hat\Theta_{\textbf{k}, B}, \hat\Theta^\dag_{-\textbf{k}, T}, \hat\Theta^\dag_{-\textbf{k}, B} )^T$, where the explicit form of the matrix $\textbf{F}$ is given in the Appendix A.  As a result, the magnetic subsystems become diagonal: 
\begin{eqnarray}\label{magnon-photon-explicit-5}
\hat H_{AF}=\sum\limits_{\textbf{k},\mu=\pm}\omega_{\textbf{k},\mu}\hat \Theta^\dag_{\textbf{k},\mu}\hat\Theta_{\textbf{k},\mu},
\end{eqnarray}
with the following spin wave eigen-modes, distinguished with  the index $\mu =+$  (for the upper mode) and $\mu =-$ (for the lower mode) respectively, and with the corresponding energies~\cite{rudzinski2024spin}
\begin{eqnarray}\label{magneticfourth}
&&\omega_{k,\mu} = \frac{1}{\sqrt{2}}\bigg{\{}(A_{k}^B)^2+(A_{k}^T)^2-2|B_{k}|^2-8C^2\nonumber\\
&& {\pm} \bigg{\{}(A_{k}^B-A_{k}^T)^2\Big[(A_{k}^B+A_{k}^T)^2-4|B_{k}|^2\Big]\nonumber\\
&&+64C^2|B_{k}|^2\bigg{\}}^{\frac{1}{2}}\bigg{\}}^{\frac{1}{2}}.
\end{eqnarray}

The operators $\widehat a_{k,T}$ and $\widehat a_{k,B}$ correspond to layer-resolved Holstein--Primakoff bosons.  They describe spin-wave amplitudes localized in the top and bottom magnetic layers, respectively, but they are not the normal-mode quasiparticles of the coupled bilayer.  The latter are the Bogoliubov operators
$\widehat\Theta_{k,\mu}$ ($\mu=\pm$), which are superpositions of layer modes and of their
particle--hole partners.  In the strict normal-mode terminology, the $\widehat\Theta_{k,\mu}$ excitations are the magnons of the coupled system.  Below we use ``layer magnon mode'' for the $\widehat a_{k,\alpha}$ basis and ``Bogoliubov magnon'' for $\widehat\Theta_{k,\mu}$. The entanglement partition is nevertheless defined in the layer basis because the two layers
are spatially separated and can, in principle, be excited and detected selectively.  Thus the
top and bottom layers define operationally meaningful local subsystems. The Hamiltonian given by Eq.(\ref{magneticthird}) will be used in the following to calculate the magnon-magnon and also magnon-photon entanglement. To do this, we formulate first the corresponding term describing the magnon-photon interaction.

\subsection{Magnon-photon coupling}

Our objective is to study the role of the DMI term in the magnon-photon entanglement. 
Bearing in mind the main features of the spin-wave spectrum in the system under consideration, especially the fact that the DMI is most pronounced for spin waves propagating perpendicularly to the ground-state spin orientation (i.e., along the axis $x$ in Fig.\ref{Fig:1}), we consider photons propagating in the same direction.  We assume an electromagnetic field propagating in the layer plane, which is normal to the spin orientation in the ground state. The electromagnetic waves are linearly polarized, with the magnetic field oriented perpendicularly to the layer plane (along the axis $y$) and the electric field lying in the layer ($x,z$) plane. The photon system is described as
\begin{eqnarray}\label{photon}
\hat H_{ph}=\sum\limits_{\textbf{q}}\hbar\omega_{\textbf{q}}\hat c^\dag_{\textbf{q}}\hat c_{\textbf{q}}
\end{eqnarray}
where  $\textbf{q}$ is the photon wavevector, $\hbar\omega_{\textbf{q}}$ is the photon energy, $\hbar\omega_{\textbf{q}}=c|q|$ with $c$ denoting the speed of light, while $\hat c^\dag_{\mathbf{q}}$ and $\hat c_{\mathbf{q}}$ are the photon creation and annihilation operators. Taking into account Refs~\cite{PhysRevB.101.014419,scully1997quantum},  
from Eq.(\ref{field part}) we obtain the magnon-photon coupling in the form   
\begin{eqnarray}\label{magnon-photon-explicit}
&&\hat V=G \sum\limits_\textbf{k}(\hat c_{\textbf{k}}-\hat c^\dag_{-\textbf{k}})(a_{-k,T}-a_{k,T}^\dag )
\nonumber\\
&&+G \sum\limits_\textbf{k}(\hat c_{\textbf{k}}-\hat c^\dag_{-\textbf{k}})(a_{k,B}^\dag -a_{-k,B}).
\end{eqnarray}
The mode-dependent magnon--photon coupling can be written as
\begin{eqnarray} 
G_{qk}=G_{q}^{(0)}\,\mathcal{O}_{qk},\qquad G_{q}^{(0)}=g\mu_{\mathrm B}
\sqrt{\frac{\mu_{0}\hbar\omega_{q}S_{\mathrm{eff}}}
           {4V_{\mathrm c}}},
\label{eq:Gqk}
\end{eqnarray}
where $V_{\mathrm c}$ is the cavity-mode volume and $S_{\mathrm{eff}}$ is the effective collective spin participating in the magnon mode, $g$ is the Lande factor, $\mu_B$ denotes the Bohr magneton, $\mu_0$ stands for the vacuum magnetic permeability. In finite magnetic samples embedded in cavities, translational invariance is broken, and the magnon–photon interaction is governed by spatial overlap integrals rather than strict momentum conservation, as is standard in cavity magnonics \cite{PhysRevLett.113.156401,PhysRevLett.111.127003,PhysRevB.93.144420}. The dimensionless spatial-overlap factor is defined as
\begin{eqnarray} 
\mathcal{O}_{qk}=\frac{\displaystyle\int_{V_{\mathrm m}}d^{3}r\,\bm h_{q}(\bm r)\cdot\bm\phi_{k}(\bm r)}{\displaystyle\left[\int_{V_{\mathrm c}}d^{3}r\,|\bm h_{q}(\bm r)|^{2}\right]^{1/2}
\left[\int_{V_{\mathrm m}}d^{3}r\,|\bm\phi_{k}(\bm r)|^{2}\right]^{1/2}}.
\label{eq:overlap}
\end{eqnarray}
Here, $\bm h_q(\bm r)$ and $\bm\phi_k(\bm r)$ are the
cavity-field and magnon mode functions, respectively. With this
normalization, $|\mathcal{O}_{qk}|\leq 1$. In the numerical calculations, we focus on a restricted range of wave vectors and approximate the mode-dependent coupling by a constant 
$G_{qk}\simeq G=0.1|J_1|$, where $J_1$ is the ferromagnetic exchange coupling of magnetic
atoms in each monolayer. Thus, the momentum dependence shown in the figures originates
primarily from the nonreciprocal magnon spectrum, while the weak
variation of the spatial-overlap factor over the selected interval
is neglected. This picture is consistent with the localized microwave excitation used in section \textbf{VII}.

\section{Entanglement of bosonic modes}

To study magnon entanglement in SAF we exploit logarithmic negativity \cite{PhysRevLett.84.2726,adesso2007entanglement,PhysRevLett.121.203601,PhysRevA.65.032314,PhysRevLett.95.090503,PhysRevB.107.115126,wanic2025entanglement}. We introduce the input noise operators $\hat c_{in}(t)$ and 
$\hat a_{\textbf{k},A}^{in}(t)$, $\hat a_{\textbf{k},B}^{in}(t)$, $\hat a_{\textbf{-k},A}^{in}(t)$, $\hat a_{\textbf{-k},B}^{in}(t)$. To describe finite temperature effects. To obtain a set of quantum Langevin equations, we add noise operators and damping terms $\gamma_{c/m}$, $m\equiv B,T$ to the Heisenberg equations  of motion:
\begin{eqnarray}\label{MF equations11}
&&\dot{\hat c}_{\sigma \textbf{k}}=-i[\hat c_{\sigma \textbf{k}},\hat H]-\gamma_c\hat c_{\sigma \textbf{k}}
+\sqrt{2\gamma_c}\,\hat c^{\rm in}_{\sigma \textbf{k}},
\end{eqnarray}
where $\sigma=\pm$ defines the propagation direction and
\begin{eqnarray}\label{MF equations}
&& \dot{\hat a}_{\sigma \textbf{k},\alpha}=-i[\hat a_{\sigma \textbf{k},\alpha},\hat H]-\gamma_m\hat a_{\sigma \textbf{k},\alpha}+\\
&&\sqrt{2\gamma_m}\,\hat a^{\rm in}_{\sigma \textbf{k},\alpha},\nonumber
\end{eqnarray}
with $\alpha=T,B$ corresponding to the top and bottom layers respectively. The correlation function for the  input noise operators read \cite{PhysRevLett.121.203601}: 
\begin{eqnarray}\label{correelation functions}
&&\big\langle \hat c^{\rm in}_{\sigma \textbf{k}}(t)\hat c^{{\rm in},\dagger}_{\sigma' \textbf{k}'}(t')\big\rangle=\big[N_c(\omega^c_{\sigma\textbf{k}})+1\big]\delta_{\sigma\sigma'}\delta_{\textbf{k}\textbf{k}'}\delta(t-t'),\nonumber\\
&&\big\langle \hat c^{{\rm in},\dagger}_{\sigma \textbf{k}}(t)\hat c^{\rm in}_{\sigma' \textbf{k}'}(t')\big\rangle=N_c(\omega^c_{\sigma \textbf{k}})\delta_{\sigma\sigma'}\delta_{\textbf{k}\textbf{k}'}\delta(t-t'),
\end{eqnarray}
\begin{eqnarray}\label{correelation functions 1}
&&\big\langle \hat a^{\rm in}_{\sigma \textbf{k},\alpha}(t)\hat a^{{\rm in},\dagger}_{\sigma' \textbf{k}', \alpha} (t')\big\rangle=\big[N_m(A_{\sigma\bf{k}}^{\alpha})+1\big]\delta_{\sigma\sigma'}\delta_{\textbf{k}\textbf{k}'}\delta(t-t'),\nonumber\\
&&\big\langle \hat a^{{\rm in},\dagger}_{\sigma \textbf{k}, \alpha}(t)\hat a^{\rm in}_{\sigma' \textbf{k}', \alpha}(t')\big\rangle=N_m(A_{\sigma\bf{k}}^{\alpha})\delta_{\sigma\sigma'}\delta_{\textbf{k}\textbf{k}'}\delta(t-t'),
\end{eqnarray}
where the distribution functions are given by 
\begin{eqnarray}\label{correelation functions 2 }
&&N_c(\omega^c_{\sigma\textbf{k}})=[\exp[(\hbar\omega^c_{\sigma\textbf{k}}/k_BT)]-1]^{-1},\\
&&N_m(A_{\sigma\bf{k}}^{\alpha})=[\exp[(A_{\sigma\bf{k}}^{\alpha}/k_BT)]-1]^{-1}.\nonumber
\end{eqnarray}
$k_B$ is the Boltzmann constant and $T$ is the temperature.
We employ a local Markovian-bath description in the layer-mode basis. Accordingly, the Bose factors entering the magnon diffusion coefficients are evaluated at the local transition energies used in the Langevin model. The resulting $V_{\mathrm{ss}}$ is the stationary covariance matrix of the driven--dissipative system. In Eqs.~(\ref{MF equations})--(\ref{correelation functions 2 }), the same phenomenological magnon amplitude-decay rate $\gamma_m$ is assigned to all layer and propagation-direction modes. This common-rate approximation is used to isolate the effects of DMI-induced frequency nonreciprocity from those of additional dissipative asymmetries. It is a modeling assumption, not imposed by symmetry. A more general description may include mode-dependent decay rates, including different rates for counterpropagating modes. The results presented below should therefore be understood in the context of this common-rate approximation.
The Gilbert parameter $\alpha_{\rm G}$ may be regarded as a local material parameter. We note that as compared to previous works, e.g. \cite{PhysRevB.101.014419}, we are not using mean field approximation for the magnetic anisotropy fields. The Heisenberg--Langevin equations Eqs.(\ref{MF equations11})-(\ref{correelation functions 2 }) can be solved exactly within the quadratic spin-wave approximation. This approximation is obtained by truncating the Holstein--Primakoff expansion at second order and therefore neglects magnon--magnon interactions beyond quadratic order, which is justified at sufficiently low excitation densities. Within this approximation, we retain the complete quadratic anisotropy contribution, including the anomalous terms $C\hat{a}_{k,\alpha}\hat{a}_{-k,\alpha}+\mathrm{H.c.}$, rather than replacing these terms by a static contribution to the mode frequency. To quantify the steady-state magnon entanglement, we introduce and exploit the ansatz \cite{PhysRevB.101.014419,PhysRevLett.121.203601}  the following variables $(x_{T,B}^\pm, p_{T,B}^\pm, x_c, p_c)$ and the vectors:
\begin{eqnarray}\label{classical oneplues}
&& x^{\pm}_c=\frac{1}{\sqrt{2}}(\hat c_{\pm\textbf{k}}+\hat c_{\pm\textbf{k}}^\dag),\nonumber\\
&& p^{\pm}_c=\frac{1}{i\sqrt{2}}(\hat c_{\pm\textbf{k}}-\hat c_{\pm\textbf{k}}^\dag),
\end{eqnarray}
\begin{eqnarray}\label{classical one}
&& x^\pm_T=\frac{1}{\sqrt{2}} (\hat a_{\pm\textbf{k},T}+ \hat a_{\pm\textbf{k},T}^\dag),\nonumber\\
&& p^\pm_T=\frac{1}{i\sqrt{2}} (\hat a_{\pm\textbf{k},T}- \hat a_{\pm\textbf{k},T}^\dag),\nonumber\\
&& x^\pm_B=\frac{1}{\sqrt{2}} (\hat a_{\pm\textbf{k},B}+ \hat a_{\pm\textbf{k},B}^\dag),\\
&& p^\pm_B=\frac{1}{i\sqrt{2}} (\hat a_{\pm\textbf{k},B}- \hat a_{\pm\textbf{k},B}^\dag).\nonumber
\end{eqnarray}
We introduce the vectors: 
\begin{eqnarray}\label{We introduce vectors zero}
&&\textbf{u}(t)=[x_T^+, p_T^+, x_T^-, p_T^-,
x_B^+, p_B^+, x_B^-, p_B^-,
x_c^+, p_c^+, x_c^-, p_c^-],
\nonumber\\
&&\textbf{n}=[\sqrt{2\gamma_m}x^+_{in,T},
\sqrt{2\gamma_m}p^+_{in,T},
\sqrt{2\gamma_m}x^-_{in,T},
\sqrt{2\gamma_m}p^-_{in,T},\nonumber\\
&&\sqrt{2\gamma_m}x^+_{in,B},
\sqrt{2\gamma_m}p^+_{in,B},
\sqrt{2\gamma_m}x^-_{in,B},
\sqrt{2\gamma_m}p^-_{in,B},\nonumber\\
&&\sqrt{2\gamma_c}x^+_{in,c},
\sqrt{2\gamma_c}p^+_{in,c},
\sqrt{2\gamma_c}x^-_{in,c},
\sqrt{2\gamma_c}p^-_{in,c}].
\end{eqnarray} 
Then Eq.(\ref{MF equations}) takes the form:
\begin{eqnarray}\label{equation for u vector}
&& \dfrac{d\textbf{u}(t)}{dt}=\textbf{A}\textbf{u}(t)+\textbf{n}(t). \label{L5}
\end{eqnarray}
The drift matrix is dynamically stable provided that
\begin{eqnarray}\label{The drift matrix is dynamically stable}
\operatorname{Re}\lambda_j(A)<0, 
\end{eqnarray}
for all $j$. After truncating the Holstein--Primakoff expansion at quadratic order, the Hamiltonian and the corresponding Heisenberg--Langevin equations are already linear in the bosonic operators. Therefore, no additional semiclassical linearization around classical mean amplitudes is required. We introduce the centered fluctuation operators only for the definition of the covariance matrix \cite{PhysRevLett.121.203601}:
\begin{eqnarray}
\delta\hat{\bm u}
=
\hat{\bm u}-\langle\hat{\bm u}\rangle,
\qquad
\mathcal{V}_{ij}
=
\frac{1}{2}
\left\langle
\delta\hat u_i\delta\hat u_j+
\delta\hat u_j\delta\hat u_i
\right\rangle.
\end{eqnarray}
Because the input noises have zero mean, the first moments
satisfy
\begin{eqnarray}
\frac{d}{dt}\langle\hat{\bm u}\rangle
=
A\langle\hat{\bm u}\rangle.
\end{eqnarray}
For the zero-mean initial states considered here,
$\langle\hat{\bm u}(0)\rangle=0$, one has
$\langle\hat{\bm u}(t)\rangle=0$ and hence
$\delta\hat{\bm u}=\hat{\bm u}$.  The covariance dynamics
then follows exactly, within the quadratic spin-wave
approximation. The Gaussian covariance matrix 
\begin{eqnarray}\label{added Gaussian covariance matrix}
\mathcal{V}^{ij}=\frac{1}{2}\langle u_iu_j+u_ju_i\rangle,
\end{eqnarray}
satisfies the equation \cite{amazioug2023enhancement}:
\begin{eqnarray} \label{LL}
&& \frac{d\mathbf{\mathcal{V}}}{dt}=\textbf{A}\mathcal{V}+\mathcal{V}\textbf{A}^T+\textbf{W},\nonumber\\
&&\mathcal{V}=\begin{pmatrix}
				\textbf{G} & \textbf{C} \\
				\textbf{C}^T & \textbf{B}
			\end{pmatrix},
\end{eqnarray}
where
\begin{eqnarray}\label{and-w}
&&\textbf{w}=\text{diag}\Big[\gamma_m\coth(A^T_{\textbf{k}}/2k_BT),\gamma_m\coth( A^T_{\textbf{k}}/2k_BT),\nonumber\\
&&\gamma_m\coth(A^T_{\textbf{-k}}/2k_BT),\gamma_m\coth(A^T_{\textbf{-k}}/2k_BT),\nonumber\\
&& \gamma_m\coth(A^B_{\textbf{k}}/2k_BT),\gamma_m\coth(A^B_{\textbf{k}}/2k_BT), \\&&\gamma_m\coth(A^B_{\textbf{-k}}/2k_BT),\gamma_m\coth(A^B_{\textbf{-k}}/2k_BT),\nonumber\\
&&\gamma_c\coth(\hbar\omega_{\textbf{c}}/2k_BT), \gamma_c\coth(\hbar\omega_{\textbf{c}}/2k_BT),\nonumber \\&&\gamma_c\coth(\hbar\omega_{\textbf{c}}/2k_BT), \gamma_c\coth(\hbar\omega_{\textbf{c}}/2k_BT)\Big].\nonumber
\end{eqnarray}
The explicit expression for the multimode entanglement is involved and is presented in the appendix D. For two mode case entanglement is given by
		\begin{eqnarray}\label{1entanglement helical weak}
			&& E_N=\text{max}\big[0,-\ln[2\eta]\big],
		\end{eqnarray}
where
		\begin{eqnarray}\label{2entanglement helical weak}
			\eta=2^{-1/2}\lbrace\Sigma(\mathcal{V})-[\Sigma(\mathcal{V})^2-4\det \mathcal{V}]^{1/2}\rbrace^{1/2}, \\
			\Sigma(\mathcal{V})=\det G_1+\det B-2\det C. \nonumber
		\end{eqnarray}
Taking into account identities $\gamma_{-\bf{k}}=\gamma_{\bf{k}}$,
$\gamma^{DM}_{-\bf{k}}=-\gamma^{DM}_{\bf{k}}$, $A^B_{-\bf{k}}=A^T_{\bf{k}}$, 
$A^T_{-\bf{k}}=A^B_{\bf{k}}$, after calculations we found explicit form of the matrix $\textbf{A}$ matrix presented in the appendix B:

To calculate entanglement, we will use two different protocols: In the first approach termed as "$V$-case", we solve the Lyapunov equation and obtain the $(12\times12)$ drift $\bm A$ and covariance matrices $\mathcal{V}$. Through the partial transpose of the covariance matrix, we calculate the logarithmic negativity. To calculate the collective logarithmic negativity, we use the entire $(12\times12)$ covariance matrix. However, to calculate the partial entanglement between selected bosonic modes, we eliminate the columns and rows corresponding to the other modes and use the reduced covariance matrix. For example, magnon entanglement between $T$, $B$ layers we obtain after tracing photon modes and this naturaly implies the following partition $E_N(\{T_{+k},T_{-k}\}|\{B_{+k},B_{-k}\})$. The second formalism termed as "$A$-case" is different. We consider an effective model corresponding to interaction-selective excitations. In this effective description, the system is partitioned into resonant and off-resonant interactions and modes. The off-resonant interactions are neglected. The quadrature vector $\bm u$ and the drift matrix $\bm A$ then consistently reduce in dimension. The entanglement of the truncated effective model we refer as $A$-reduced entanglement. In what follows, we prove that both methods lead to a similar dependence of entanglement on the magnon wave vector. However, as will be shown below,  $V$-reduced and $A$ entanglements have slightly different thermal properties.

We use a representative effective parameter set for a chiral vdW AFM bilayer. The interaction topology and lattice geometry are characteristic of ABC-stacked transition-metal dichloride bilayers. Epitaxial bilayer $\mathrm{FeCl}_{2}$ provides a structurally close experimental realization consisting of ferromagnetic layers coupled antiferromagnetically, whereas $\mathrm{NiCl}_{2}$ is the easy-plane member of the same material family. We consider the set of parameters \cite{rudzinski2024spin}: $S=1/2$,  $a=3.59\r{A}$, $J_1$=-14.85 meV, $J_2$ =0.38 meV, $D_y$=3.81 meV,  and $h$=0. To have the collinear ground state, the anisotropy constant $D_z$ should be adjusted for each value of $d_{\parallel}$, to obey the relevant condition. Thus, we assume $d_{\parallel}$=5 meV and the anisotropy constant $D_z$=3.88 meV. It is easy to see that the matrix Eq.(\ref{Amatrix}) mixes left and right propagating magnons from both layers with photons. Our aim is to calculate entanglement between particular magnons and photons. For that purpose, we define the reduced matrices for different sorts of magnon-magnon and magnon-photon entanglements. The explicit form of those matrices is presented in Appendix B. In the following, we analyze the entanglement dynamics using a parameter set that shares the same symmetry and interaction structure as vdW bilayer antiferromagnetic. Throughout the dynamical plots, time is measured in units of $\omega_{\rm ref}^{-1}$, where $\omega_{\rm ref}$ is a representative magnon frequency of the mode under consideration. 

To solve Eq.(\ref{LL}), we implement the vectorization procedure, see proof 7.2.4 in \cite{bernstein2009matrix}.
Namely, we present the set of equations Eq.(\ref{LL}) in the form
\begin{eqnarray} \label{LL2}
&& \frac{d\mathcal{X}}{dt}=\mathcal{Y}\mathcal{X}+\mathcal{Z}, 
\end{eqnarray}
where $\mathcal{X}=\text{Vec}(\mathcal{V})$ is the column vector $\text{Vec}(\mathcal{V})=(\mathcal{V}_{11},\mathcal{V}_{12}\ldots\mathcal{V}_{1n}\mathcal{V}_{21}\mathcal{V}_{22}\ldots\mathcal{V}_{nn})$, $\mathcal{Z}=\text{Vec}(\textbf{W})$ and 
$\mathcal{Y}=\textbf{I}\otimes\textbf{A}+\textbf{A}\otimes\textbf{I}$. Then the solution is given by 
\begin{eqnarray} \label{LL3}
&&  \mathcal{X}(t)=\exp\left(\mathcal{Y}t\right)\mathcal{X}(0)+\mathcal{Y}^{-1}\left[\exp\left(\mathcal{Y}t\right)-\textbf{I}\right]\mathcal{Z}.
\end{eqnarray}
Note that vector $\mathcal{X}(t)$ has 16 components and can be converted back to the reduced $(4 \times 4)$ covariance matrix.
The stationary (steady) state $\mathcal{V}_{eq}$ corresponding to Eq.(\ref{LL}) satisfy the Lyapunov-like equation 
\begin{eqnarray} \label{LL4}
&& \textbf{A}\mathcal{V}_{eq}+\mathcal{V}_{eq}\textbf{A}^T+\textbf{W}=0.
\end{eqnarray}

Subtracting Eq.(\ref{LL4}) from Eq.(\ref{LL}) we get a homogeneous equation for the deviations $\delta\mathcal{V} = \mathcal{V} - \mathcal{V}_{eq}$ from stationary state
\begin{eqnarray} \label{LL5}
&& \frac{d\mathbf{\delta\mathcal{V}}}{dt}=\textbf{A}\delta\mathcal{V}+\delta\mathcal{V}\textbf{A}^T,
\end{eqnarray}
and in the corresponding vectorized form
\begin{eqnarray} \label{LL6}
&& \frac{d\delta\mathcal{X}}{dt}=\mathcal{Y}\delta\mathcal{X}, 
\end{eqnarray}
One should notice that the stationary state $\mathcal{V}_{eq}$ depends on both, the $\textbf{A}$ matrix and the temperature term $\textbf{W}$, while the relaxation of the deviation $\delta\mathcal{V}$ on the $\textbf{A}$ matrix itself only. The complete set of reduced $A$-matrices with corresponding $\mathcal{V}_{eq}$-matrices are presented in Appendix B.

\section{Quantum Synchronization formalism}

In this section, we study the quantum synchronization between magnon modes \cite{PhysRevLett.111.103605,PhysRevA.109.023502}. We control the synchronization process via the strength of DMI and the external magnetic field. We aim to explore the interplay between the quantum synchronization and entanglement of modes. For each propagation direction $\sigma=\pm$, we compare the layer-resolved quadratures of the top and bottom modes through the error operators
\begin{eqnarray}
 &&q_-^{(+)}=\frac{u_1- u_5}{\sqrt2},\quad 
 p_-^{(+)}=\frac{  u_2-  u_6}{\sqrt2},\\
 &&q_-^{(-)}=\frac{  u_3-  u_7}{\sqrt2},\quad 
 p_-^{(-)}=\frac{  u_4-  u_8}{\sqrt2}.\nonumber
 \label{eq:sync-errors-correct}
\end{eqnarray}
Equivalently,
$q_-^{(\sigma)}=(\delta x_T^{\sigma}-\delta x_B^{\sigma})/\sqrt2$ and
$p_-^{(\sigma)}=(\delta p_T^{\sigma}-\delta p_B^{\sigma})/\sqrt2$.
For each fixed $\sigma$, these error quadratures are canonically conjugate.  Following
Ref.~\cite{PhysRevLett.111.103605} we define
\begin{eqnarray}
 S_{\sigma}=\left\langle
 \bigl(q_-^{(\sigma)}\bigr)^2+
 \bigl(p_-^{(\sigma)}\bigr)^2
 \right\rangle^{-1},\qquad 0<S_{\sigma}\leq1,
 \label{eq:sync-measure-correct}
\end{eqnarray}
where the upper bound follows from the Heisenberg uncertainty relation.  In terms of the
covariance matrix,
\begin{eqnarray}\label{3quantum synchronization}
&&S^+=\frac{2}{\mathcal{V}^{11}+\mathcal{V}^{55}-2\mathcal{V}^{15}+\mathcal{V}^{22}+\mathcal{V}^{66}-2\mathcal{V}^{26}},\nonumber\\
&&S^-=\frac{2}{\mathcal{V}^{33}+\mathcal{V}^{77}-2\mathcal{V}^{37}+\mathcal{V}^{44}+\mathcal{V}^{88}-2\mathcal{V}^{48}}.
\end{eqnarray}
Our model has $\langle\bm u\rangle=0$, so the covariance matrix completely
determines Eq.~\eqref{eq:sync-measure-correct}. Perfect quantum synchronization is achieved if $S^\pm(t)\rightarrow1$. The comparison with logarithmic negativity is useful because both quantities are functionals of the same Gaussian covariance matrix but probe different properties.  Logarithmic negativity tests nonseparability under partial transposition, whereas $S_{\sigma}$ measures the variance of relative layer quadratures.  Therefore $S_{\sigma}>0$ when $E_N=0$ shows that the two diagnostics are inequivalent, but it does not imply entanglement and, by itself, does not certify a genuinely nonclassical resource.  In the present stationary linear system we consequently interpret $S_{\sigma}$ as a covariance-based complete-synchronization diagnostic for quantum fluctuations, rather than as evidence of phase locking between classical limit-cycle trajectories
Since the drift matrix is dynamically stable,
$\operatorname{Re}\lambda_j(A)<0$, the Lyapunov equation has a
unique stationary covariance matrix $V_{\rm ss}$. Accordingly,
\begin{eqnarray}
&&V(t)=V_{\rm ss}+e^{At}\left[V(0)-V_{\rm ss}\right]e^{A^{T}t}
\longrightarrow V_{\rm ss},\\
&&t\rightarrow\infty,\nonumber
\end{eqnarray}
for any physical initial covariance matrix $V(0)$. Therefore, the
stationary synchronization measure $S_{\sigma}^{\rm ss}$ is
independent of the initial Gaussian state. Synchronization
is diagnosed by the suppression of the relative-quadrature
fluctuations entering $S_{\sigma}^{\rm ss}$. The initial covariance
matrix affects only the transient evolution and the corresponding
relaxation time.

\section{Entanglement and synchronization results}

\subsection{The entanglement and synchronyzation $A$-case}

In contrast to uniform-mode cavity magnonics, the present work shows that finite-wave-vector chiral antiferromagnetic magnons generate direction-selective hybrid quantum correlations, with DMI controlling both nonreciprocal dispersion and the structure of magnon–magnon and magnon–photon entanglement.
\begin{figure*}[htbp]
\centering
\includegraphics[width=0.8\textwidth]{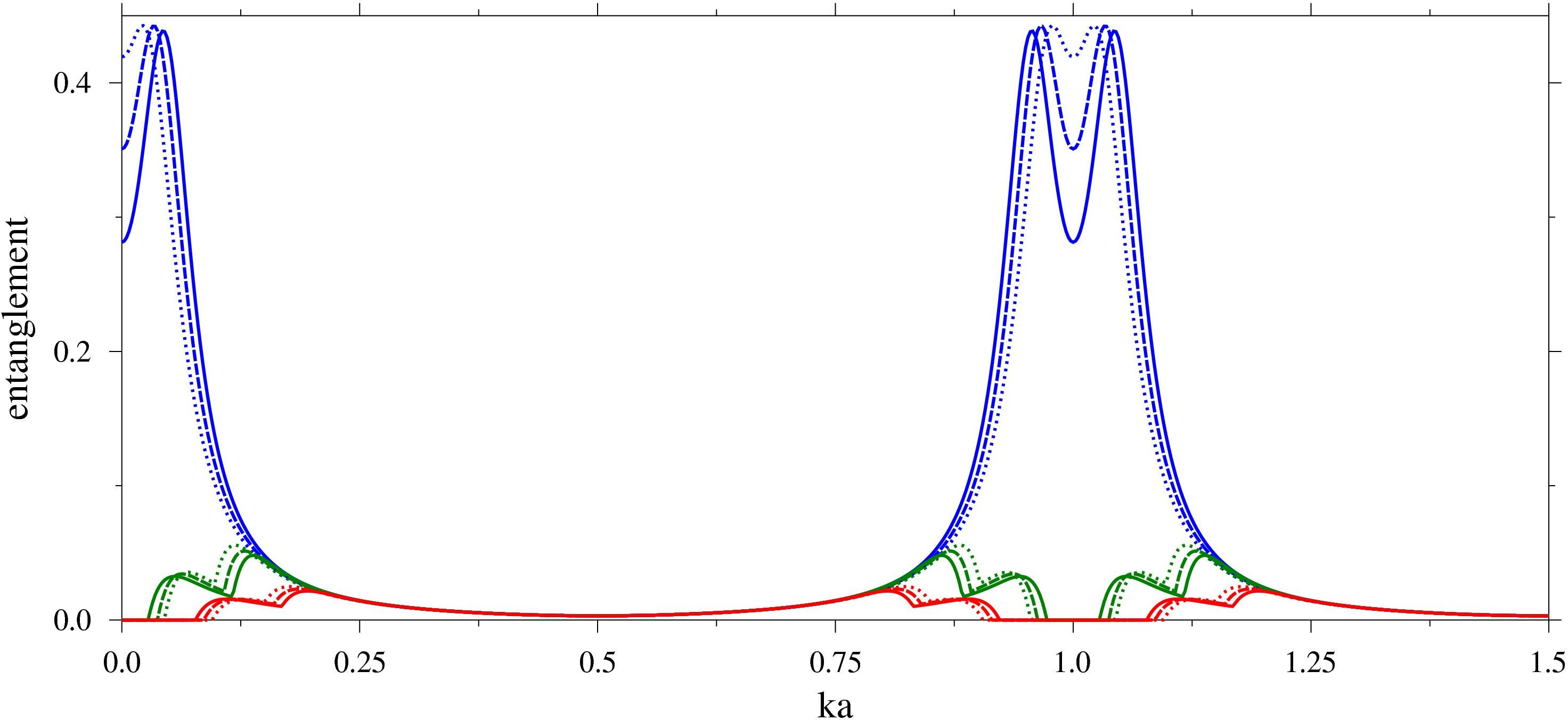}
\caption{$A$-case collective interlayer entanglement: The magnon system is decoupled from the photons. The magnon-magnon entanglement is calculated for layer partition $E_N(\{T_{+k},T_{-k}\}|\{B_{+k},B_{-k}\};t)$. The dependence of the collective magnon logarithmic negativity on the magnon wave vector $2\pi\text{ka}$ for different temperatures $T=0$ K (blue lines), $T=50$ K  (green lines),  $T=100$ K  (red lines), $k_x=k$. For convenience, here we rescaled $\frac{\sqrt{3}}{2}\cdot2\pi ka\equiv ka$, following the periodicity of the structure factors $\gamma_k$ and $\gamma_k^{DM}$. The anisotropy parameter $D_y$  is equal to $3.81$ meV. Other parameters are $J_1=-14.85$~meV, $J_2=0.38$~meV, $\hbar\gamma_m=1.0$~meV, $\hbar\gamma_c=2.0$~meV, and $G=0.1|J_1|$.  The lattice constant $a=3.59\r{A}$, $J_1$=-14.85 meV. Solid lines are plotted for $D_z = 2.93$ meV and $d_{||} = 5.0$ meV. Dashed lines are plotted for $D_z = 1.317$ meV and $d_{||} = 4.0$ meV. Dotted lines are plotted for $D_z = 0.245$ meV and $d_{||} = 3.0$ meV. The plotted temperatures and energy parameters correspond to the vdW parameter set.}
\label{fig:6}
\end{figure*}
\begin{figure*}[htbp]
    \centering
    \includegraphics[width=0.8\textwidth]{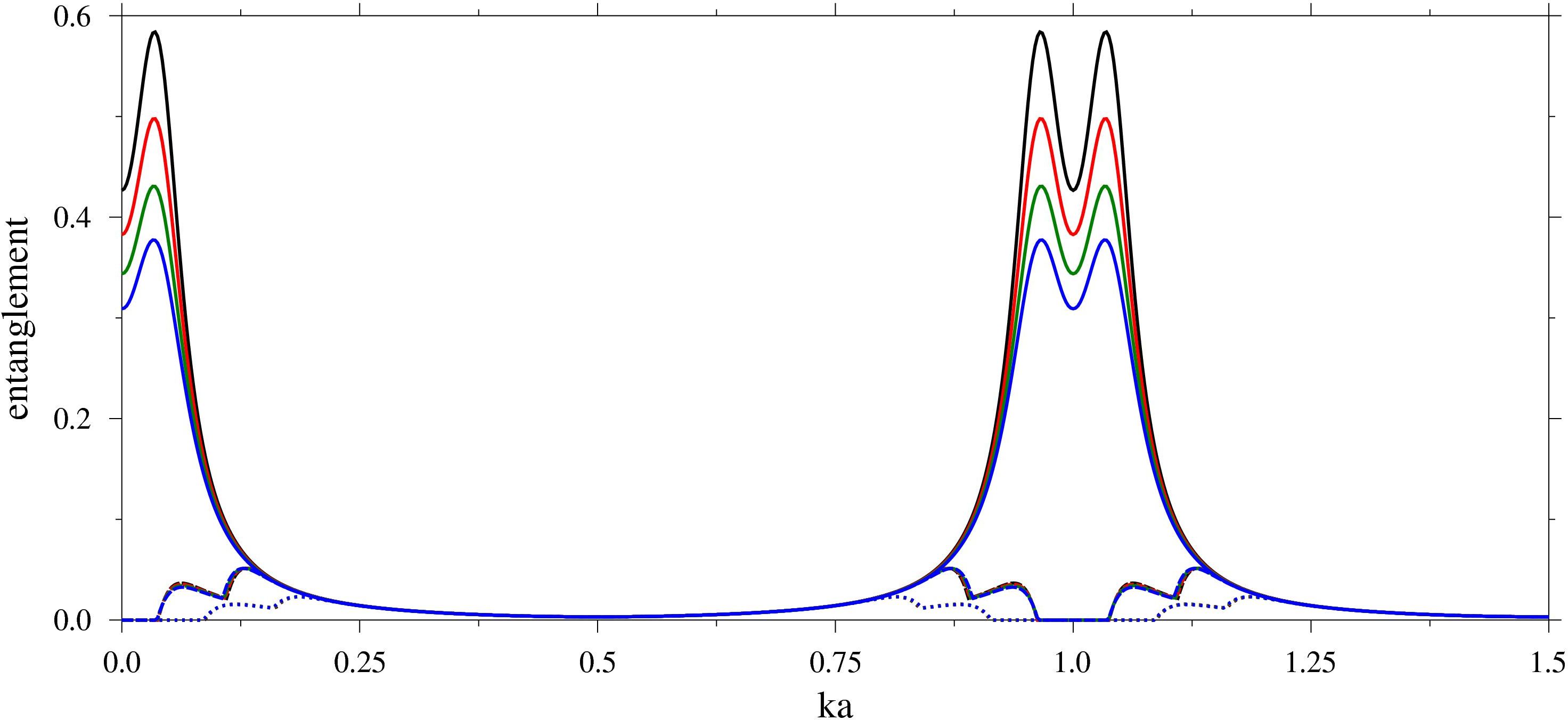}
\caption{$A$-case collective interlayer entanglement: The magnon system is decoupled from the photons. The magnon-magnon entanglement is calculated for layer partition $E_N(\{T_{+k},T_{-k}\}|\{B_{+k},B_{-k}\};t)$. The dependence of the collective magnon logarithmic negativity  on the wave vector $2\pi\text{ka}$ for different temperatures  $T=0$ K (solid lines),  $T=50$ K (dashed lines),  $T=100$ K  (dot lines), $k_x=k$. For convenience, here we rescaled $\frac{\sqrt{3}}{2}\cdot2\pi ka\equiv ka$, following the periodicity of the structure factors $\gamma_k$ and $\gamma_k^{DM}$. Other parameters are $J_1=-14.85$~meV, $J_2=0.38$~meV, $\hbar\gamma_m=1.0$~meV, $\hbar\gamma_c=2.0$~meV, and $G=0.1|J_1|$. The lattice constant $a=3.59\r{A}$. The intra-layer Dzyaloshinskii-Moriya interaction constant $d_{||} = 4.0$ meV, and magnetic anisotropy constants $D_z = 1.317$ meV. The values of the magnetic anisotropy constant $D_y$ are equal to $D_y=2$ meV (black lines), $D_y=3$ meV (red lines), $D_y=4$ meV (green lines), and $D_y=5$ meV (blue lines). The plotted temperatures and energy parameters correspond to the vdW parameter set.}
    \label{fig:7}
\end{figure*}
\begin{figure*}[htbp]
    \centering
    \includegraphics[width=0.8\textwidth]{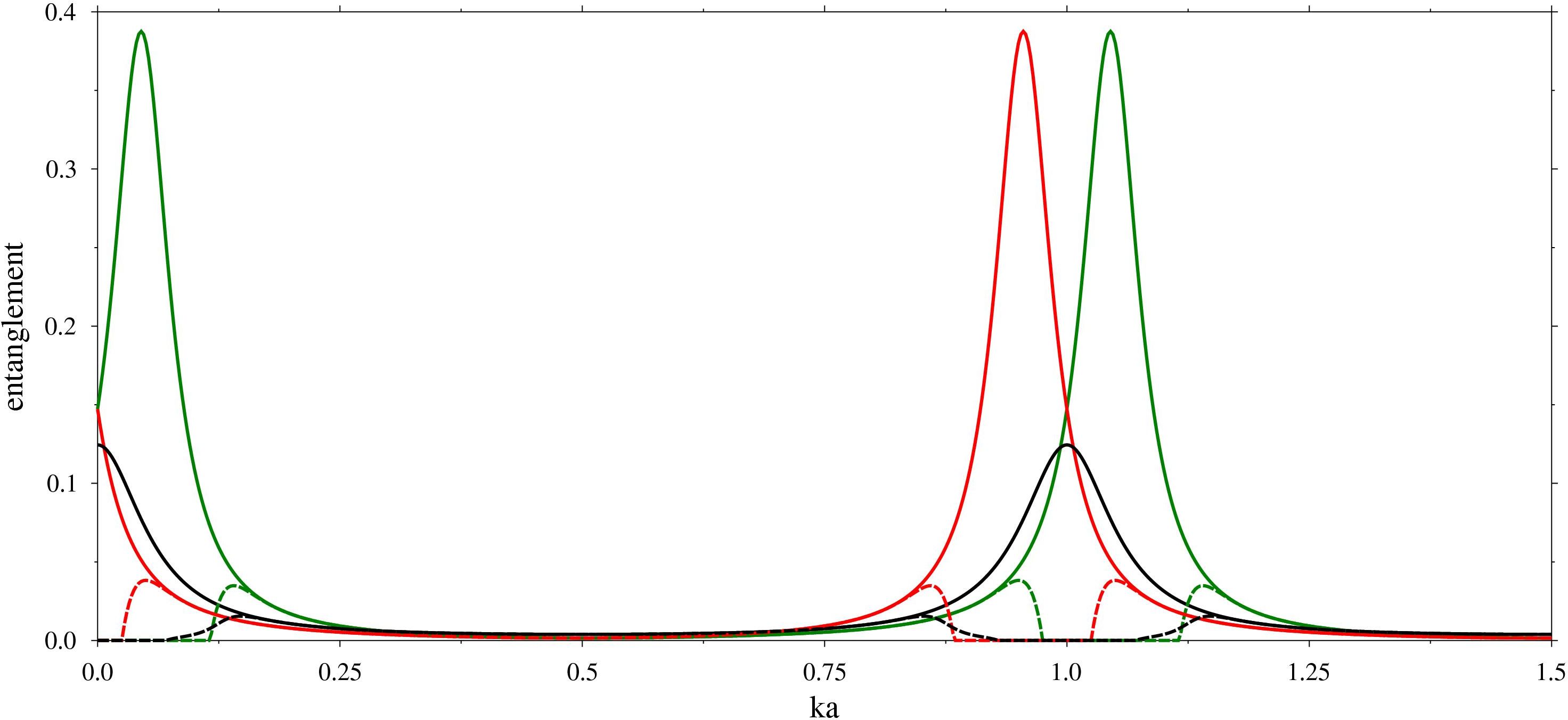}
    \caption{$A$-case pairwise magnon–magnon entanglement: Only particular interactions are considered in the system and subsequently drift and covariance matrices are reduced in accordance to the considered interactions. For convenience, here we rescaled $\frac{\sqrt{3}}{2}\cdot2\pi ka\equiv ka$, following the periodicity of the structure factors $\gamma_k$ and $\gamma_k^{DM}$. The dependence of the entanglement on the magnon wave vector $2\pi\text{ka}$ plotted for reduced $A$-matrices, $A_{TB}^{+-}$ (green lines), $A_{TB}^{-+}$ (red lines), $A_{TT}^{+-}$ and $A_{BB}^{+-}$ (black lines), for different temperatures $T=0$ K  (solid lines), $T=50$ K (dash lines). The entanglement for $A_{TT}^{+-}$ and $A_{BB}^{+-}$ has the same dependence on $ka$. Constants and DMI parameters are: $D_y = 3.81$ meV, $D_z = 0.245$ meV and $d_{||} = 3.0$ meV. The plotted temperatures and energy parameters correspond to the vdW parameter set.}
    \label{fig:8}
\end{figure*}
\begin{figure*}[htbp]
    \centering
    \includegraphics[width=0.8\textwidth]{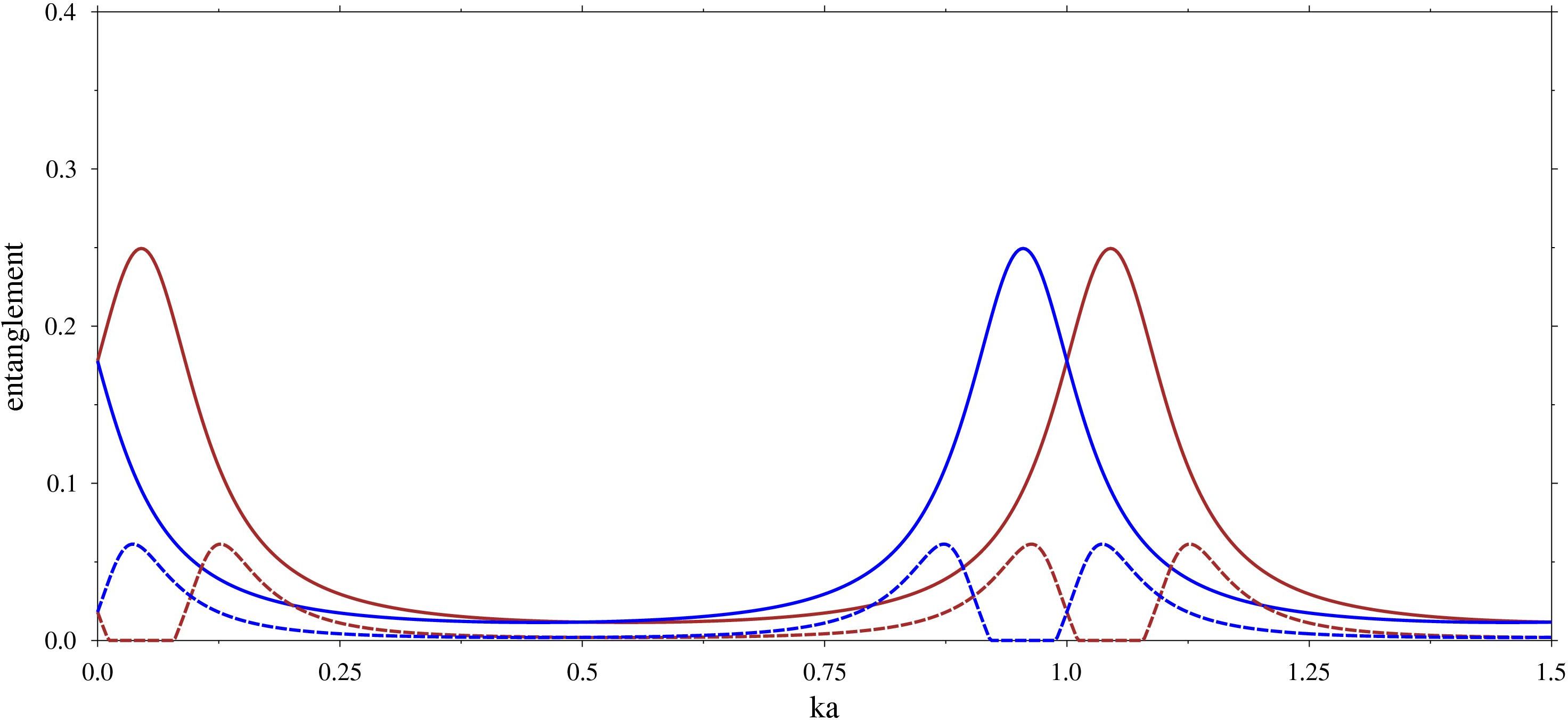}
    \caption{$A$-case pairwise magnon–photon entanglement: Only particular interactions are considered in the system and subsequently drift and covariance matrixes are reduced in accordance with the considered interactions. For convenience, here we rescaled $\frac{\sqrt{3}}{2}\cdot2\pi ka\equiv ka$, following the periodicity of the structure factors $\gamma_k$ and $\gamma_k^{DM}$. The dependence of the entanglement on the magnon wave $2\pi\text{ka}$ for reduced $A$-matrices, $A_{TC}^{+-}$ and $A_{BC}^{-+}$ (brown lines), $A_{TC}^{-+}$ and $A_{BC}^{+-}$ (blue lines), for different temperatures $T=0$ K  (solid lines) and $T=50$ K   (dash lines). The entanglement has the same dependence on $ka$ for $A_{TC}^{+-}$ and $A_{BC}^{-+}$ and for $A_{TC}^{-+}$ and $A_{BC}^{+-}$. Constants and DMI parameters are the same as in Fig \ref{fig:8}. For $4\times 4$ reduced $A$-matrices the entanglement is equal to zero for $A_{TB}^{++}$, $A_{TB}^{--}$, $A_{TC}^{++}$, $A_{TC}^{--}$, $A_{BC}^{++}$, $A_{BC}^{--}$ and $A_{CC}^{+-}$.  The plotted temperatures and energy parameters correspond to the vdW parameter set.}
    \label{fig:9}
\end{figure*}
We sart discussion with of the steady-state entanglement results obtained via the stationary steady-state covariance matrix. At first, we present entanglement of the truncated effective model ($A$-reduced magnon entanglement)  Fig.~\ref {fig:6}. That means we decouple the magnonic system from photons, obtain the four-magnon mode $(8\times8)$ drift matrix $\bm A$, and construct the corresponding complete four-magnon $(8\times8)$ covariance matrix $\mathcal{V}$. Considering the layer resolved partition $E_N(\{T_{+k},T_{-k}\}|\{B_{+k},B_{-k}\})$, and applying partial transpose to one layer in the four-magnon $(8\times8)$ covariance matrix, we calculate the collective interlayer logarithmic negativity, which includes the effect of all four magnon modes and both magnetic layers. In Fig.~\ref {fig:6}, the collective logarithmic negativity is plotted as a function of the magnon wave vector $ka$, $k=k_x$, and anisotropy constants $D_z$, $D_y$. Results for zero, moderate $ T=50$~K, and high temperatures $ T=100$~K are presented. As we see, the value of the entanglement depends on the magnon wave vector $k$. Taking into account the structure of the terms Eq.(\ref{magneticthird}), we clearly see that the sharp dependence of entanglement on the magnon wave vector mainly is associated with $A_k^T$,  $A_k^B$, while the $B_k$ term that describes inter-layer interaction between the magnons of two layers propagating in opposite directions smoothly depends on the magnon wave vector. At zero temperature, the maximal values of entanglement we observe for small but non-zero values of intra-layer Dzyaloshinskii-Moriya interaction term $\gamma_k^{DM}=\sin(\sqrt{3}\pi ka/\sqrt{2})$. At finite temperatures, we observe both zero- and nonzero-entanglement regions. The zero-entanglement regions become broader, while the nonzero-entanglement regions shrink as the temperature increases. The significant entanglement at finite temperatures is observed in the vicinity of the edges of the Brillouin zone for nonzero magnon wave vector. In the center of the Brillouin zone, entanglement drops to marginal value. In  Fig.~\ref {fig:7}, the logarithmic negativity is plotted as a function of the magnon wave vector $ka$ and anisotropy constants $D_z$ and $D_y$. Namely, the value of $D_z$ is fixed, and the value of $D_y$ is varied. The larger the easy-plane anisotropy constant $D_y$, the smaller the entanglement. However, the quantitative effect is small, and the main effect again concerns the magnon wave vector. 

Hamiltonian Eq.(\ref{magneticthird}) and magnon photon interaction Eq.(\ref{magnon-photon-explicit}) describe different types of interactions between bosonic modes. To clarify the contribution of the different interaction terms, we examined the partial entanglement obtained by removing the remaining interactions. Thus, we again consider the $A$-case entanglement, but instead of collective four-mode magnon entanglement, we will analyze entanglement between two selected modes. Equation (\ref{equation for u vector}), the drift reduced matrix and corresponding covariance matrix Eq.(\ref{added Gaussian covariance matrix}),  are four-dimensional in this case. Results are plotted in  Fig.\ref{fig:8} and Fig.\ref{fig:9}. The corresponding reduced matrices $A^{+-}_{TB}$,  $A^{-+}_{TB}$,  and $A^{+-}_{TC}$, $A^{-+}_{BC}$,  
$A^{-+}_{TC}$, $A^{+-}_{BC}$,  are presented in the Appendix B in explicit form. The results plotted in Fig.\ref{fig:8} and Fig.\ref{fig:9} represent partial entanglement between different sorts of bosonic modes. For example, $A^{+-}_{TB}$ corresponds to the entanglement between magnons propagating in $\textbf{x}$ direction in the top layer and propagating in $-\textbf{x}$ direction in the bottom layer. Consequently, in $A^{-+}_{TB}$ directions of the magnon propagation are inverted. Matrices $A^{+-}_{TT}$, $A^{+-}_{BB}$ correspond to the intralayer magnon-magnon entanglement. In Fig.\ref{fig:8} we clearly see dominance of the inverse-propagated interlayer magnon-magnon entanglement over the intralayer entanglement. Besides, we clearly see the broken mirror symmetry in entanglement with respect to the center of the Brillouin zone and the non-reciprocal magnon effect, i.e., shift of the entanglement peaks. The same trends we observe in partial photon-magnon entanglement plotted in Fig.\ref{fig:9}. However, photon-magnon entanglement is slightly smaller than magnon-magnon entanglement. 
\begin{figure}[htbp]
    \centering
    \includegraphics[width=0.8\columnwidth]{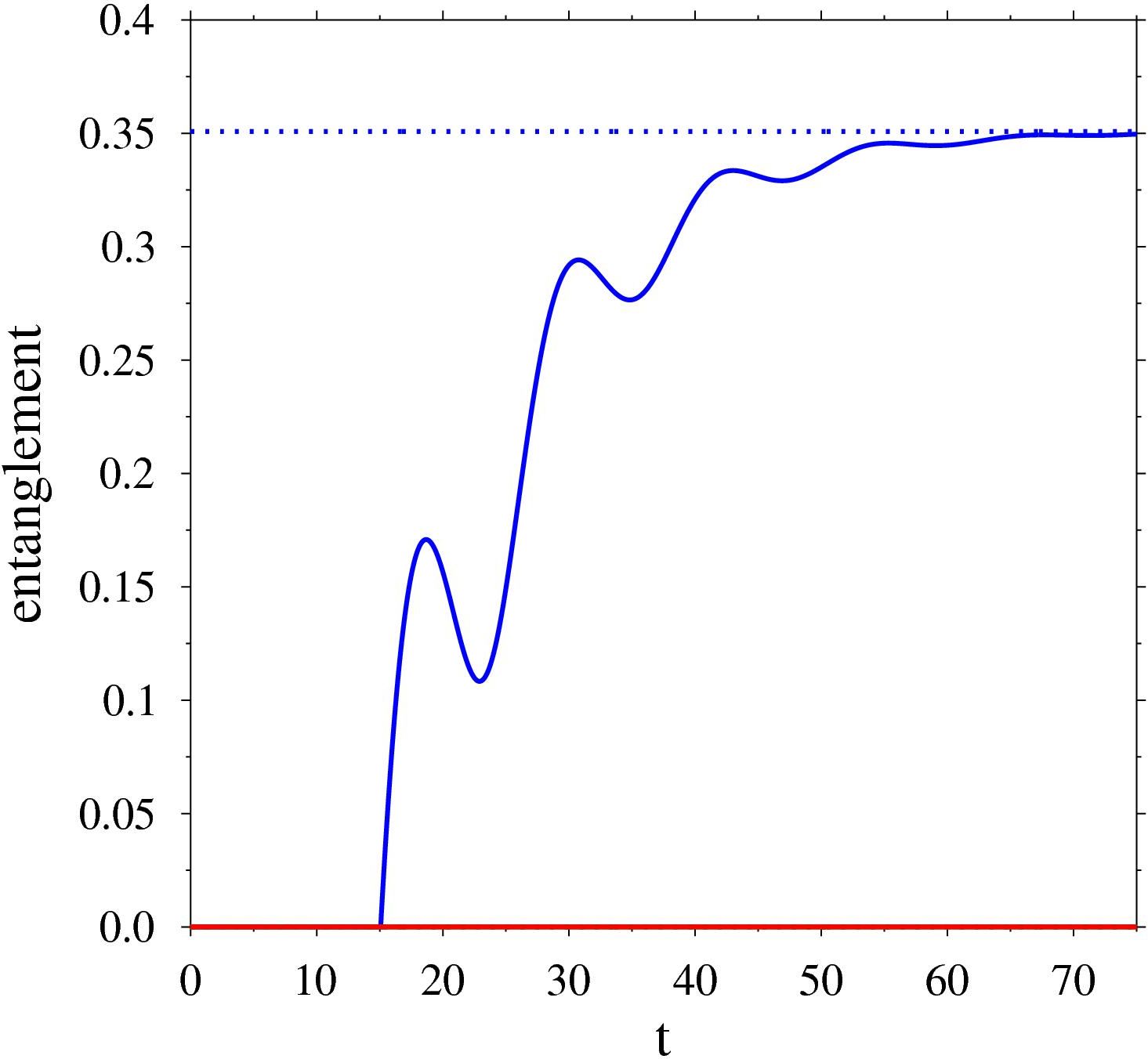}
    \caption{$A$-case transient results: The two photon modes and their coupling blocks are removed from the finite-$k$ drift matrix, leaving an $(8\times8)$ drift matrix for the four magnon modes $\{T_{+k},T_{-k},B_{+k},B_{-k}\}$. For transient calculations we take the diagonal initial covariance matrix $\mathcal{V}(0)$. The figure shows the time-dependent collective interlayer logarithmic negativity $E_N(\{T_{+k},T_{-k}\}|\{B_{+k},B_{-k}\};t)$ in the limit $k\rightarrow0$. This result is not obtained from the strictly \(k=0\), \(6\times6\) magnon--photon drift matrix. Parameters $k \to 0$, $D_y = 3.81$ meV, $d_{||} = 4.0$ meV, $D_z = 1.317$ meV and for three different temperatures $T=0$K (blue line),  $T=50$K  (green line),  $T=100$K (red line). The result is relevant for vdW antiferromagnetics. On the graph, the red and green lines overlap. The dotted line corresponds to the stationary steady state entanglement value for $T=0$K.}
    \label{fig:10}
\end{figure}
\begin{figure}[htbp]
    \centering
    \includegraphics[width=0.8\columnwidth]{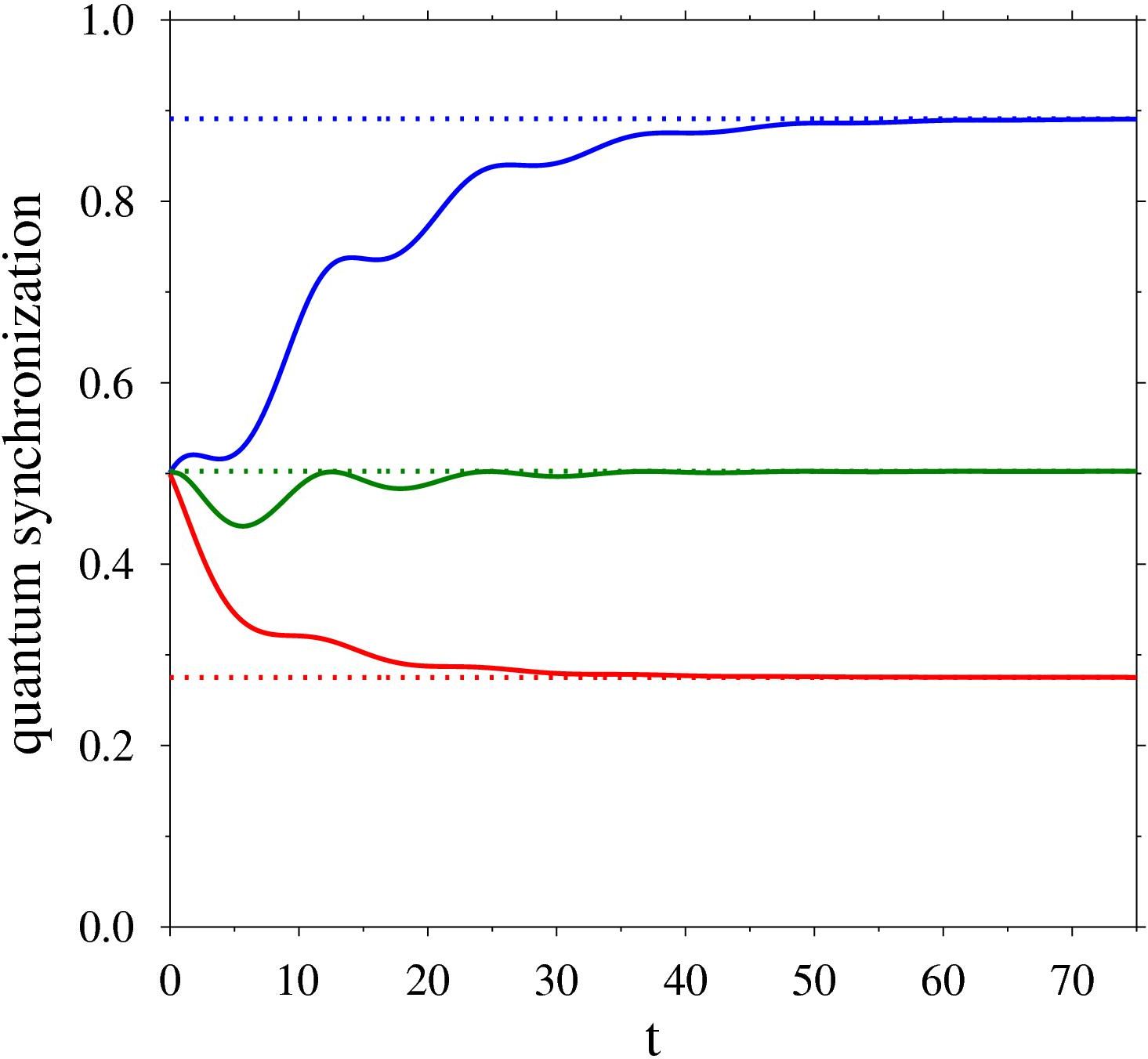}
    \caption{ $A$-case transient results: The magnon system is decoupled from the photons. The time evolution of quantum synchronization between top and bottom layer magnons  for the same parameters as in Fig.\ref{fig:10}. The dotted lines correspond to the stationary values for the individual temperatures. The initial covariance matrix $\mathcal{V}(0)$ is a diagonal. The result is relevant for vdW antiferromagnetics.  Throughout the dynamical plots, time is measured in units of $\omega_{\rm ref}^{-1}$, where $\omega_{\rm ref}=|J_1|/\hbar$ is a representative magnon frequency of the mode under consideration.}
    \label{fig:11}
\end{figure}
In Fig.\ref{fig:10}, we plotted the time evolution of entanglement for the zero wave vector case $k\to0$, meaning the lowest energy excitation, and spins precessing perfectly in phase with each other within each layer.  Fig.~\ref{fig:10}, we start from the finite-wave-vector six-mode system consisting of four layer-magnon modes,
\begin{eqnarray}
\left\{
T_{+k},T_{-k},B_{+k},B_{-k}
\right\},
\end{eqnarray}
and two photon modes, $C_{+k}$ and $C_{-k}$. We then consider the truncated effective model in which the photon modes and their coupling blocks are removed from the drift matrix. The resulting magnetic drift matrix is $(8\times8)$  and describes four distinct magnon modes for every finite $\textbf{k}\neq0$. 
From the corresponding time-dependent covariance matrix, we calculate the collective interlayer logarithmic negativity
\begin{eqnarray}
E_N(k,t)=E_N\!\left(\{T_{+k},T_{-k}\}\,\big|\,\{B_{+k},B_{-k}\};t\right).
\end{eqnarray}
The quantity presented in Fig.~\ref{fig:10} is obtained by taking the limit only after solving the finite $k$ four-magnon problem:
\begin{eqnarray}
E_N^{(k\rightarrow0)}(t)=\lim_{k\rightarrow0}E_N(k,t).
\label{eq:EN_limit_k0}
\end{eqnarray}
This limiting procedure should be distinguished from a calculation performed directly at $\bm k=0$. At strictly zero momentum, the $+\bm k$ and $-\bm k$  labels correspond to the same physical mode, and the complete magnon--photon phase space reduces to six dimensions, with the drift matrix given in
Eq.~(B2). Therefore, Fig.~\ref{fig:10} represents the $\bm k\rightarrow0$ limit of the travelling-magnon model, rather than the logarithmic negativity of the strictly uniform three-mode system. 
For the strict uniform problem $\textbf{k}=0$, we solve the equation
\begin{eqnarray}
 \bm A^{(0)}\mathcal{V}^{(0)}_{\rm ss}(T)+\mathcal{V}^{(0)}_{\rm ss}(T)\bm A^{(0)T}+\bm W^{(0)}(T)=0,
 \label{eq:k0-Lyapunov}
\end{eqnarray}
using the $6\times6$ matrix in Eq.~(B2).  We trace out the cavity mode only after
solving Eq.~\eqref{eq:k0-Lyapunov}:
\begin{eqnarray}
&&\mathcal{V}^{(0)}_{TB}=P_{TB}\mathcal{V}^{(0)}_{\rm ss}P_{TB}^{T},\\
&&P_{TB}\bm u_0=(x_T,p_T,x_B,p_B)^T.\nonumber
 \label{eq:k0-reduction}
\end{eqnarray}
Then calculate the smallest symplectic eigenvalue of the partially transposed
$\mathcal{V}^{(0)}_{TB}$ and find
\begin{eqnarray}
 E_N^{(0)}(T)=\max\{0,-\ln[2\widetilde\nu_-^{(0)}(T)]\}.
 \label{eq:k0-negativity}
\end{eqnarray}
We define the threshold for the critical temperature as follows:
$T_{\rm c}^{(0)}$ is the maximal temperature at which logarythmic negativity still $E_N^{(0)}(T)>0$. On the other hand, for the magnon travelling-mode problem, we calculate magnon-magnon entanglement,  for layer-layer partition $E_N\!\left(\{T_{+k},T_{-k}\}\middle|\{B_{+k},B_{-k}\}\right)$, for finite $\textbf{k}$ and then take the limit
\begin{eqnarray}
 E_N^{(k\to0)}(T)=\lim_{k\to 0}
 E_N\!\left(\{T_{+k},T_{-k}\}\middle|
             \{B_{+k},B_{-k}\}\right),
 \label{eq:klimit-negativity}
\end{eqnarray}
and similarly $T_{\rm c}^{(k\to0)}$ is the maximal temperature at which logarythmic negativity still $E_N^{(k\to0)}(T)>0$. 
We note that strictly uniform mode problem and the $\textbf{k}\to0$ limit of the travelling-mode problem are physically distinct because the latter retains  counterpropagating sectors until the limit $\textbf{k}\to0$ is taken.

We note that the transient solutions contain information not present in the stationary covariance matrix. In particular, they determine the relaxation time required for the correlations to approach their steady values and steady state logarithmic negativity  $E_N$. We proceed to the problem of quantum synchronization and consider the same parameters as in Fig.\ref{fig:10}. The results are plotted in Fig.\ref{fig:11}. Surprisingly, we see that, while entanglement is quite small at finite temperatures for the uniform precession case $k\to 0$, quantum synchronization is nonzero. The result is not trivial, given that uniform precession concerns precession within a layer, whereas we study quantum synchronization between magnons in different layers. Besides, quantum synchronization relaxes slightly faster than entanglement. 
\begin{figure}[htbp]
    \centering
    \includegraphics[width=0.8\columnwidth]{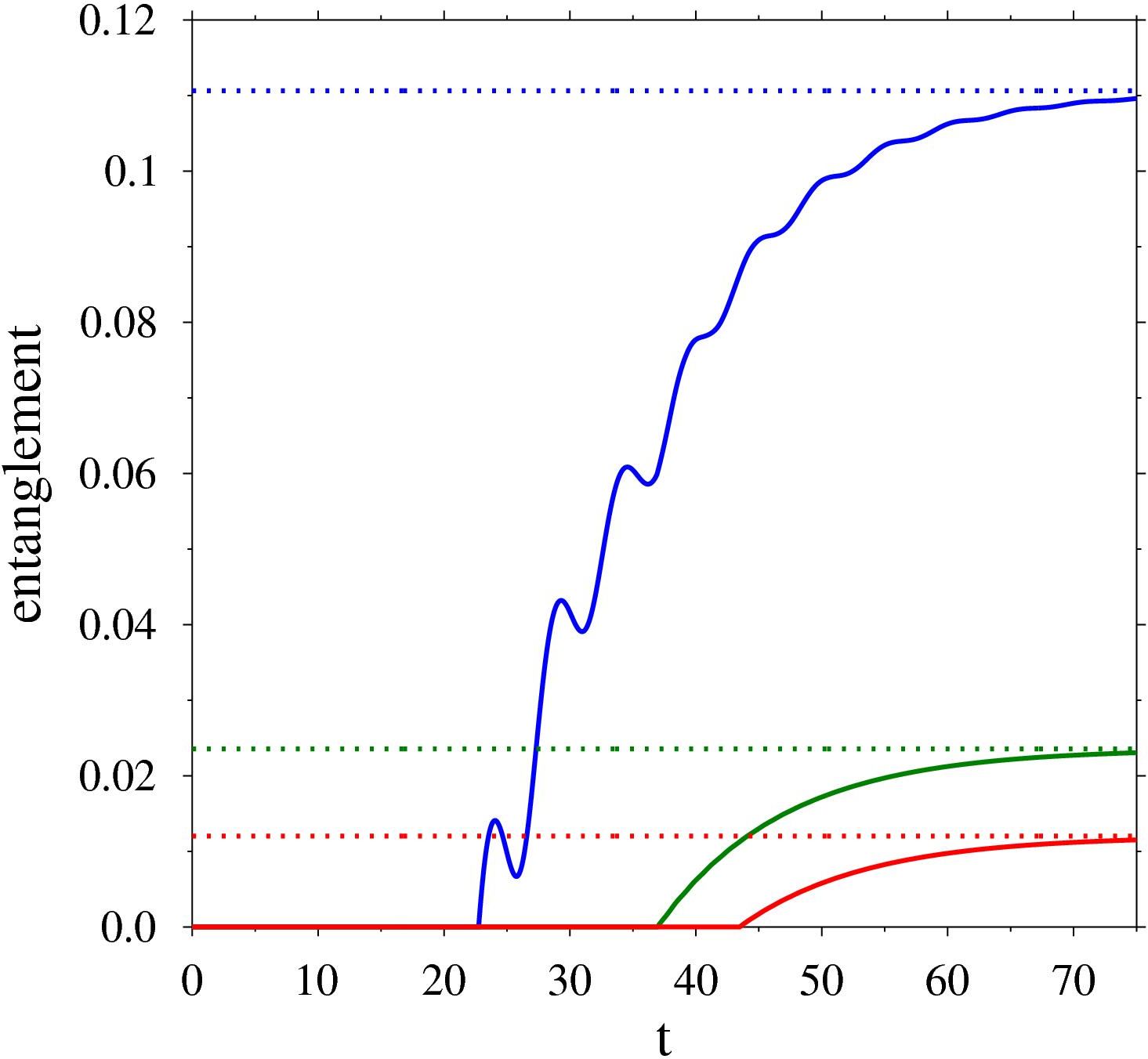}
    \caption{$A$-case transient results: The magnon system is decoupled from the photons. The time evolution of entanglement for $\frac{\sqrt{3}}{2}\cdot2\pi\text{ka} = 0.1$ and for DMI parameters as in Fig.\ref{fig:10} and Fig.\ref{fig:11}. The dotted lines correspond to the stationary values for the individual temperatures. The result is relevant for vdW antiferromagnetics. Throughout the dynamical plots, time is measured in units of $\omega_{\rm ref}^{-1}$, where $\omega_{\rm ref}=|J_1|/\hbar$ is a representative magnon frequency of the mode under consideration.
} \label{fig:12}
\end{figure}
\begin{figure}[h]
    \centering
    \includegraphics[width=0.8\columnwidth]{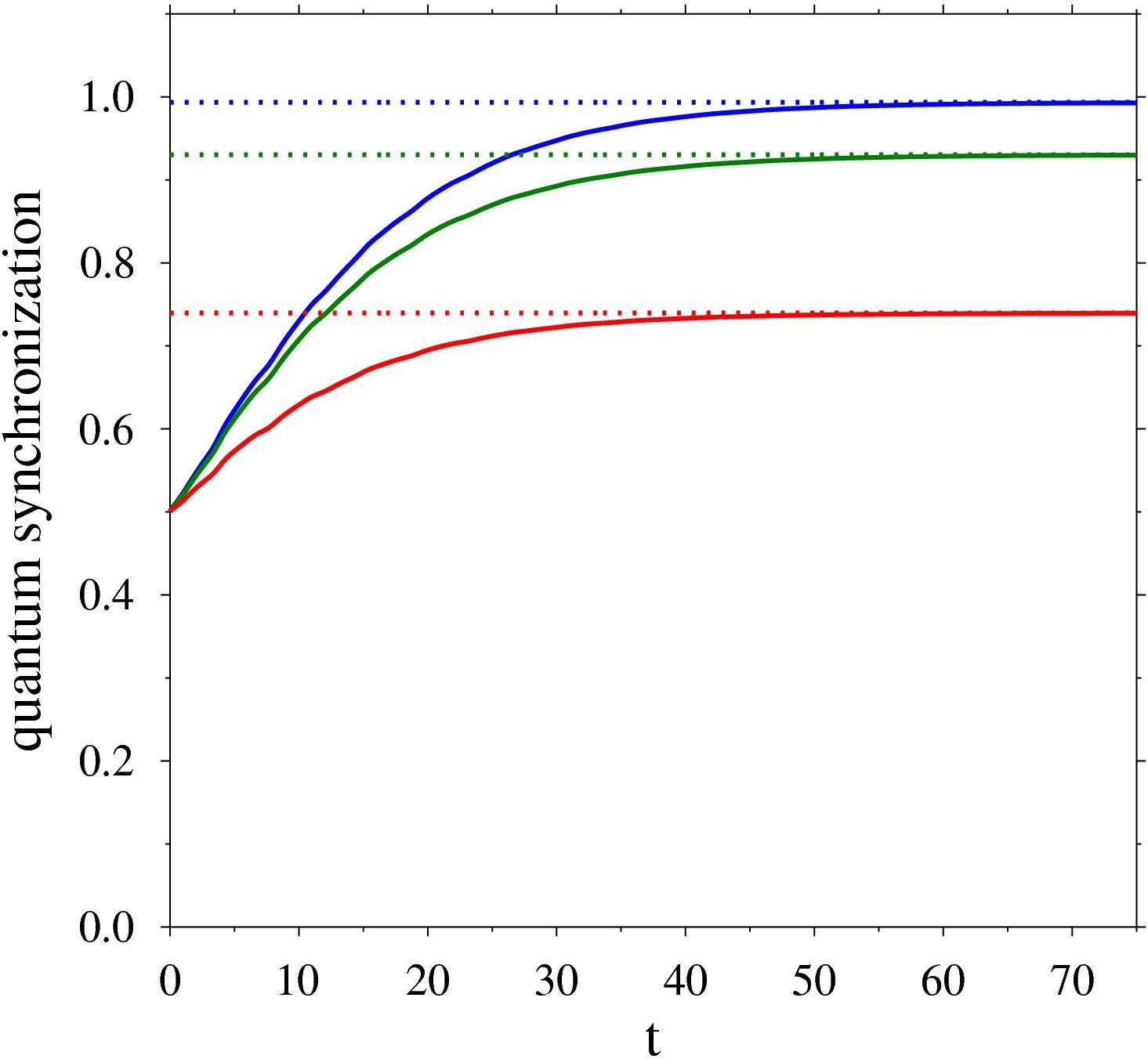}
    \caption{$A$-case transient results: The magnon system is decoupled from the photons. The time evolution of quantum synchronization between top and bottom layer magnons for the same parameters as in Fig.\ref{fig:12}, $\frac{\sqrt{3}}{2}\cdot2\pi\text{ka} = 0.1$. The dotted lines correspond to the stationary values for the individual temperatures. The result is relevant for vdW antiferromagnetics. }
    \label{fig:13}
\end{figure}
\begin{figure}[htbp]
    \centering
    \includegraphics[width=0.8\columnwidth]{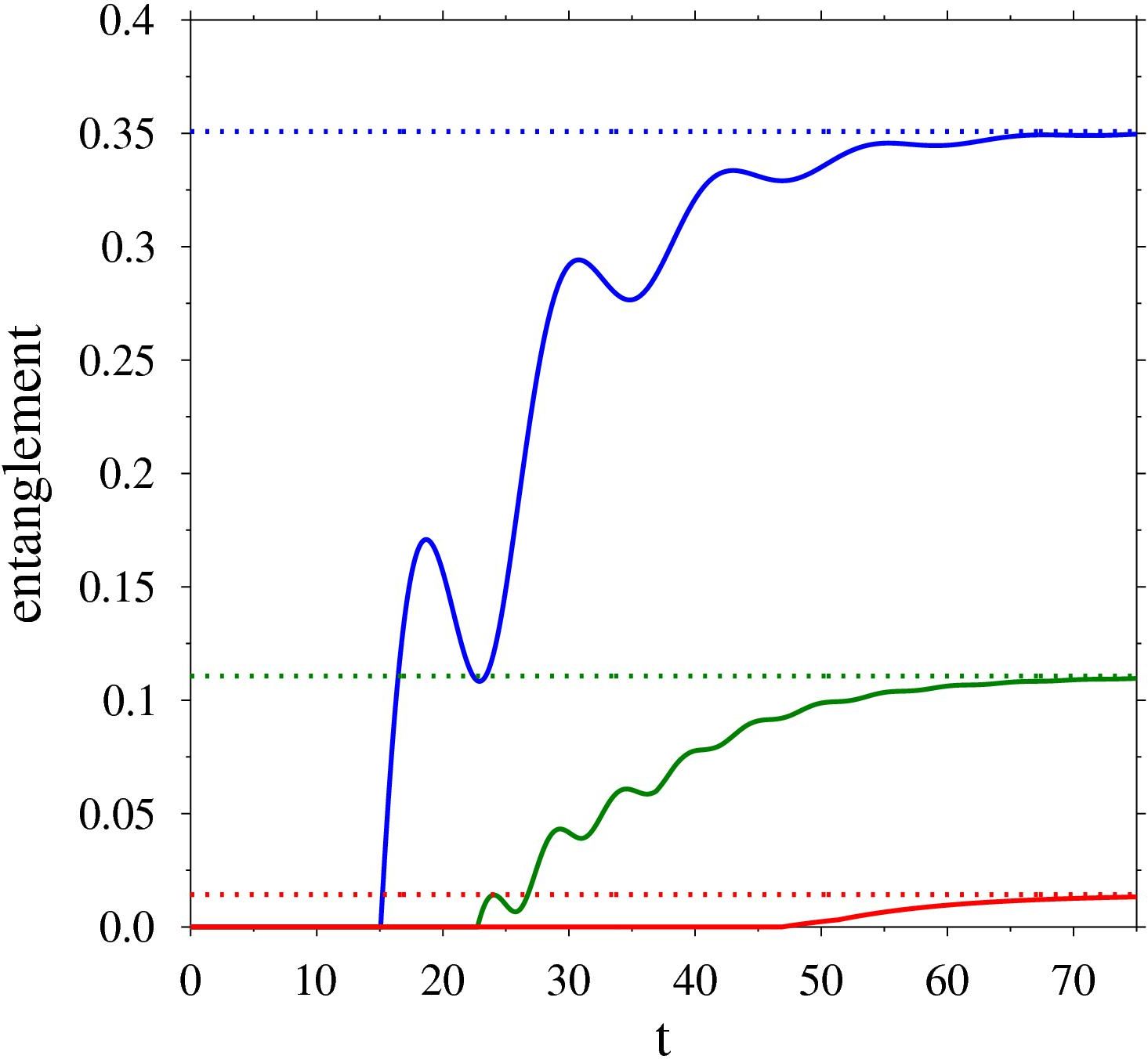}
    \caption{$A$-case transient results: The magnon system is decoupled from the photons.  The time evolution of entanglement for zero temperature, for DMI parameters as in Fig.\ref{fig:10}-Fig.\ref{fig:13}. and for three different values of $\frac{\sqrt{3}}{2}\cdot2\pi\text{ka}$: $\bm k\to 0$ (blue line),  $\frac{\sqrt{3}}{2}\cdot2\pi\text{ka}=0.1$ (green line), $\frac{\sqrt{3}}{2}\cdot2\pi\text{ka}=0.25$ (red line). The dotted lines correspond to the stationary values of entanglement for the individual values of $ka$. The result is relevant for vdW antiferromagnetics.  Throughout the dynamical plots, time is measured in units of $\omega_{\rm ref}^{-1}$, where $\omega_{\rm ref}=|J_1|/\hbar$ is a representative magnon frequency of the mode under consideration.}
    \label{fig:14}
\end{figure}
\begin{figure}[h]
    \centering
    \includegraphics[width=0.8\columnwidth]{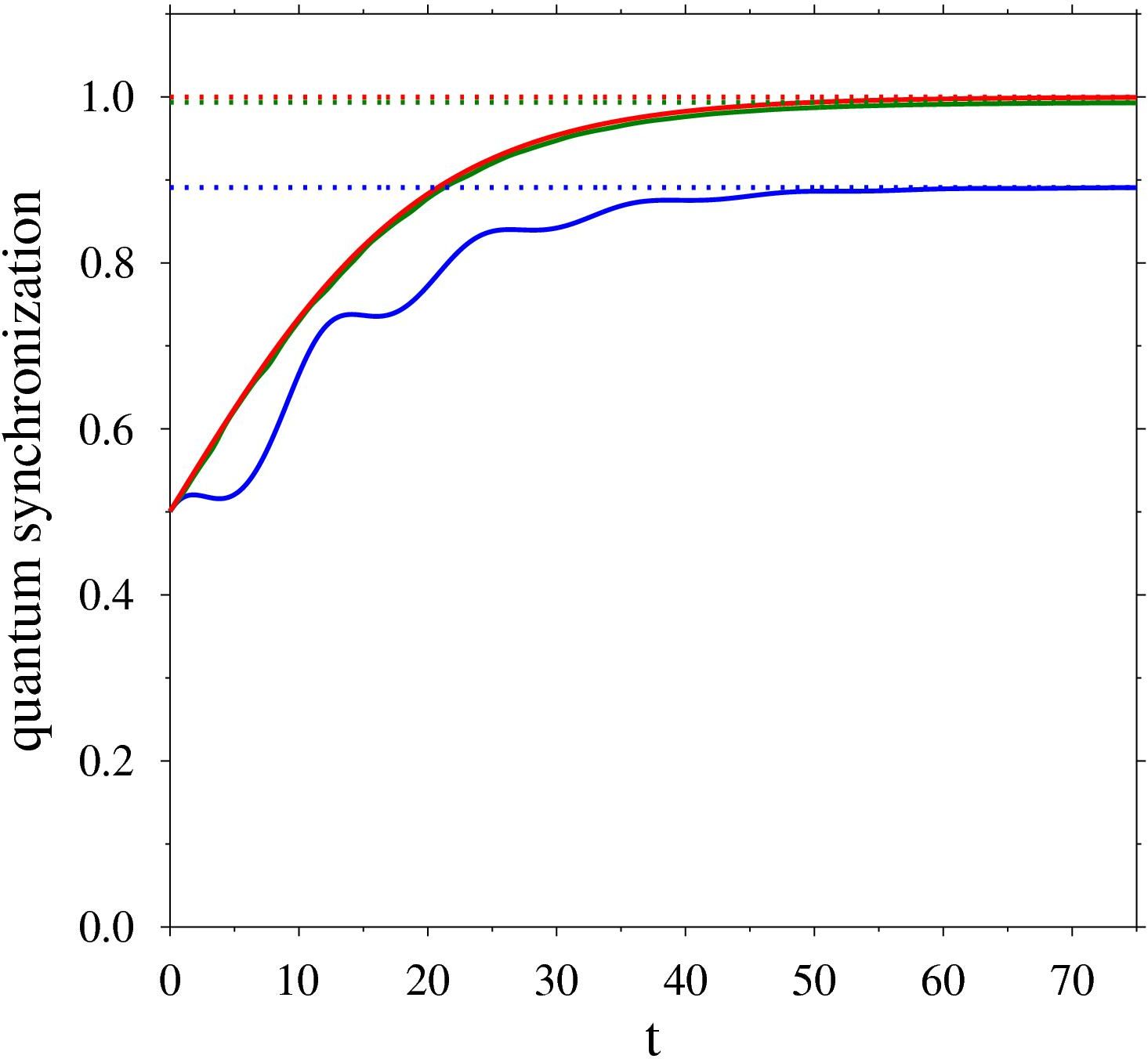}
    \caption{$A$-case transient results: The magnon system is decoupled from the photons.  The time evolution of quantum synchronization for the same parameters as in Fig.\ref{fig:14}, $\bm k\to 0$  (blue line),  $\frac{\sqrt{3}}{2}\cdot2\pi\text{ka}=0.1$ (green line), $\frac{\sqrt{3}}{2}\cdot2\pi\text{ka}=0.25$ (red line). On the graph the red and green lines overlap. The dotted lines correspond to the stationary values for the individual values of $ka$. The result is relevant for vdW antiferromagnetics.}
    \label{fig:15}
\end{figure}
We will proceed and explore quantum entanglement and synchronization for the case of nonuniform precession and magnon propagation for different nonzero wave vectors $\textbf{k}$. The results are plotted in Figs. \ref{fig:12} and \ref{fig:13}. As we see, in the nonzero magnon wavevector case, entanglement remains nonzero even at finite temperatures. Upon relaxation, both entanglement and quantum synchronization approach their steady-state asymptotic values, as shown by the dotted lines. Nevertheless, quantum synchronization reaches the steady state faster than entanglement. In Figs.~\ref {fig:14} and~\ref {fig:15}, we plot the time evolution of entanglement and synchronization at zero temperature for different magnon wave vectors. While at finite temperature, nonzero entanglement is observed only for $\textbf{k}\neq 0$ modes, at zero temperature, the entanglement of $\textbf{k}=0$ is larger. However, perfect synchronization is achieved only for the $\textbf{k}\neq 0$ mode, as shown in Fig.\ref{fig:15}. Therefore, we conclude that quantum synchronization should be considered an independent measure of quantum correlations, distinct from entanglement and the logarithmic negativity in particular. 
\begin{figure*}[htbp]
    \centering
    \includegraphics[width=0.8\textwidth]{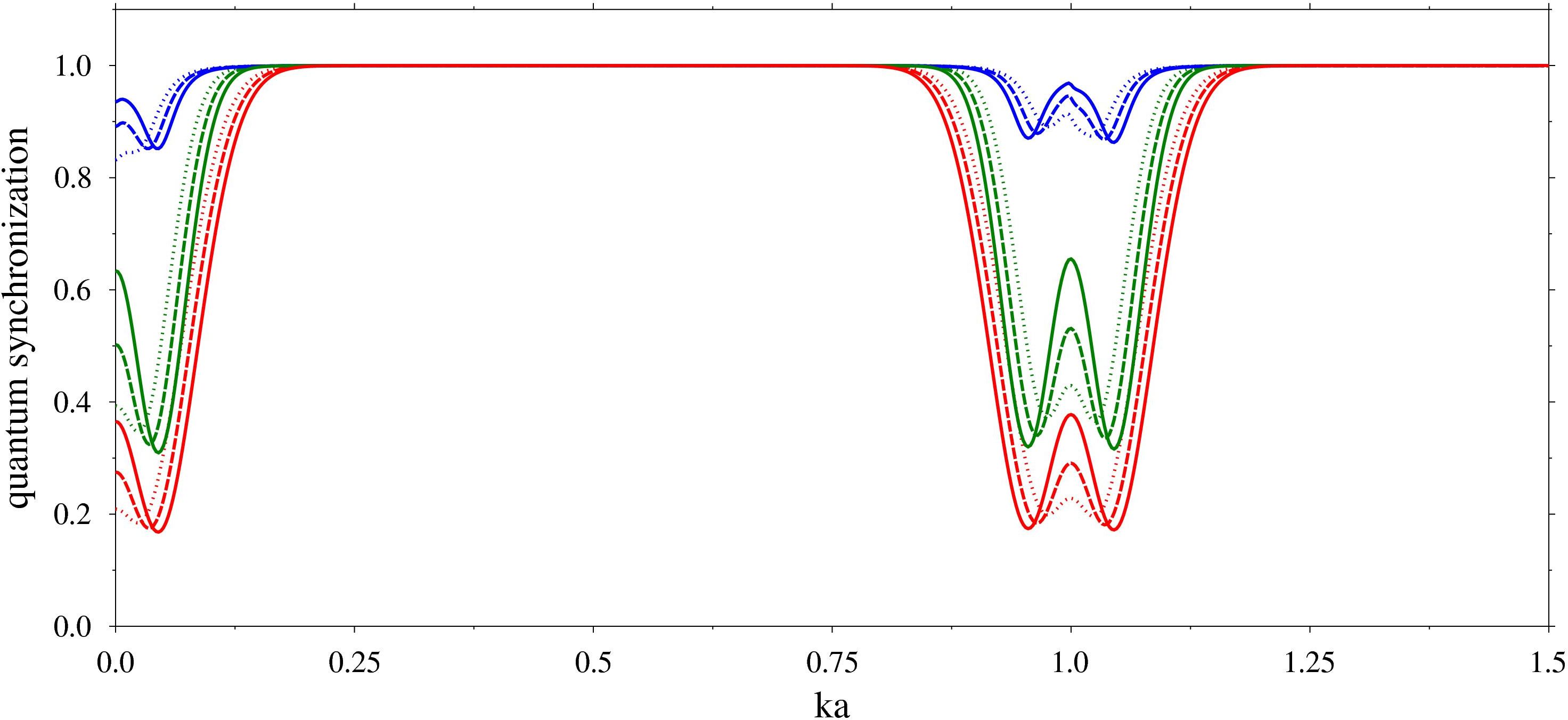}
    \caption{$A$-case synchronization: The magnon system is decoupled from the photons. The quantum synchronization between top and bottom layer magnons. For convenience, here we rescaled $\frac{\sqrt{3}}{2}\cdot2\pi ka\equiv ka$, following the periodicity of the structure factors $\gamma_k$ and $\gamma_k^{DM}$. The dependence of quantum synchronization on $2\pi\text{ka}$ for different temperatures: $T=0$ K (blue lines),  $T=50$ K (green lines),  $T=100$ K (red lines). The $D_y$ parameter is equal to $D_y=3.81$ meV. Solid lines are for $D_z = 2.93$ meV and $d_{||} = 5.0$ meV, dash lines are for $D_z = 1.317$ meV and $d_{||} = 4.0$ meV and dotted lines are for $D_z = 0.245$ meV and $d_{||} = 3.0$ meV. The result is relevant for vdW antiferromagnetics.  Throughout the dynamical plots, time is measured in units of $\omega_{\rm ref}^{-1}$, where $\omega_{\rm ref}$ is a representative magnon frequency of the mode under consideration.}
    \label{fig:16}
\end{figure*}
\begin{figure*}[htbp]
    \centering
    \includegraphics[width=0.8\textwidth]{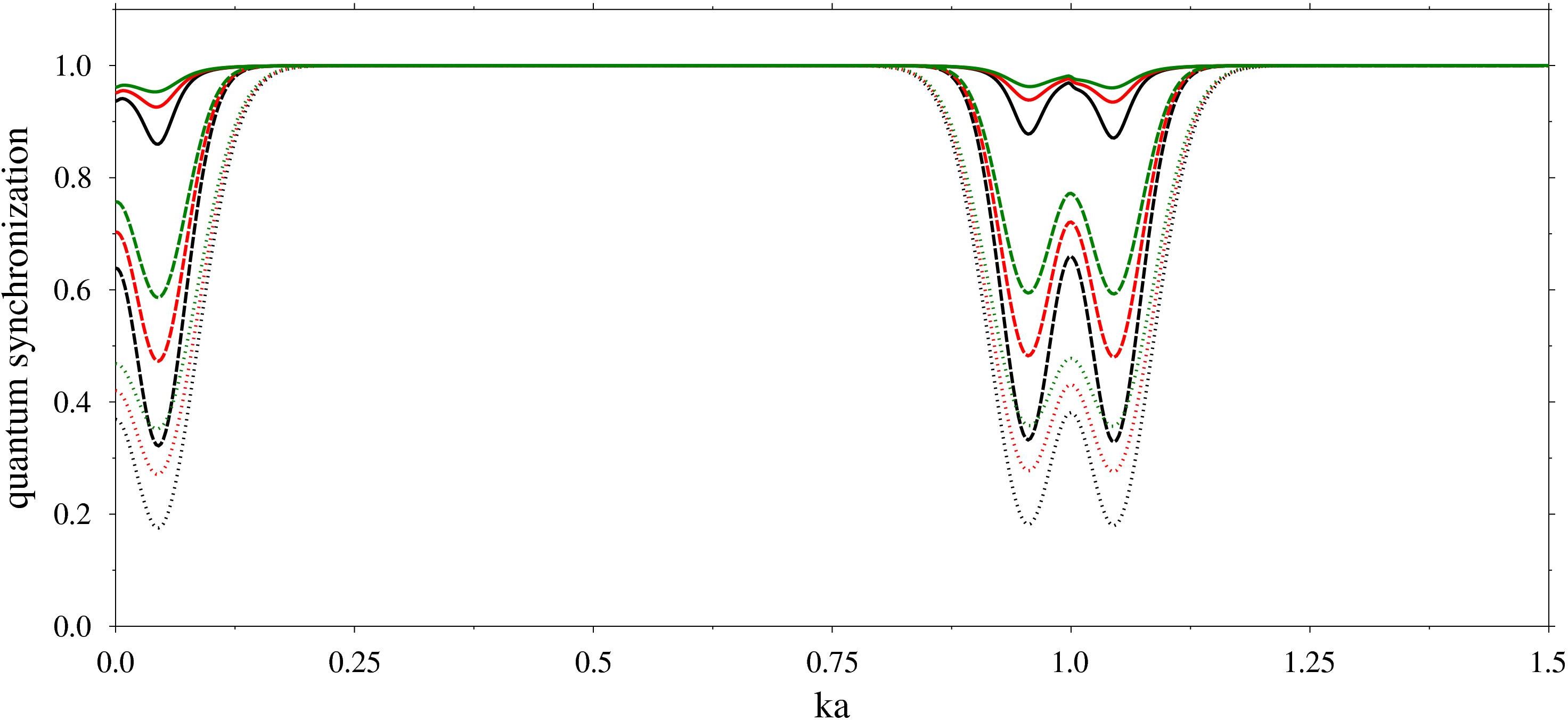}
    \caption{$A$-case synchronization: The magnon system is decoupled from the photons. The quantum synchronization between top and bottom layer magnons. For convenience, here we rescaled $\frac{\sqrt{3}}{2}\cdot2\pi ka\equiv ka$, following the periodicity of the structure factors $\gamma_k$ and $\gamma_k^{DM}$. The dependence of quantum synchronization on $2\pi\text{ka}$ for different temperatures $T=0$ K (solid lines),  $T=50$ K  (dash lines), $T=100$ K  (dotted lines). The $D_y$ parameter is equal to 3.81 meV, $d_{||} = 5.0$ meV, and different $D_z$ equal to  3 meV (black lines), 4 meV (red lines), 5 meV (green lines). The result is relevant for vdW antiferromagnetics. Throughout the dynamical plots, time is measured in units of $\omega_{\rm ref}^{-1}$, where $\omega_{\rm ref}$ is a representative magnon frequency of the mode under consideration. }
    \label{fig:17}
\end{figure*}
Finally, we plot steady-state synchronization profiles, Fig.~\ref {fig:16} and Fig.~\ref {fig:17}, for different temperatures and wave vectors. As we see, the synchronization profile differs from the steady-state entanglement profile (Fig.~\ref {fig:6}, Fig.~\ref{fig:7}). Namely, while entanglement is larger in the vicinity of the edges of the Brillouin zone, quantum synchronization is more efficient in the centre. We proceed with the calculations for the entire system $V$-case and consider entanglement and synchronization for different partitions. The results are shown in Figs.\ref{fig:15new}-\ref{fig:20new}.

\subsection{The entanglement and synchronyzation $V$-case}

We now consider the correlations obtained from the complete six-mode Langevin problem, referred to below as the $V$-case. In this construction, the full $12\times12$ drift matrix is retained when solving the Lyapunov equation. The modes that do not belong to a selected bipartition are traced out only after the full steady-state covariance matrix has been obtained. For example, the collective top-layer--bottom-layer covariance matrix is
\begin{equation}
 \mathcal{V}_{TB}=P_{TB}\mathcal{V}_{\mathrm{full}}P_{TB}^{\mathrm T},
\end{equation}
where $P_{TB}$ selects the quadratures of the four magnetic modes
\begin{equation}
 \{T_+,T_-,B_+,B_-\}.
\end{equation}
The logarithmic negativity is then calculated by partially transposing either the top- or bottom-layer sector of $V_{TB}$ and using the complete symplectic spectrum of the resulting $8\times8$ matrix.
Consequently, the photon modes are absent from the final reduced state but their dynamical influence on the magnetic subsystem is fully retained.

\begin{figure*}[htbp]
\centering
\includegraphics[width=0.9\textwidth]{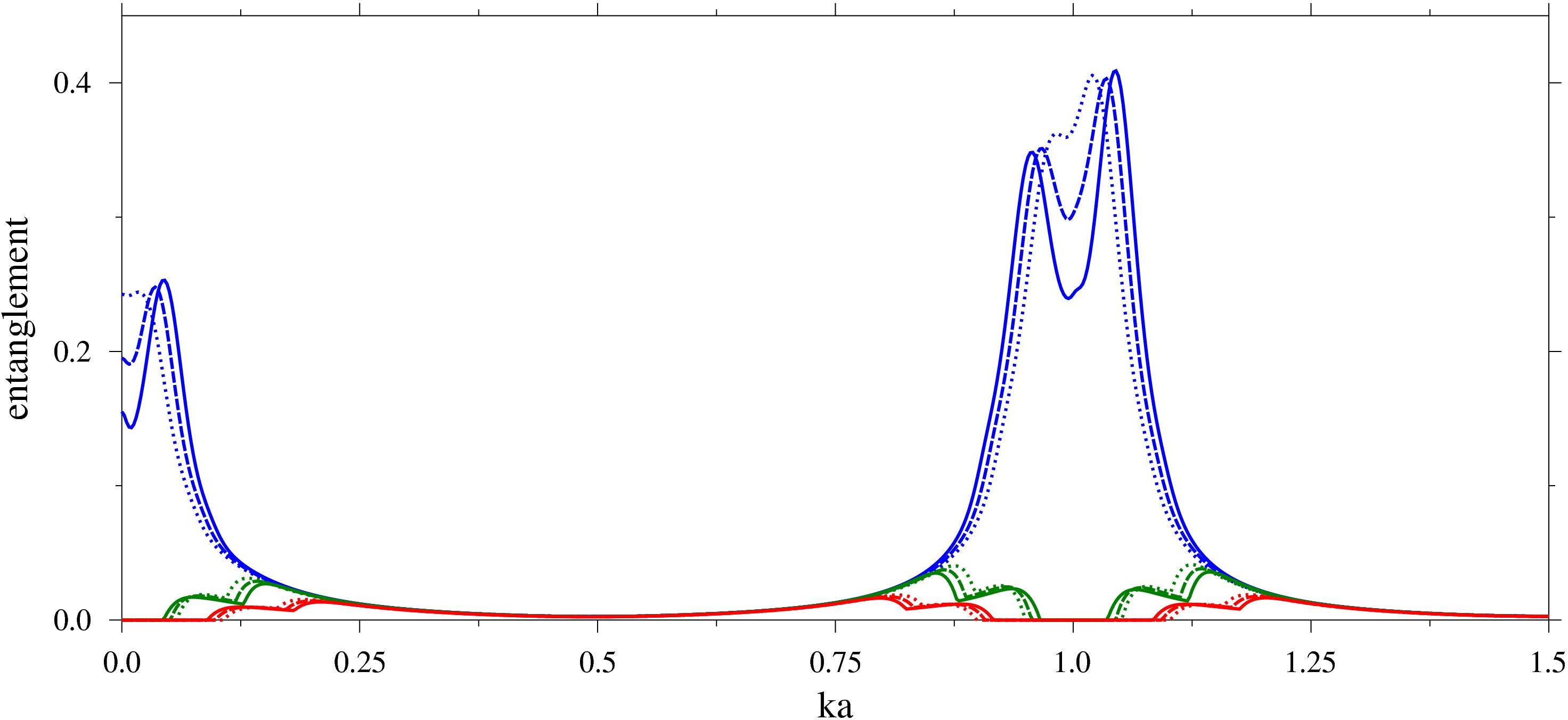}
\caption{$V$-case collective entanglement, partition $E_N\!\left(\{T_{+k},T_{-k}\}\,\big|\,\{B_{+k},B_{-k}\}\right)$. The dependence of the collective magnon logarithmic negativity on the magnon wave vector $2\pi\text{ka}$ for different temperatures $T=0$ K (blue lines), $T=50$ K  (green lines),  $T=100$ K  (red lines), $k_x=k$. For convenience, here we rescaled $\frac{\sqrt{3}}{2}\cdot2\pi ka\equiv ka$, following the periodicity of the structure factors $\gamma_k$ and $\gamma_k^{DM}$. The anisotropy parameter $D_y$  is equal to $3.81$ meV. Other parameters are $J_1=-14.85$~meV, $J_2=0.38$~meV, $\hbar\gamma_m=1.0$~meV, $\hbar\gamma_c=2.0$~meV, and $G=0.1|J_1|$.  The lattice constant $a=3.59\r{A}$, $J_1$=-14.85 meV. Solid lines are plotted for $D_z = 2.93$ meV and $d_{||} = 5.0$ meV. Dashed lines are plotted for $D_z = 1.317$ meV and $d_{||} = 4.0$ meV. Dotted lines are plotted for $D_z = 0.245$ meV and $d_{||} = 3.0$ meV.   The plotted temperatures and energy parameters correspond to the vdW parameter set.}
    \label{fig:15new}
\end{figure*}

Figure~\ref{fig:15new} presents the collective interlayer logarithmic negativity obtained in this way. We note that in the $V$-case, we do not exclude the particular interaction terms from the total Hamiltonian. Thus, all interaction terms contribute to the dynamics and stochastic quantum Langevin equations. We see that competition between different interaction terms reduces the width of the entangled regions. In particular,  the pronounced enhancements appearing in the  $A$-case Fig.~\ref{fig:6} near the boundaries of the Brillouin zone are also preserved for the $V$-case. At finite temperatures, entanglement is not zero only for the finite-momentum magnons, i.e., for small but finite $ak$ and for $ak\approx \pi$.

\begin{figure*}[htbp]
    \centering
    \includegraphics[width=0.9\textwidth]{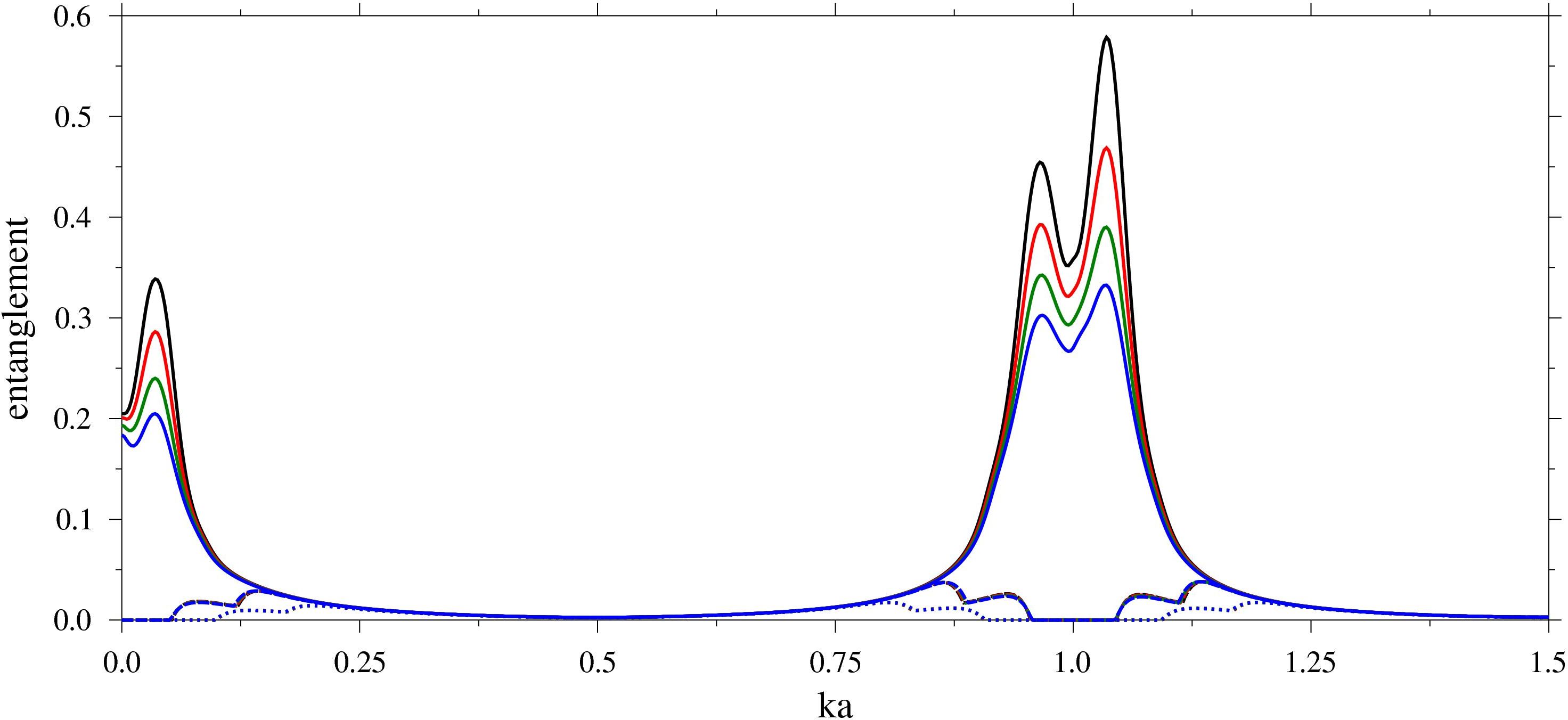}
\caption{$V$-case collective entanglement, partition $E_N\!\left(\{T_{+k},T_{-k}\}\,\big|\,\{B_{+k},B_{-k}\}\right)$. The dependence of the collective magnon logarithmic negativity.  on the wave vector for different temperatures  $T=0$ K (solid lines),  $T=50$ K (dashed lines),  $T=100$ K  (dot lines), $k_x=k$. For convenience, here we rescaled $\frac{\sqrt{3}}{2}\cdot2\pi ka\equiv ka$, following the periodicity of the structure factors $\gamma_k$ and $\gamma_k^{DM}$.  Other parameters are $J_1=-14.85$~meV, $J_2=0.38$~meV, $\hbar\gamma_m=1.0$~meV, $\hbar\gamma_c=2.0$~meV, and $G=0.1|J_1|$. The lattice constant $a=3.59\r{A}$. The intra-layer Dzyaloshinskii-Moriya interaction constant $d_{||} = 4.0$ meV, and magnetic anisotropy constants $D_z = 1.317$ meV. The values of the magnetic anisotropy constant $D_y$ are equal to $D_y=2$ meV (black lines), $D_y=3$ meV (red lines), $D_y=4$ meV (green lines), and $D_y=5$ meV (blue lines).  The result is relevant for vdW antiferromagnetics.}
    \label{fig:20}
\end{figure*}

Fig.\ref{fig:20} isolates the role of the easy-plane anisotropy $D_y$ while keeping $d_{\parallel}$ and $D_z$ fixed. In the complete covariance treatment, $D_y$ has a weak influence on the broad valley of marginal near-zero entanglement, but it has a pronounced effect in the narrow wave-vector regions where the hybridized spectrum produces maximal entanglement. At zero temperature, increasing $D_y$ raises the entanglement near these maximum.

\begin{figure*}[htbp]
    \centering
    \includegraphics[width=0.9\textwidth]{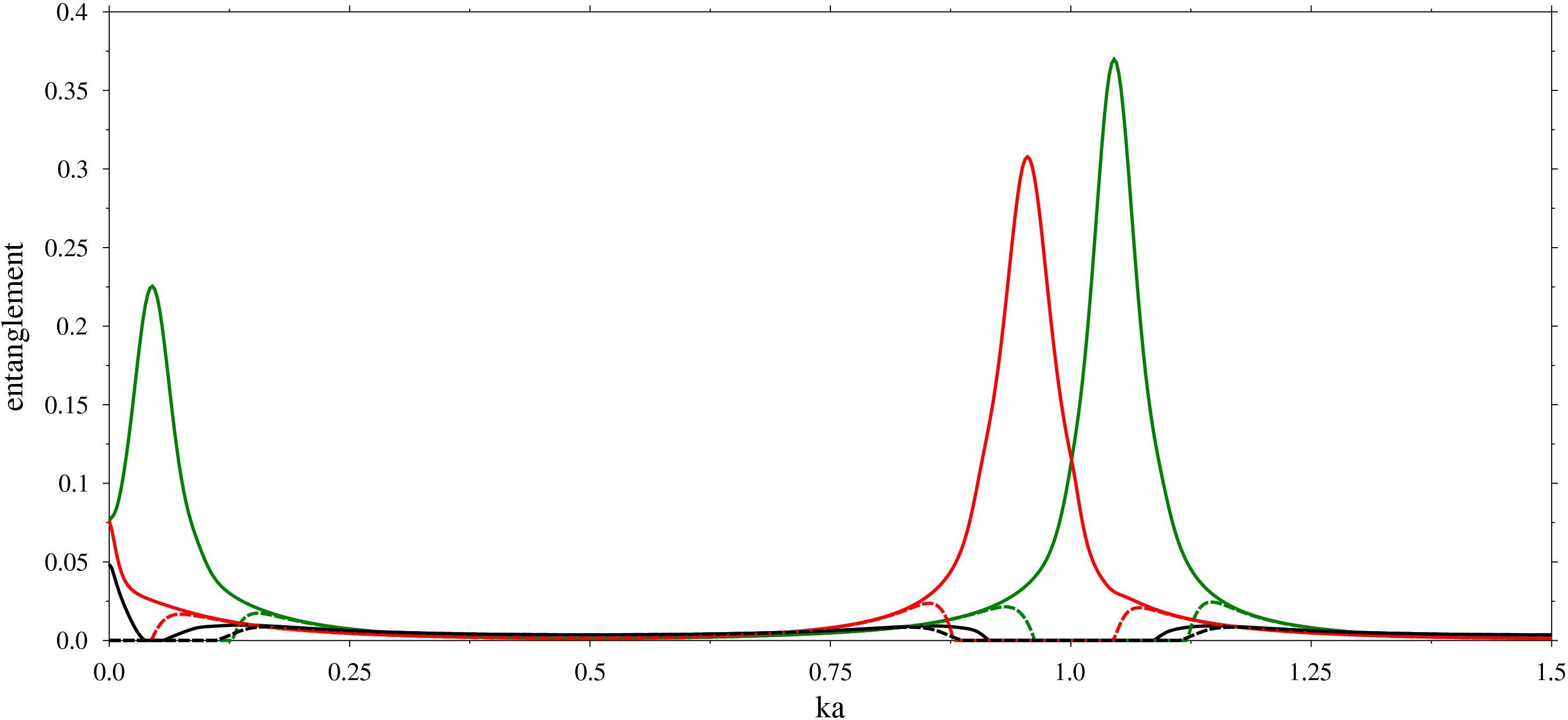}
    \caption{$V$-case pairwise magnon-magnon entanglement: Logarithmic negativity is calculate for particular modes. The dependence of the entanglement on the magnon wave $2\pi\text{ka}$. For convenience, here we rescaled $\frac{\sqrt{3}}{2}\cdot2\pi ka\equiv ka$, following the periodicity of the structure factors $\gamma_k$ and $\gamma_k^{DM}$. For the following partitions of the covariance matrix: $E_N\left(\{T_{+k}\}\,\big|\{B_{-k}\}\right)$ (green lines), $E_N\left(\{T_{-k}\}\,\big|\{B_{+k}\}\right)$ (red lines), $E_N\left(\{T_{+k}\}\big|\{T_{-k}\}\right)$ and $E_N\left(\{B_{+k}\}\big|\{B_{-k}\}\right)$ (black lines). For different temperatures $T=0$ K  (solid lines), $T=50$ K  (dash lines), $T=100$ K  (dotted lines). Constants and DMI parameters are the same as in Fig \ref{fig:8}. The entanglement is equal to zero for $E_{TB}^{++}$, $E_{TB}^{--}$, $E_{TC}^{++}$, $E_{TC}^{--}$, $E_{BC}^{++}$, $E_{BC}^{--}$ and $E_{CC}^{+-}$.  The plotted temperatures and energy parameters correspond to the vdW parameter set. } 
    \label{fig:21}
\end{figure*}

The pairwise magnon--magnon logarithmic negativities extracted from the full covariance matrix are shown in Fig.\ref{fig:21}. For each pair, the other four modes are traced out only after the complete six-mode steady state has been calculated. The dominant correlations are concentrated near the edges of the displayed wave-vector interval and are strongly suppressed by temperature. Compared with the corresponding truncated two-mode $A$-case results in Fig.\ref{fig:8}, we see that the peak values dependence on the magnon wave vector are the same. The two direction-related groups of curves exhibit different maxima on opposite sides of the interval, consistently with the nonreciprocal magnon spectrum. This directional asymmetry is consistent with a DMI effect.

\begin{figure*}[htbp]
    \centering
    \includegraphics[width=0.8\textwidth]{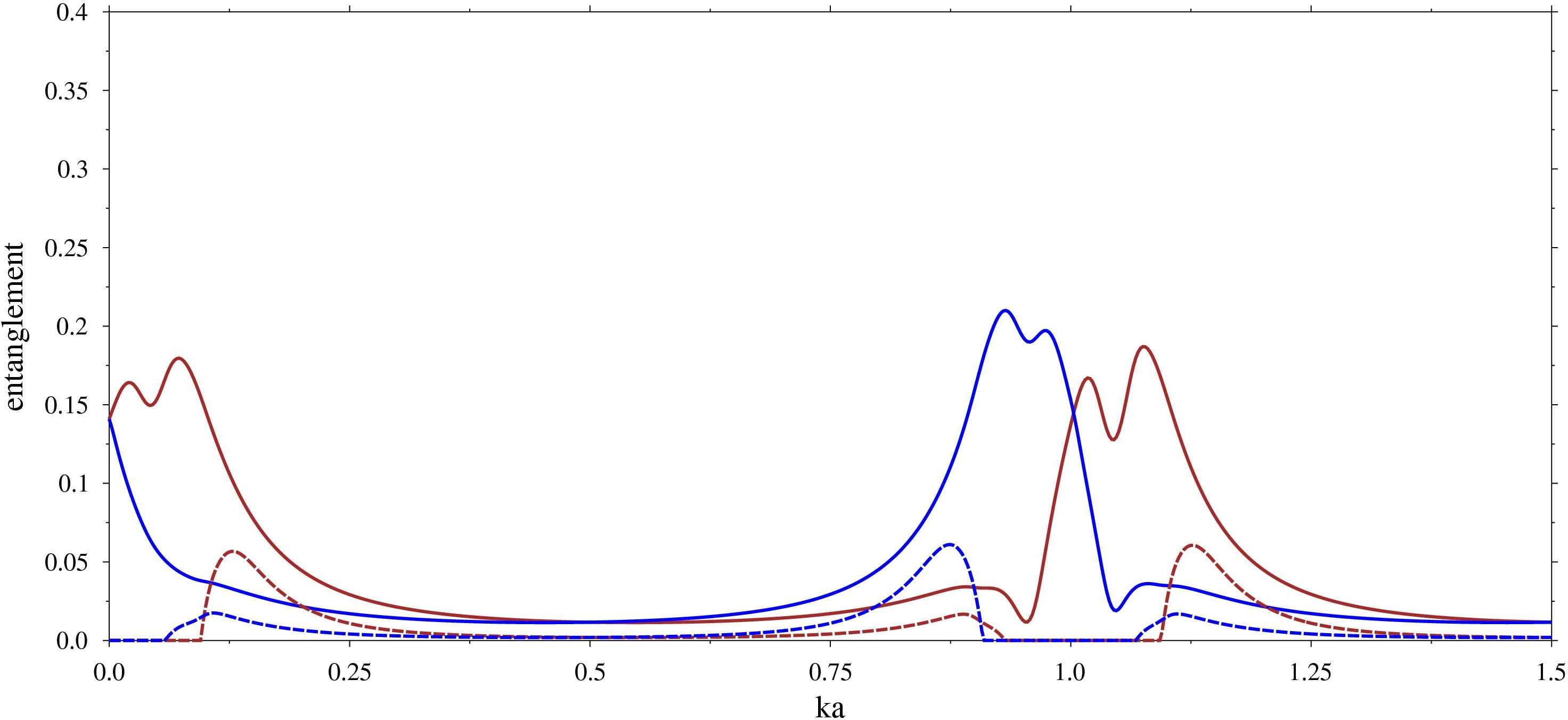}
    \caption{ $V$-case pairwise magnon-photon entanglement:  V-case pairwise magnon--photon entanglement. The full $(12\times12)$ Lyapunov equation is solved first, and all modes except the selected magnon--photon pair are subsequently traced out from the stationary covariance matrix. Brown curves represent $E_N(T_{+k}|C_{-k})=E_N(B_{-k}|C_{+k})$, whereas blue curves represent $E_N(T_{-k}|C_{+k})=E_N(B_{+k}|C_{-k})$. Solid and dashed curves correspond to $T=0$ and $50$~K, respectively. The plotted temperatures and energy parameters correspond to the vdW parameter set.}
    \label{fig:22}
\end{figure*}

Now we can summarize the difference between the two different $A$-case and $V$-case methodologies: In the $A$-case Figs.\ref{fig:6}-\ref{fig:17} and in the $V$-case  Figs.\ref{fig:15new}-\ref{fig:20}., the maximal entanglement values in both cases are observed for the non-zero magnon wave vector regions.  Two-mode entanglement in the $A$ and $V$ cases, Figs.\ref{fig:8}-\ref{fig:22} also show identical features. 
Entanglement is slightly smaller in $V$-case, as compared to $A$-case, meaning the destructive role of multimode interactions for entanglement. 

\begin{figure*}[htbp]
    \centering
    \includegraphics[width=0.8\textwidth]{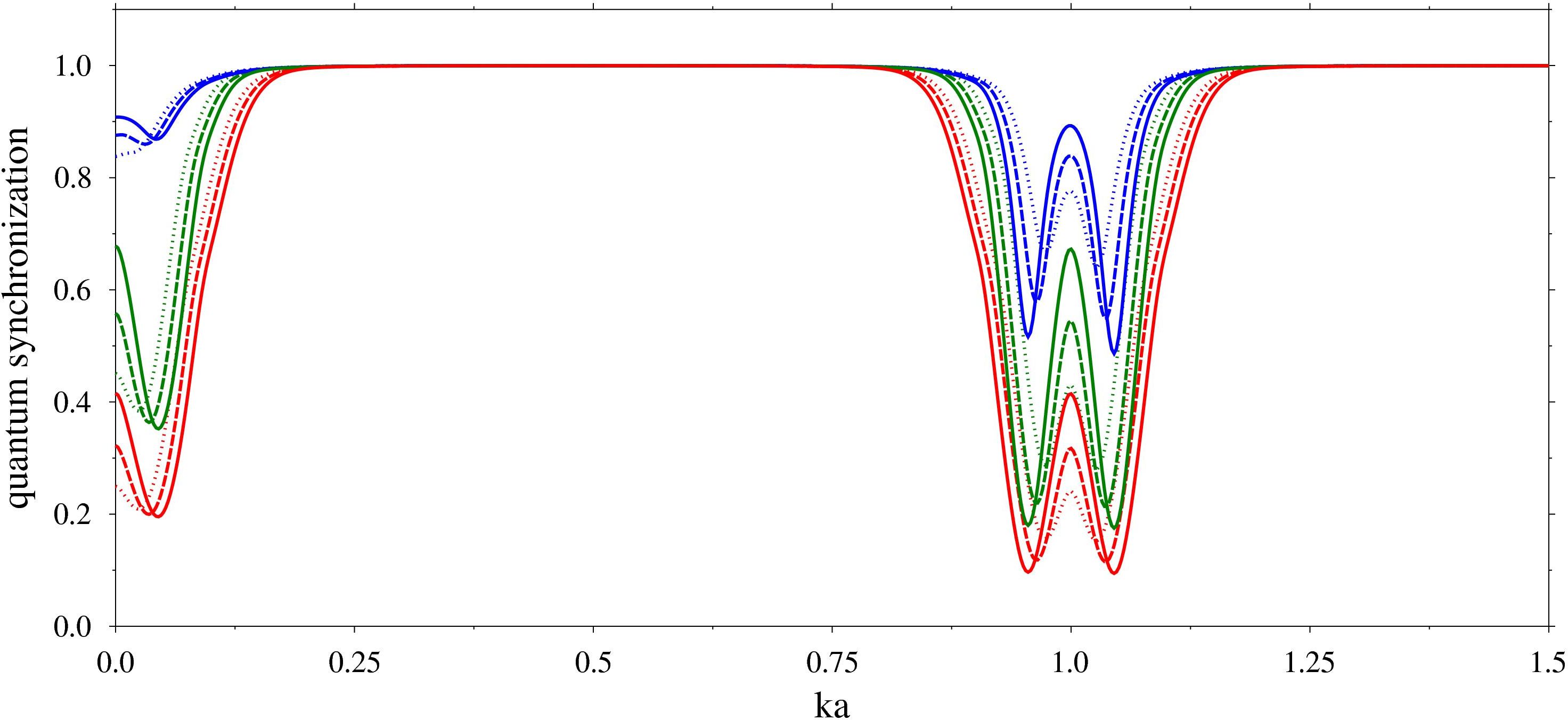}
    \caption{$V$-case synchronization: The photon modes are traced from covariance matrix. The quantum synchronization between top and bottom layer magnons. For convenience, here we rescaled $\frac{\sqrt{3}}{2}\cdot2\pi ka\equiv ka$, following the periodicity of the structure factors $\gamma_k$ and $\gamma_k^{DM}$. The dependence of quantum synchronization on $2\pi\text{ka}$ for different temperatures $T=0$ K (blue lines),  $T=50$ K (green lines),  $T=100$ K (red lines). The $D_y$ parameter is equal to $D_y=3.81$ meV. Solid lines are for $D_z = 2.93$ meV and $d_{||} = 5.0$ meV, dash lines are for $D_z = 1.317$ meV and $d_{||} = 4.0$ meV and dotted lines are for $D_z = 0.245$ meV and $d_{||} = 3.0$ meV. The result is relevant for vdW antiferromagnetics.  Throughout the dynamical plots, time is measured in units of $\omega_{\rm ref}^{-1}$, where $\omega_{\rm ref}$ is a representative magnon frequency of the mode under consideration.}
    \label{fig:19}
\end{figure*}

\begin{figure*}[htbp]
    \centering
    \includegraphics[width=0.8\textwidth]{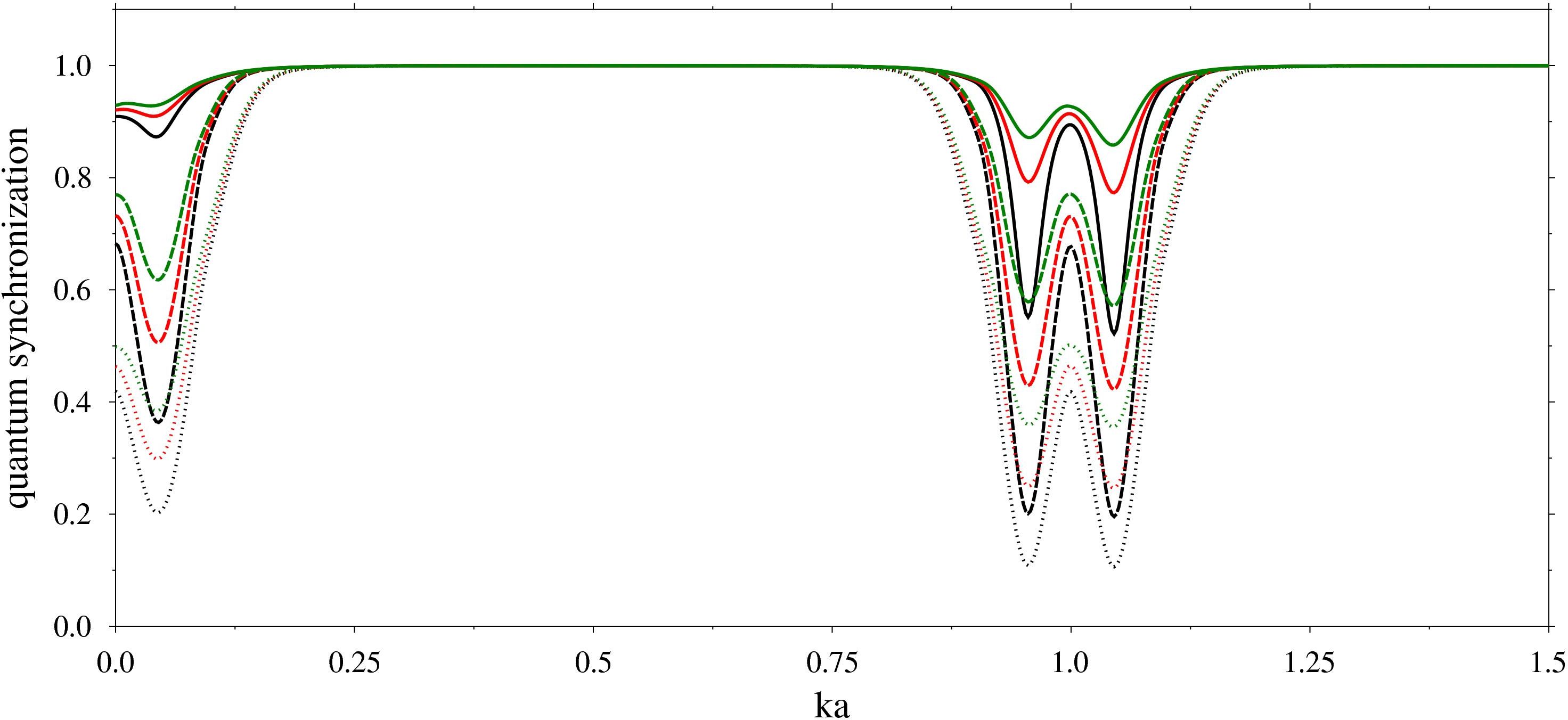}
    \caption{The $V$-case. The photon modes are traced from covariance matrix. The quantum synchronization between top and bottom layer magnons. For convenience, here we rescaled $\frac{\sqrt{3}}{2}\cdot2\pi ka\equiv ka$, following the periodicity of the structure factors $\gamma_k$ and $\gamma_k^{DM}$. The dependence of quantum synchronization on $2\pi\text{ka}$ for different temperatures $T=0$K (solid lines),  $T=50$ K  (dash lines), $T=100$ K  (dotted lines). The $D_y$ parameter is equal to 3.81 meV, $d_{||} = 5.0$ meV, and different $D_z$ equal to  3 meV (black lines), 4 meV (red lines), 5 meV (green lines). The result is relevant for vdW antiferromagnetics. Throughout the dynamical plots, time is measured in units of $\omega_{\rm ref}^{-1}$, where $\omega_{\rm ref}$ is a representative magnon frequency of the mode under consideration.}
    \label{fig:20new}
\end{figure*}

Figs.\ref{fig:19}-\ref{fig:20new} shows the steady-state synchronization diagnostic calculated from the full covariance matrix $V$-case. Its wave-vector profile broadly follows the synchronization pattern obtained in $A$-case Figs.\ref{fig:16}-\ref{fig:17}: synchronization approaches its upper bound over the broad central region and is suppressed in the vicinity of the edges. At finite temperature, the synchronization diagnostic can remain appreciable in regions where the logarithmic negativity has already vanished. This does not imply residual entanglement; rather, it confirms that synchronization and logarithmic negativity probe different combinations of covariance-matrix elements. Thus, taken together, Figs.~\ref{fig:6}--\ref{fig:20new} show that the truncated effective model captures the qualitative wave-vector structure of the correlations, whereas the complete covariance treatment is required for their quantitative magnitude, thermal robustness, and distribution among the different bipartitions. The full-covariance results, together with the critical temperatures summarized in Table~I, should therefore be regarded as the principal physical predictions of the present work. The $A$-case results remain useful as a comparison with deliberately truncated effective models and for identifying the interaction channels responsible for particular features.

\section{Critical temperature}

\begin{table*}[t]
\caption{Formal threshold temperatures $T_c^{\mathrm{ent}}$ (K) at which the specified logarithmic negativity vanishes. The upper panel is obtained by solving the full $12\times12$ covariance problem and tracing out unwanted modes ($V$-case); the lower panel is obtained from separately truncated drift matrices in which the unwanted modes and their couplings are removed ($A$-case).  The latter results describe effective reduced-mode models and are not partial traces of the full six-mode state. $TB$, $TC$, $BC$ correspond to the collective logarithmic negativity between magnetic layers, between top, bottom magnetic layers and photons respectively.  The collective columns denote the bipartitions $T|B=\{T_+,T_-\}|\{B_+,B_-\}$, $T|C=\{T_+,T_-\}|\{C_+,C_-\}$, and $B|C=\{B_+,B_-\}|\{C_+,C_-\}$. The column $E_N(V)$ corresponds to the critical temperature for collective logarithmic negativity of the entire six mode system. In $A$ reduced case, to calculate $E_N$ we truncate the system, decouple four magnon modes from two photon modes and do calculations for $(8\times8)$ problem. In $V$ reduced case, to calculate $E_N(V)$ we solve dynamics of entire $(12\times12)$ problem and from obtained $(12\times12)$ covariance matrix solution, eliminate rows and lines associated with the photon modes. Multimode logarithmic negativities are calculated from the complete symplectic spectrum of the partially transposed covariance matrix, whereas the standard two-mode invariant formula is used for the $4\times4$ pairwise states.  A zero entry means that modes are disentangled even at zero temperature.  The parameters $D_y$, $D_z$, and $d_{\parallel}$ are in
meV; $D_z$ is adjusted together with $d_{\parallel}$ to preserve the collinear ground state. Common parameters are $J_1=-14.85$~meV, $J_2=0.38$~meV,
$\hbar\gamma_m=1.0$~meV, $\hbar\gamma_c=2.0$~meV, the photon frequency $\hbar\omega_{q}=\hbar\omega_{-q}=0.5|J_1|$, and $G=0.1|J_1|$. The values are formal thresholds of the quadratic spin-wave model and are physically relevant only below the magnetic ordering temperature and within the low-excitation regime}.\vspace{0.2cm}\\
\label{tab:Tc_full}
\resizebox{\textwidth}{!}{%
\begin{tabular}{ccc|c|ccc|ccccccccccccccc}
\hline\hline
$D_y$ & $D_z$ & $d_\parallel$ & $E_N$ & $TB$ & $TC$ & $BC$ &
$T_+T_-$ & $B_+B_-$ & $T_+B_-$ & $T_-B_+$ & $T_+C_-$ & $T_-C_+$ &
$B_+C_-$ & $B_-C_+$ & $T_+B_+$ & $T_-B_-$ & $T_+C_+$ & $T_-C_-$ &
$B_+C_+$ & $B_-C_-$ & $C_+C_-$ \\
\hline\vspace{0.1cm}\\
\multicolumn{22}{c}{\textbf{The critical temperatures of the model ($V$-reduced case)}}\\  
\hline\vspace{0.1cm}\\
0.0 & 0.245 & 3.0 & 129.0 & 339.6 & 128.6 & 128.6 &   0.0 &   0.0 & 339.5 & 339.5 & 127.1 & 127.1 & 127.1 & 127.1 & 0.0 & 0.0 & 0.0 & 0.0 & 0.0 & 0.0 & 28.2 \\
1.0 & 0.245 & 3.0 & 129.0 & 340.2 & 128.5 & 128.5 & 270.0 & 270.0 & 340.2 & 340.2 & 126.9 & 126.9 & 126.9 & 126.9 & 0.0 & 0.0 & 0.0 & 0.0 & 0.0 & 0.0 & 28.2 \\
2.0 & 0.245 & 3.0 & 129.1 & 340.8 & 128.1 & 128.1 & 357.8 & 357.8 & 340.7 & 340.7 & 126.2 & 126.2 & 126.2 & 126.2 & 0.0 & 0.0 & 0.0 & 0.0 & 0.0 & 0.0 & 28.2 \\
3.0 & 0.245 & 3.0 & 128.7 & 341.3 & 127.6 & 127.6 & 396.7 & 396.7 & 341.1 & 341.1 & 125.1 & 125.1 & 125.1 & 125.1 & 0.0 & 0.0 & 0.0 & 0.0 & 0.0 & 0.0 & 28.2 \\
4.0 & 0.245 & 3.0 & 128.2 & 341.8 & 126.8 & 126.8 & 423.9 & 423.9 & 341.4 & 341.4 & 123.6 & 123.6 & 123.6 & 123.6 & 0.0 & 0.0 & 0.0 & 0.0 & 0.0 & 0.0 & 28.2 \\
5.0 & 0.245 & 3.0 & 127.6 & 342.2 & 125.8 & 125.8 & 445.4 & 445.4 & 341.5 & 341.5 & 121.8 & 121.8 & 121.8 & 121.8 & 0.0 & 0.0 & 0.0 & 0.0 & 0.0 & 0.0 & 28.2 \\
\hline
0.0 & 1.317 & 4.0 & 129.0 & 340.9 & 128.6 & 128.6 &   0.0 &   0.0 & 340.9 & 340.9 & 127.1 & 127.1 & 127.1 & 127.1 & 0.0 & 0.0 & 0.0 & 0.0 & 0.0 & 0.0 & 28.2 \\
1.0 & 1.317 & 4.0 & 129.1 & 341.6 & 128.5 & 128.5 & 271.2 & 271.2 & 341.6 & 341.6 & 126.9 & 126.9 & 126.9 & 126.9 & 0.0 & 0.0 & 0.0 & 0.0 & 0.0 & 0.0 & 28.2 \\
2.0 & 1.317 & 4.0 & 129.1 & 342.2 & 128.1 & 128.1 & 359.2 & 359.2 & 342.1 & 342.1 & 126.2 & 126.2 & 126.2 & 126.2 & 0.0 & 0.0 & 0.0 & 0.0 & 0.0 & 0.0 & 28.2 \\
3.0 & 1.317 & 4.0 & 128.7 & 342.7 & 127.6 & 127.6 & 398.3 & 398.3 & 342.5 & 342.5 & 125.1 & 125.1 & 125.1 & 125.1 & 0.0 & 0.0 & 0.0 & 0.0 & 0.0 & 0.0 & 28.2 \\
4.0 & 1.317 & 4.0 & 128.2 & 343.2 & 126.8 & 126.8 & 425.5 & 425.5 & 342.7 & 342.7 & 123.6 & 123.6 & 123.6 & 123.6 & 0.0 & 0.0 & 0.0 & 0.0 & 0.0 & 0.0 & 28.2 \\
5.0 & 1.317 & 4.0 & 127.6 & 343.6 & 125.8 & 125.8 & 447.1 & 447.1 & 342.9 & 342.9 & 121.8 & 121.8 & 121.8 & 121.8 & 0.0 & 0.0 & 0.0 & 0.0 & 0.0 & 0.0 & 28.2 \\
\hline
0.0 & 2.930 & 5.0 & 129.0 & 343.0 & 128.6 & 128.6 &   0.0 &   0.0 & 343.0 & 343.0 & 127.1 & 127.1 & 127.1 & 127.1 & 0.0 & 0.0 & 0.0 & 0.0 & 0.0 & 0.0 & 28.2 \\
1.0 & 2.930 & 5.0 & 129.1 & 343.7 & 128.5 & 128.5 & 272.9 & 272.9 & 343.6 & 343.6 & 126.9 & 126.9 & 126.9 & 126.9 & 0.0 & 0.0 & 0.0 & 0.0 & 0.0 & 0.0 & 28.2 \\
2.0 & 2.930 & 5.0 & 129.1 & 344.2 & 128.2 & 128.2 & 361.4 & 361.4 & 344.2 & 344.2 & 126.2 & 126.2 & 126.2 & 126.2 & 0.0 & 0.0 & 0.0 & 0.0 & 0.0 & 0.0 & 28.2 \\
3.0 & 2.930 & 5.0 & 128.7 & 344.8 & 127.6 & 127.6 & 400.6 & 400.6 & 344.5 & 344.5 & 125.1 & 125.1 & 125.1 & 125.1 & 0.0 & 0.0 & 0.0 & 0.0 & 0.0 & 0.0 & 28.1 \\
4.0 & 2.930 & 5.0 & 128.2 & 345.2 & 126.8 & 126.8 & 427.9 & 427.9 & 344.8 & 344.8 & 123.6 & 123.6 & 123.6 & 123.6 & 0.0 & 0.0 & 0.0 & 0.0 & 0.0 & 0.0 & 28.1 \\
5.0 & 2.930 & 5.0 & 127.6 & 345.6 & 125.8 & 125.8 & 449.6 & 449.6 & 344.9 & 344.9 & 121.8 & 121.8 & 121.8 & 121.8 & 0.0 & 0.0 & 0.0 & 0.0 & 0.0 & 0.0 & 28.1 \\
\hline\vspace{0.2cm}\\
\multicolumn{22}{c}{\textbf{Critical temperatures for the truncated effective model ($A$-reduced case)}} \vspace{0.2cm}\\
\hline
0.0 & 0.245 & 3.0 & 129.0 & 390.2 & 129.0 & 129.0 &   0.0 &   0.0 & 390.2 & 390.2 & 156.9 & 156.9 & 156.9 & 156.9 & 0.0 & 0.0 & 0.0 & 0.0 & 0.0 & 0.0 & 0.0 \\
1.0 & 0.245 & 3.0 & 129.0 & 390.9 & 128.8 & 128.8 & 369.3 & 369.3 & 390.9 & 390.9 & 156.9 & 156.9 & 156.9 & 156.9 & 0.0 & 0.0 & 0.0 & 0.0 & 0.0 & 0.0 & 0.0 \\
2.0 & 0.245 & 3.0 & 129.1 & 391.5 & 128.5 & 128.5 & 407.2 & 407.2 & 391.6 & 391.6 & 156.9 & 156.9 & 156.9 & 156.9 & 0.0 & 0.0 & 0.0 & 0.0 & 0.0 & 0.0 & 0.0 \\
3.0 & 0.245 & 3.0 & 128.7 & 392.1 & 127.9 & 127.9 & 433.4 & 433.4 & 392.3 & 392.3 & 156.9 & 156.9 & 156.9 & 156.9 & 0.0 & 0.0 & 0.0 & 0.0 & 0.0 & 0.0 & 0.0 \\
4.0 & 0.245 & 3.0 & 128.2 & 392.7 & 127.1 & 127.1 & 454.4 & 454.4 & 393.0 & 393.0 & 156.9 & 156.9 & 156.9 & 156.9 & 0.0 & 0.0 & 0.0 & 0.0 & 0.0 & 0.0 & 0.0 \\
5.0 & 0.245 & 3.0 & 127.6 & 393.2 & 126.1 & 126.1 & 472.1 & 472.1 & 393.7 & 393.7 & 156.9 & 156.9 & 156.9 & 156.9 & 0.0 & 0.0 & 0.0 & 0.0 & 0.0 & 0.0 & 0.0 \\
\hline
0.0 & 1.317 & 4.0 & 129.0 & 391.7 & 129.0 & 129.0 &   0.0 &   0.0 & 391.7 & 391.7 & 156.9 & 156.9 & 156.9 & 156.9 & 0.0 & 0.0 & 0.0 & 0.0 & 0.0 & 0.0 & 0.0 \\
1.0 & 1.317 & 4.0 & 129.1 & 392.4 & 128.9 & 128.9 & 370.7 & 370.7 & 392.4 & 392.4 & 156.9 & 156.9 & 156.9 & 156.9 & 0.0 & 0.0 & 0.0 & 0.0 & 0.0 & 0.0 & 0.0 \\
2.0 & 1.317 & 4.0 & 129.1 & 393.0 & 128.5 & 128.5 & 408.7 & 408.7 & 393.1 & 393.1 & 156.9 & 156.9 & 156.9 & 156.9 & 0.0 & 0.0 & 0.0 & 0.0 & 0.0 & 0.0 & 0.0 \\
3.0 & 1.317 & 4.0 & 128.7 & 393.6 & 127.9 & 127.9 & 435.1 & 435.1 & 393.8 & 393.8 & 156.9 & 156.9 & 156.9 & 156.9 & 0.0 & 0.0 & 0.0 & 0.0 & 0.0 & 0.0 & 0.0 \\
4.0 & 1.317 & 4.0 & 128.2 & 394.2 & 127.1 & 127.1 & 456.0 & 456.0 & 394.5 & 394.5 & 156.9 & 156.9 & 156.9 & 156.9 & 0.0 & 0.0 & 0.0 & 0.0 & 0.0 & 0.0 & 0.0 \\
5.0 & 1.317 & 4.0 & 127.6 & 394.7 & 126.1 & 126.1 & 473.9 & 473.9 & 395.2 & 395.2 & 156.9 & 156.9 & 156.9 & 156.9 & 0.0 & 0.0 & 0.0 & 0.0 & 0.0 & 0.0 & 0.0 \\
\hline
0.0 & 2.930 & 5.0 & 129.0 & 393.9 & 129.0 & 129.0 &   0.0 &   0.0 & 393.9 & 393.9 & 156.9 & 156.9 & 156.9 & 156.9 & 0.0 & 0.0 & 0.0 & 0.0 & 0.0 & 0.0 & 0.0 \\
1.0 & 2.930 & 5.0 & 129.1 & 394.6 & 128.9 & 128.9 & 372.8 & 372.8 & 394.6 & 394.6 & 156.9 & 156.9 & 156.9 & 156.9 & 0.0 & 0.0 & 0.0 & 0.0 & 0.0 & 0.0 & 0.0 \\
2.0 & 2.930 & 5.0 & 129.1 & 395.2 & 128.5 & 128.5 & 411.1 & 411.1 & 395.3 & 395.3 & 156.9 & 156.9 & 156.9 & 156.9 & 0.0 & 0.0 & 0.0 & 0.0 & 0.0 & 0.0 & 0.0 \\
3.0 & 2.930 & 5.0 & 128.7 & 395.8 & 127.9 & 127.9 & 437.5 & 437.5 & 396.0 & 396.0 & 156.9 & 156.9 & 156.9 & 156.9 & 0.0 & 0.0 & 0.0 & 0.0 & 0.0 & 0.0 & 0.0 \\
4.0 & 2.930 & 5.0 & 128.2 & 396.4 & 127.1 & 127.1 & 458.6 & 458.6 & 396.7 & 396.7 & 156.9 & 156.9 & 156.9 & 156.9 & 0.0 & 0.0 & 0.0 & 0.0 & 0.0 & 0.0 & 0.0 \\
5.0 & 2.930 & 5.0 & 127.6 & 396.9 & 126.1 & 126.1 & 476.5 & 476.5 & 397.4 & 397.4 & 156.9 & 156.9 & 156.9 & 156.9 & 0.0 & 0.0 & 0.0 & 0.0 & 0.0 & 0.0 & 0.0 \\
\hline\hline
\end{tabular}}
\end{table*}

Table I summarizes the critical temperatures for all considered collective and pairwise bipartitions obtained by solving the full six-mode Lyapunov equation and subsequently reducing the resulting covariance matrix. Threshold temperatures are maximized over the all possible magnon wave vectors $T_c^{X|Y}=\sup\left\{T:\max_{k\in{\rm BZ}}E_N^{X|Y}(k,T)>\varepsilon\right\}$. How robust entanglement is with respect to temperature is defined by the critical temperature. i.e., the maximal temperature above which modes are disentangled. In this section, we study critical temperatures for all possible types of entanglement in the entire (i.e., $V$-case) and truncated effective (i.e., $A$-case) models. Table~I compares the entanglement threshold temperatures obtained by two different constructions.  In the $V$-case calculation, we first solve the full six-mode Lyapunov equation, i.e., obtain the $(12\times12)$ covariance matrix and subsequently trace out the unwanted modes at the covariance-matrix level.  In this case, the retained subsystem still contains the influence of the eliminated modes through the correlations generated by the complete dynamics.  By contrast, in the truncated model $A$-case calculation, the unwanted modes and their coupling blocks are removed from the drift matrix before solving the Lyapunov equation.  The latter procedure defines an effective truncated model in which the eliminated modes are physically absent or dynamically decoupled.  The two sets of threshold temperatures therefore need not coincide.

The collective magnon-photon $E_N$ entanglement, the interlayer magnon-magnon and magnon-photon entanglements $TB$, $TC$, $BC$, are sensitive to the method used ($A$-case, $V$-case).  The $V$-case threshold critical temperatures, depending on the sets of parameters, range from $126$ to $450$~K, whereas the corresponding $A$-reduced result ranges from $129.0$ to $477$~K. Thus the gap between predicted critical temperatures is quite small. The same trend we see for all possible two-mode partitions, i.e., $T_\pm T_\mp$,  $T_\pm B_\mp$,  $B_\pm B_\mp$, $T_\pm C_\mp$, $B_\pm C_\mp$, the difference between critical temperatures predicted by the $A$-case and $B$-case methods is again small and in some cases marginal. We note that dependence of entanglement on the magnon wave vector shows the same trend. Namely, in the $A$-case is slightly higher than in $V$-case. The more interesting effect concerns the critical temperature of the entanglement between left-right propagating photons. As we see in $A$-case approach photons are disentangled even at zero temperature, while in $V$-case, the critical temperature is finite, meaning that photon-photon entanglement is mediated though the interaction with magnons. 

\begin{figure}[hbt!]
\centering
\includegraphics[width=\columnwidth]{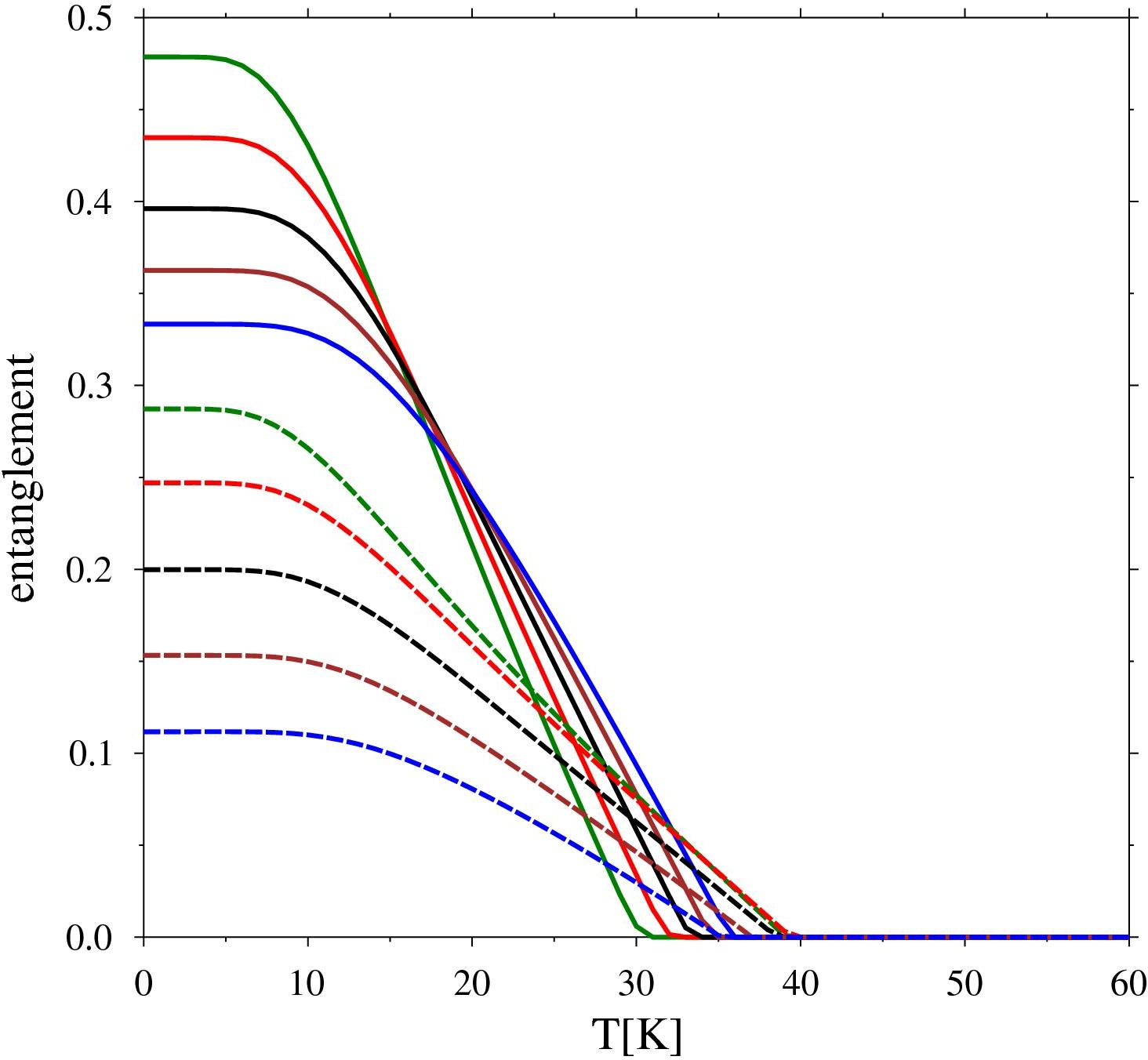}
\caption{The steady-state collective interlayer logarithmic negativity as a function of temperature. The critical temperatures for $\bm k\to 0$  (solid lines and Eq.(B1)),  and $\bm k=0$ (dashed lines, and Eq.(B2)) are within the interval 30--40 K. $D_y=1.0$meV (green), $D_y=2.0$meV (red), $D_y=3.0$meV (black), $D_y=4.0$meV (brown), $D_y=5.0$meV (blue). Other parameters are $J_1=-14.85$~meV, $J_2=0.38$~meV, $\omega_q^c=\omega_{-q}^c=\omega_0=0.5|J_1|$, $G=0.1|J_1|$, $d_{||} = 3.0$ meV, $D_z = 0.245$ meV. }
    \label{Critical temperatures for}
\end{figure}

In Fig.\ref{Critical temperatures for} we plot the steady-state collective interlayer logarithmic negativity
as a function of temperature. The solid curves show
\begin{eqnarray}
E_N^{(k\rightarrow 0)}=\lim_{k\rightarrow 0}E_N\!\left(\{T_{+k},T_{-k}\}\middle|
\{B_{+k},B_{-k}\}\right),  
\end{eqnarray}
obtained by solving the full finite-$k$ $(12\times12)$ Lyapunov problem with the drift matrix in Eq.~(B1) and tracing out the two photon modes after the stationary covariance matrix has been found. The dashed curves show the strictly uniform result
\begin{eqnarray}
    E_N^{(0)}=E_N(T_0|B_0),
\end{eqnarray}
obtained from the $(6\times6)$ drift matrix in Eq.~(B2), with the single cavity mode traced out after solving the Lyapunov equation. Because the $\bm k\rightarrow0$ construction retains two distinct
counterpropagating sectors, whereas the strict $\bm k=0$ problem contains only one magnon mode per layer, their absolute logarithmic negativities need not coincide. Their entanglement threshold temperatures nevertheless lie in the common range $30$--$40$~K.

Finally, we note: If any entries in Table~I exceed the the N\'eel temperature for particular materials vdW AFMs should be interpreted as formal entanglement threshold temperatures of the fixed quadratic Gaussian model and the limit of the Holstein--Primakoff approximation used. In real materials, the magnetic order and the model parameters themselves change with temperature, and the spin-wave description ceases to apply at the magnetic ordering temperature
$T_{\mathrm{ord}}$, e.g., the N\'eel temperature.  The experimentally meaningful survival range is therefore bounded by
\begin{equation}
 T<\min\!\left(T_c^{\mathrm{ent}},T_{\mathrm{ord}}
 \right).
\end{equation}

\section{Micromagnetic simulations}

Synthetic antiferromagnets (SAFs) and van der Waals (vdW) antiferromagnets realize compensated magnetic order in two very different ways. In a SAF, two ferromagnetic layers are separated by a thin metallic spacer and coupled antiparallel by an oscillatory interlayer exchange interaction, most often through Ru, Ir, or Cr. In a vdW antiferromagnet, by contrast, the order is intrinsic to the layered crystal and can survive down to a few layers or even a monolayer. The comparison is scientifically useful: SAFs emphasize device engineering and tunable dynamics, whereas vdW systems expose the microscopic roles of stacking, anisotropy, electron correlation, and reduced dimensionality. The canonical SAF materials are Co/Ru/Co, Co/Cr/Co, and Fe/Cr/Fe. Parkin \textit{et al.} \cite{PhysRevLett.64.2304} showed that the interlayer exchange and magnetoresistance oscillate with spacer thickness, establishing the Ruderman--Kittel--Kasuya--Yosida picture for magnetic multilayers and identifying antiferromagnetically coupled thickness windows in Co/Ru, Co/Cr, and Fe/Cr superlattices \cite{PhysRevLett.64.2304}. Experimentally, the antiferromagnetic state is recognized by a small remanent moment, a large saturation field, and reduced stray fields. In technologically relevant amorphous stacks such as CoFeB/Ru/CoFeB, the dynamic response is equally characteristic: a fully compensated SAF exhibits an acoustic mode, in which the two layers precess in phase, and an optical mode, in which they precess out of phase. Broadband ferromagnetic resonance measurements have pushed this optical mode above 20~GHz even at zero applied field, highlighting why SAFs are attractive for high-frequency spintronics \cite{PhysRevApplied.13.034035}. For GHz synthetic antiferromagnetic, $\omega_{\rm ref}\sim 2\pi\times(10$–$100)$ GHz corresponds to timescales in the picosecond–nanosecond range. Thus, the van der Waals and synthetic-antiferromagnet realizations operate at different absolute energy and temperature scales. The temperatures quoted in the correlation figures correspond to the van der Waals parameter set. A GHz synthetic-antiferromagnet implementation requires independently selected cavity frequencies, coupling strengths, linewidths, and a correspondingly lower bath temperature. In particular, the room-temperature values shown for the van der Waals parameter set are not room-temperature predictions for a microwave synthetic antiferromagnet.
\begin{figure}[hbt!]
\centering
\includegraphics[width=\columnwidth]{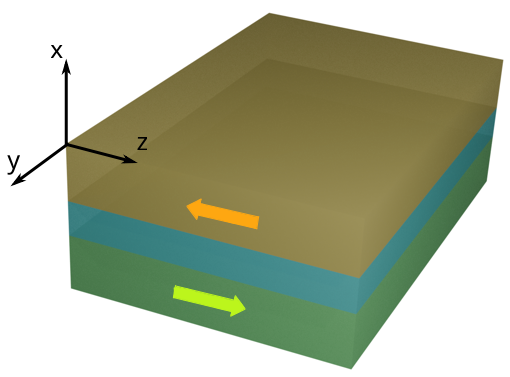}
\caption{The structural schematic plot of the prototype SAF, i.e., antiferromagnetically coupled two ferromagnetic layers. Ground state spin orientation of the bottom layer is assumed along the $\textbf{z}$-axis while that of the top layer is along $-\textbf{z}$ axis. Thin nonmagnetic spacer is placed between ferromagnetic layers}
    \label{Fig:1plus}
\end{figure}
The prototype SAF material is shown in Fig.\ref{Fig:1plus}.
The micromagnetic simulations presented in this section with the purpose to demonstrate properties of the layer resolved magnon spectrum when magnons are excited locally either by microwave or via the nano-antenna.  The simulations have two complementary purposes.  First, Figs.~22 and 23 test the central spectral ingredient of the analytical treatment: magnons propagate along $\bm x$, which is perpendicular to the equilibrium N\'eel vector, and DMI produces opposite nonreciprocal shifts in the two layers.  Second, Figs.~24 and 25 demonstrate finite-wave-vector excitation by a spatially structured microwave field.  In those figures the imposed field $H_m\bm e_y\sin(\omega t-k_z z)$ launches a mode along $\bm z$; this second geometry is included as an alternative non-analytic magnon dispersion case (the analytic result  Eq.(\ref{magneticfourth}) corresponds to the magnons propagating along the $\textbf{x}$ axis) and is not used as a quantitative input to the analytical $\bm x$-directed Langevin calculation.  We distinguish $k_x$ and $k_z$ explicitly below and no longer identify the two simulation geometries. We excite magnons locally via a localized microwave field $h_a \vec{e}_y \sin(\omega_h t)/(\omega_ht)$ applied at $x=0$ and study the dispersion relations for magnons propagating along $\textbf{x}$ axis, in the presence and absence of the DMI interaction. We also study magnon dispersion relations for a nonlocal problem, i.e., magnons interacting with the magnetic component of the electromagnetic field acting on the entire AFM system. We note that the localized microwave field mimics the effect of a nanoantenna, and we consider it for its experimental relevance. 
 \begin{figure}[htbp]
	\includegraphics[width=0.5\textwidth]{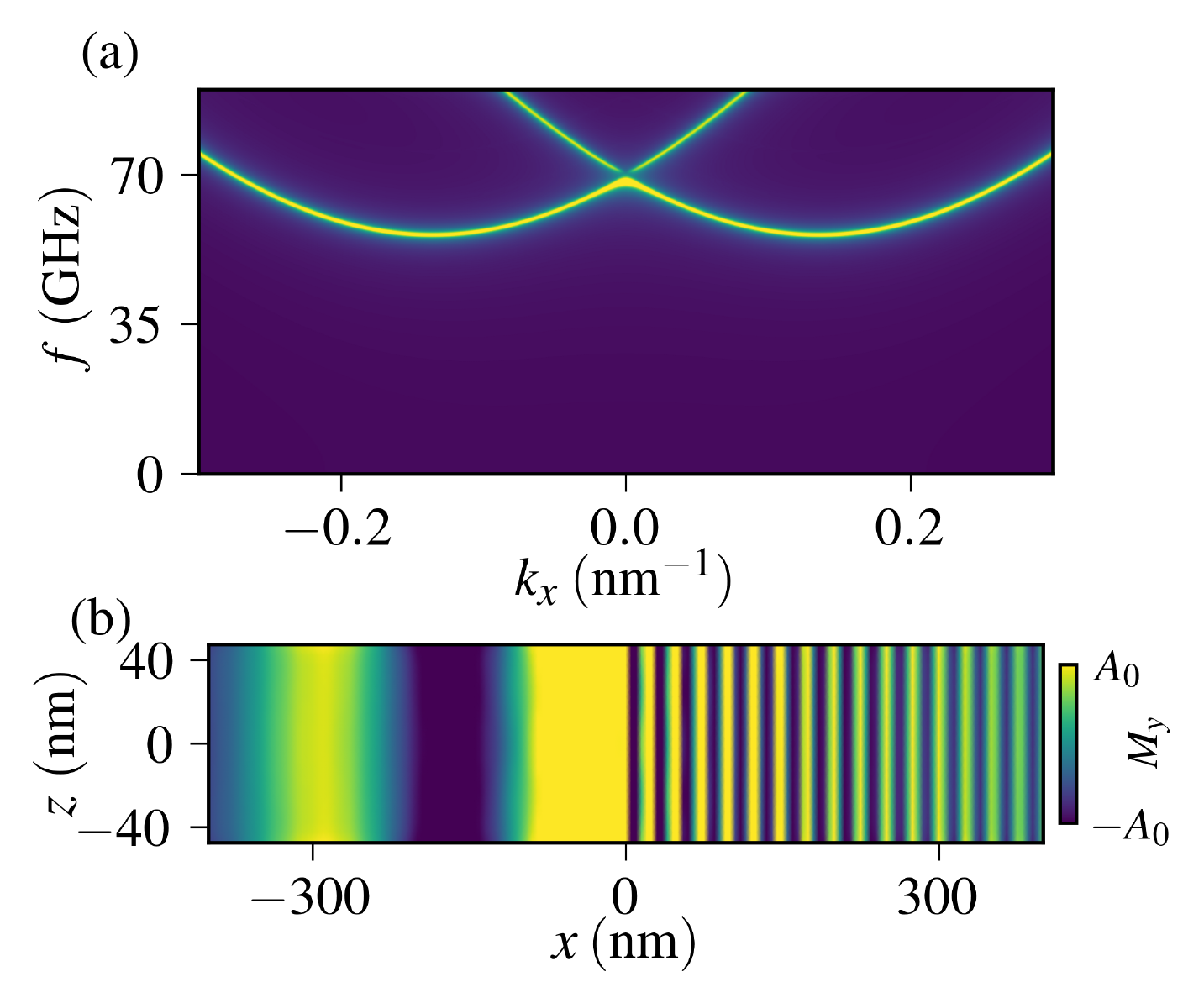}
	\caption{\label{1Diseprsion} Micromagnetic simulations (a) The magnon dispersion relations for the antiferromagnetically coupled magnetic layers. The DMI constant $D = 0.5 {\rm mJ/m^2}$. (b) The magnetization profile for the $M_y$ component, changing between the maximal and minimal values $(M_y)_{\text{max}}=A_0$. The spatial profile of the magnon density is shown for magnons with frequency $f = 65$ GHz, excited locally in the bottom layer (magnetized along the $+\textbf{z}$ axis). The maximal magnon density corresponds to the value $M_y=0$. The spin wave is excited via the localized microwave field $h_a \vec{e}_y \sin(\omega_h t)/(\omega_ht)$ applied at $x=0$. The localized microwave field mimics the effect of a nanoantenna.}
\end{figure}
 \begin{figure}[htbp]
	\includegraphics[width=0.5\textwidth]{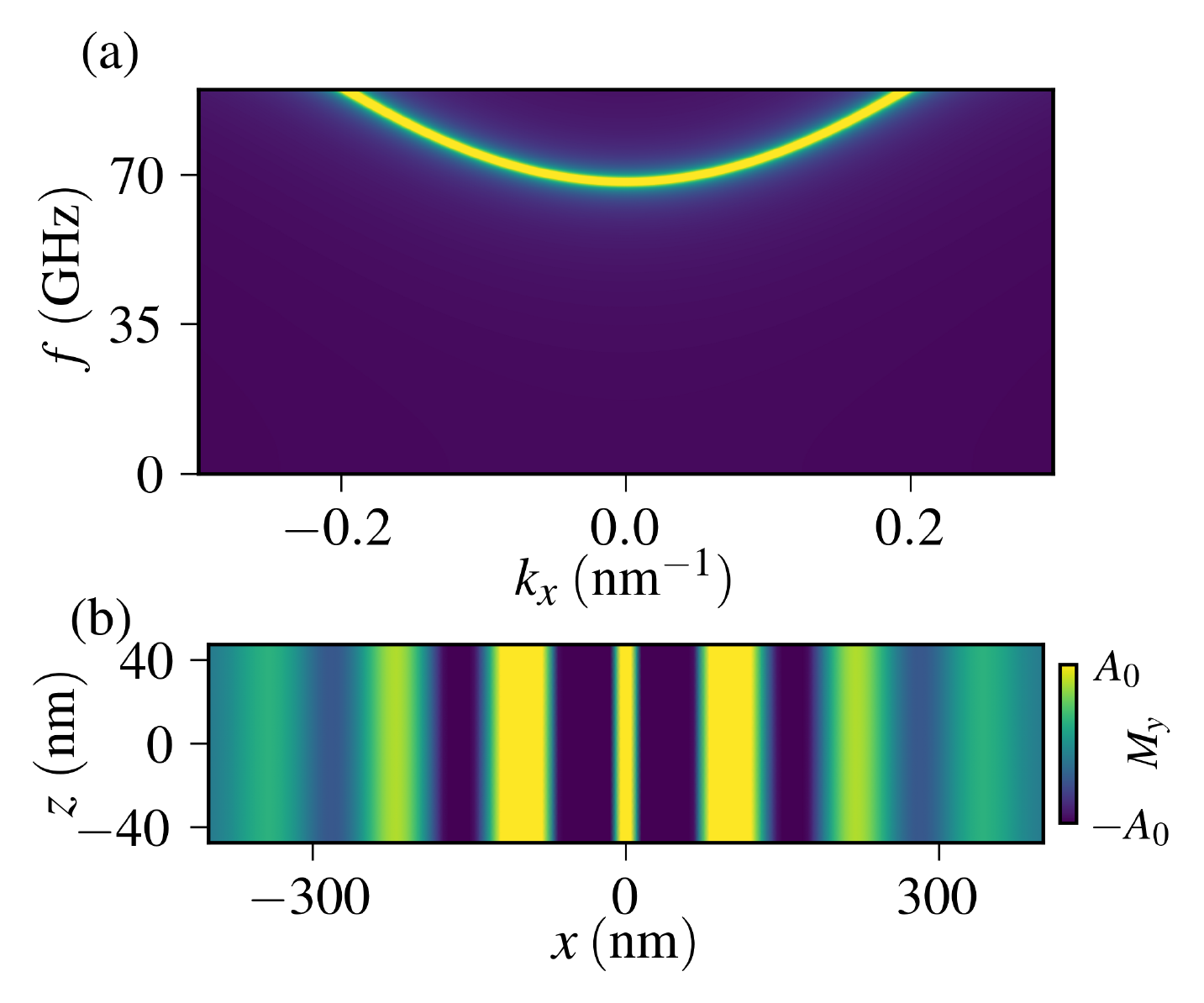}
	\caption{\label{disperzero0} Micromagnetic simulations: The spin wave is excited via the localized microwave field $h_a \vec{e}_y \sin(\omega_h t)/(\omega_ht)$ applied at $x=0$. In the absence of DMI ($D = 0$): (a) The magnon dispersion relation and (b) The magnetization profile for the $M_y$ component,  changing between the maximal and minimal values $(M_y)_{\text{max}}=A_0$. The maximal magnon density corresponds to the value $M_y=0$. The spatial profile of the magnon density is plotted for magnons with frequency  $f = 70$ GHz, calculated for the bottom layer. As we see, in the absence of DMI, not only dispersion relations (a), but also the magnon density profile (a) is symmetric.}
\end{figure}
 \begin{figure}[htbp]
	\includegraphics[width=0.5\textwidth]{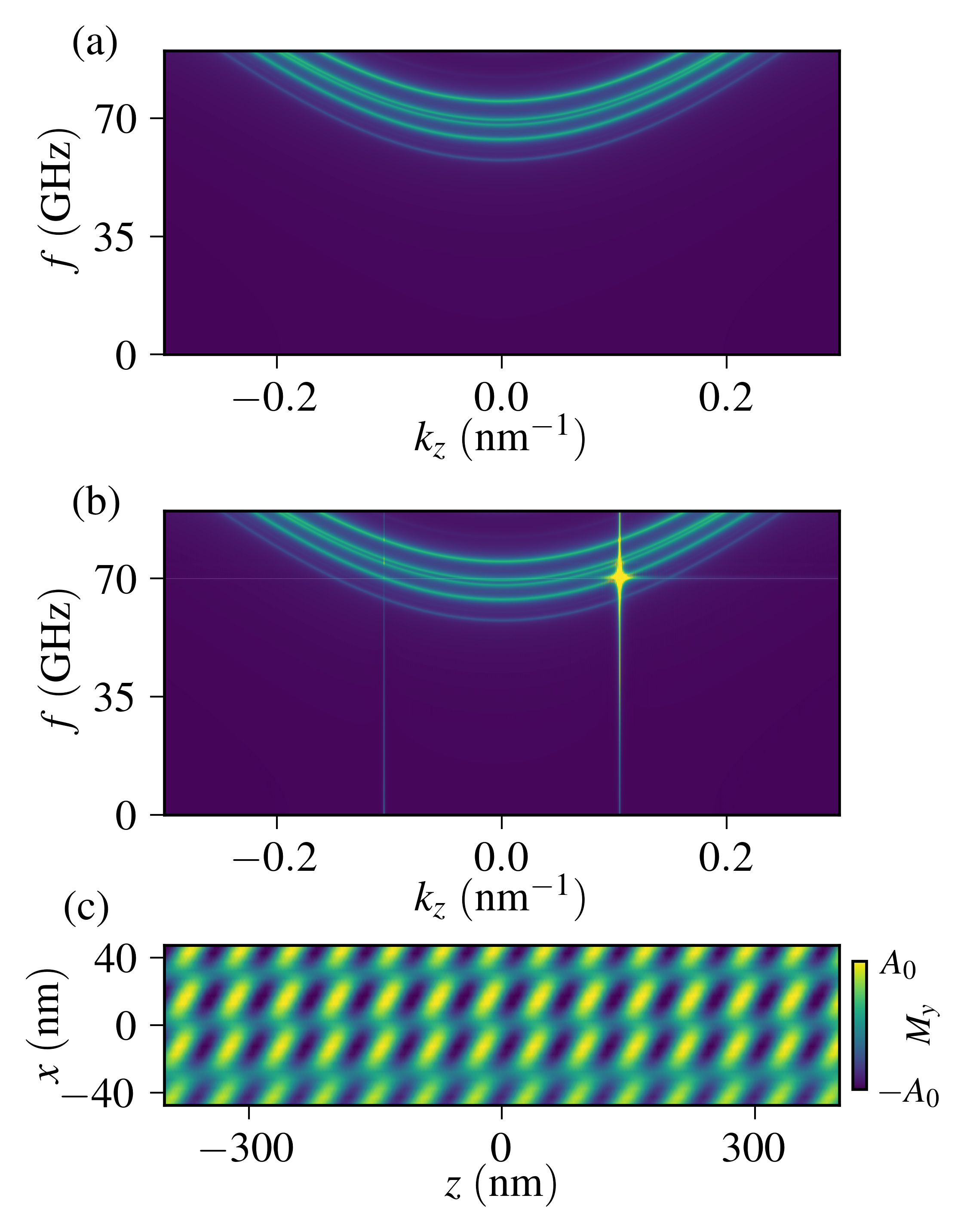}
	\caption{\label{Diseprsion} Micromagnetic simulations: Magnon dispersion relations (a) without and (b) with the applied microwave magnetic field $H_m \sin(\omega t - k_z z)$, where the frequency of the applied field is $\omega = 2\pi \times 70$ GHz and the wavevector $k_z = 0.1 {\rm nm}^{-1}$. The electromagnetic field is applied to the whole sample, and it selectively excites the spatially varying magnon mode with frequency $\omega$ and wavevector $k_z$.
    The yellow star dot marks the position of electromagnetic-field excitation at a fixed wavelength and frequency. The magnetization profile (c) differs from that shown in Fig. \ref{disperzero0} (b). This difference is caused by the DMI-induced magnetization distortion at the boundary.}
\end{figure}
We performed micromagnetic simulations for two antiferromagnetically coupled magnetic layers with the following configuration: Magnons propagate along the \textbf{x} direction, and the films in the \textbf{x-z} plane. Two magnetic films are coupled via the antiferromagnetic interlayer exchange coupling along the \textbf{y}-axis. In the equilibrium, the magnetization of the bottom layer $\textbf{B}$ is along the $+\textbf{z}$ direction, and the magnetization of the top layer $\textbf{T}$ is along the $-\textbf{z}$ direction. The micromagnetic simulations are based on the LLG equation:
\begin{equation}
	\displaystyle \frac{\partial \vec{m}_p}{\partial t} = - \gamma \vec{m}_p \times \vec{H}_{\mathrm{eff,}p}+  \alpha \vec{m}_p \times   \frac{\partial \vec{m}_p}{\partial t}.
	\label{LLG}
\end{equation}
Here, $p = 1,2$ index two magnetic films,  $\vec{m}_p$ the unit vector of local magnetization, the effective field $ \vec{H}_{\mathrm{eff,}p} = \frac{2 A_{\mathrm{ex}}}{\mu_0 M_s} \nabla^2 \vec{m}_p + \frac{2K_z}{\mu_0 M_s} m_z \vec{e}_z - \frac{2K_y}{\mu_0 M_s}m_y \vec{e}_y - D(\vec{e}_z \times \frac{\partial \vec{m}}{\partial x} - \vec{e}_x \times \frac{\partial \vec{m}}{\partial z}) - \frac{J_{AF}}{\mu_0 M_s t_p} \vec{m}_{p\prime}$ consists of internal exchange field ($A_{ex}$), anisotropy field along $\vec{e}_z$ ($K_z$), anisotropy filed in the $x{\rm}z$ plane ($K_y$), interfacial DMI filed ($D$) with symmetry breaking along $e_y$ axis, and interlayer antiferromagnetic coupling field $J_{AF}$,  where $ p, p\prime = 1,2 $, and $ p\prime \ne p $. In the simulation, following parameters are used: $M_s = 1.45\times 10^5$ A/m, $A_{ex} = 1.5\times 10^{-12} $ J/m, $K_z = 1.21\times 10^5 {\rm J/m^3}$, $K_y = 1.19\times 10^5 {\rm J/m^3}$, $D = 0.5 {\rm mJ/m^2}$, and $J_{AF} = 9.5 \times 10^{-5}$ J/m. The size of model is $15000 {\rm nm} \times 100 {\rm nm} \times 5 {\rm nm}$, and is discretized by the cell $5 {\rm nm} \times 5 {\rm nm} \times 5 {\rm nm}$ in the numerical simulations.
It is well known that in single-layer systems \cite{PhysRevB.88.184404}, the DMI leads to nonreciprocal magnon propagation, with the dispersion curve shifted to the left or right. In the antiferromagnetically coupled bilayers, for the bottom layer (magnetized along $+\textbf{z}$), the magnon dispersion is shifted to the $+k_x$ direction. In contrast, the top layer (magnetized along $-\textbf{z}$) is shifted to the $-k_x$ direction. As shown in Fig. \ref{1Diseprsion}, dispersion curves in coupled layers only cross at $k_x = 0$, and the rest of the parts are well separated. For the better resolution of the nonreciprocal magnon propagation, the snapshot image of the magnon profile along the $\textbf{x}$ axis is shown in Fig. \ref{1Diseprsion}(b), and one can see a clear asymmetric feature depending on the propagation direction. When DMI  is absent ($D = 0$), the magnon dispersion relation and spatial profile become symmetric, Fig. \ref{disperzero0}. In this case, two layers have the same dispersion relation. Comparing Fig. \ref{1Diseprsion}(a) and \ref{disperzero0}(a), we see that the DMI reduces the lowest allowed magnon frequency.

\begin{figure}[htbp]
	\includegraphics[width=0.5\textwidth]{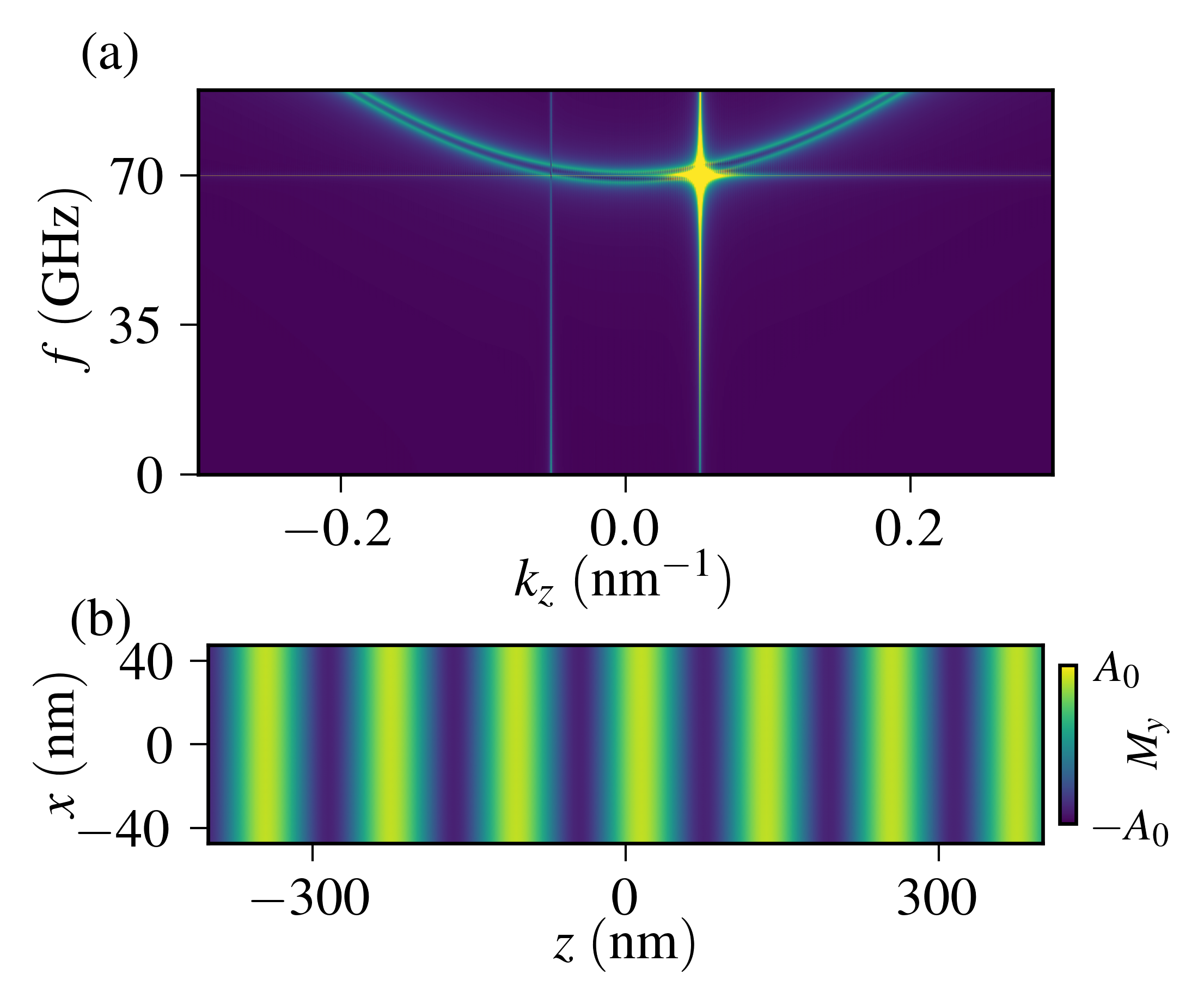}
	\caption{\label{disper0} Micromagnetic simulations: (a) In the absence of the DMI ($D = 0$), the magnon dispersion relations with the applied microwave magnetic field $H_m \sin(\omega t - k_z z)$, where the frequency of the applied field is $\omega = 2\pi \times 70$ GHz and the wavevector $k_z = 0.05 {\rm nm}^{-1}$. The yellow star dot marks the position of electromagnetic-field excitation at a fixed wavelength and frequency.}
\end{figure}

We proceed to the case of magnons propagating along the \textbf{z} axis. The magnon dispersion relation for the coupled magnetic layers is shown in Fig. \ref{Diseprsion}(a). Here, magnons over a wide frequency range are excited by a locally applied magnetic field $h_a \vec{e}_y \sin(\omega_h t)/(\omega_ht)$ with amplitude $h_a = 10000$ A/m and cutoff frequency $\omega_h = 2\pi \times 100$ GHz. The field is applied locally to the center of the sample. Additionally we apply the microwave magnetic field $H_m \vec{e}_y \sin(\omega t - k_z z)$ along $y$ axis with $H_m = 10$ A/m, $\omega = 2\pi \times 70$ GHz, and $k_z = 0.1 {\rm nm^{-1}}$. The applied field selectively excites the magnons with $(\omega, k_z)$. The spatial profile of the magnon mode is shown in Fig. \ref{Diseprsion}(c). 
The spatial distortion in the magnon mode is related to the DMI. To validate this feature, we calculate the magnon in the coupled layers without DMI ($D = 0$). In this case, the magnon wavevector becomes $k_z = 0.05 {\rm nm}^{-1}$ at frequency $ f = 70$ GHz (Fig. \ref{disper0}(a)). Compared to the case with DMI, only two types of magnon modes appear in the dispersion, i.e., optic and acoustic modes. By adding the microwave magnetic field at $\omega = 2\pi \times 70$ GHz and $k_z = 0.1 {\rm nm^{-1}}$, the magnon mode at the position is selectively excited. Its spatial profile is uniform along the $x$ axis, see Fig. \ref{disper0}(b).

\section{Conclusion}

We have developed a comprehensive theoretical framework for magnon–magnon and magnon–photon entanglement in chiral synthetic antiferromagnetic bilayers, with explicit emphasis on finite-wave-vector magnon modes. Moving beyond the uniform-mode paradigm inherited from ferromagnetic cavity magnonics, we demonstrated that propagating magnons in antiferromagnetic systems provide qualitatively new opportunities for generating and controlling hybrid quantum correlations.\vspace{0.1cm}\\
A central result of our study is that the Dzyaloshinskii–Moriya interaction plays a dual role: it induces nonreciprocal magnon dispersion and simultaneously reshapes the structure of quantum correlations. As a consequence, entanglement becomes strongly wave-vector dependent, with inverse-propagating magnons from different layers exhibiting dominant correlations. For the parameter sets studied here, the finite-wave-vector sectors exhibit a broader thermal-entanglement interval than the strict $k=0$ sector.  The respective threshold temperatures are stated explicitly in Table~I and remain physically meaningful only below the magnetic ordering temperature and within the validity range of the quadratic spin-wave approximation. This establishes non-uniform magnons as a more robust resource for quantum information processing in antiferromagnetic systems. Beyond entanglement, we investigated quantum synchronization between magnetic modes and revealed that synchronization and entanglement capture fundamentally different aspects of quantum correlations. The synchronization diagnostic can remain appreciable in regions where the logarithmic negativity vanishes.  This shows that the two quantities depend on different combinations of covariance-matrix elements; it does not imply residual entanglement or, by itself, certify a nonclassical resource. Micromagnetic simulations support our analytical results and demonstrate realistic excitation schemes for non-uniform magnons, including localized and spatially structured microwave fields that inject momentum into the system. These findings reinforce the experimental relevance of our model and suggest feasible routes to observe finite $(-\textbf{k}, \textbf{k})$ quantum correlations in synthetic antiferromagnets.  Finally we studied critical temperatures for all sorts of entanglement, i.e., temperatures above which certain modes are disentangled Table I summarizes the critical temperatures for all considered collective and pairwise bipartitions obtained by solving the full six-mode Lyapunov equation and subsequently reducing the resulting covariance matrix. Based on that results we conclude that several competing interactions in the system lower the critical threshold temperature for magnon-photon entanglement. Overall, our results position chiral the vdW antiferromagnets as a promising platform for momentum-resolved quantum magnonics, where directionality, propagation, and broken spatial symmetries due to the DMI term can be exploited to engineer hybrid quantum states. The interplay between entanglement, synchronization, and nonreciprocity uncovered here opens new avenues for antiferromagnetic quantum technologies, including traveling-wave quantum transducers, non-reciprocal quantum devices, and on-chip quantum networks based on propagating magnons. Namely, within the present Gaussian open-system framework, synchronization and logarithmic negativity diagnose distinct aspects of correlations; notably, synchronization can remain finite in parameter regimes where entanglement is zero.

\appendix

\section{Elements of the F matrix}

The explicit expressions of the matrix elements of Bogoliubov's transformation read
\begin{eqnarray}\label{magnon-photon-explicit-7}
&&F_{13}=-\frac{2C}{M}\left[(A^B)^2-4C^2+|B|^2\right],\nonumber\\
&&F_{14}=\frac{1}{M}\left[-A^TA^BB^*-4C^2B^*+|B|^2B^*\right],\nonumber\\
&&F_{23}=\frac{1}{M}\left[-A^TA^BB-4C^2B+|B|^2B\right].
\end{eqnarray}

\begin{eqnarray}\label{magnon-photon-explicit-7.1}
&&F_{24}=-\frac{2C}{M}\left[(A^T)^2-4C^2+|B|^2\right],\nonumber\\
&&F_{33}=\frac{1}{M}\left[-A^T(A^B)^2+4A^TC^2+A^B|B|^2\right].
\end{eqnarray}

and
\begin{eqnarray}\label{magnon-photon-explicit-7+}
&&F_{34}=-\frac{2CB^*}{M}\left[A^T+A^B\right],\nonumber\\
&&F_{43}=-\frac{2CB}{M}\left[A^T+A^B\right],\nonumber\\
&&F_{44}=\frac{1}{M}\left[-(A^T)^2A^B+4A^BC^2+A^T|B|^2\right].
\end{eqnarray}
where 
\begin{eqnarray}\label{magnon-photon-explicit-8}
&&M=\left[A^TA^B-|B|^2\right]^2-\nonumber\\
&&4C^2\left[(A^T)^2+(A^B)^2+2|B|^2-4C^2\right].
\end{eqnarray}

\section{The reduced matrices}

For the ordering  
\begin{equation}
 \bm u=(x_T^+,p_T^+,x_T^-,p_T^-,x_B^+,p_B^+,x_B^-,p_B^-,
 x_c^+,p_c^+,x_c^-,p_c^-)^{T},\nonumber
\end{equation}
The total consistent finite-$k$ drift matrix has the form:
\begin{widetext}
\begingroup
\setlength{\arraycolsep}{2.3pt}
\renewcommand{\arraystretch}{1.15}
\begin{equation}\label{Amatrix}
\bm A_k=
\left(
\begin{array}{cccccccccccc}
-\gamma_m&A_k^T&0&-2C&0&0&B_k^{\rm Im}&-B_k^{\rm Re}&0&-G&0&-G\\
-A_k^T&-\gamma_m&-2C&0&0&0&-B_k^{\rm Re}&-B_k^{\rm Im}&G&0&-G&0\\
0&-2C&-\gamma_m&A_{-k}^T&-B_k^{\rm Im}&-B_k^{\rm Re}&0&0&0&-G&0&-G\\
-2C&0&-A_{-k}^T&-\gamma_m&-B_k^{\rm Re}&B_k^{\rm Im}&0&0&-G&0&G&0\\
0&0&-B_k^{\rm Im}&-B_k^{\rm Re}&-\gamma_m&A_k^B&0&-2C&0&G&0&G\\
0&0&-B_k^{\rm Re}&B_k^{\rm Im}&-A_k^B&-\gamma_m&-2C&0&-G&0&G&0\\
B_k^{\rm Im}&-B_k^{\rm Re}&0&0&0&-2C&-\gamma_m&A_{-k}^B&0&G&0&G\\
-B_k^{\rm Re}&-B_k^{\rm Im}&0&0&-2C&0&-A_{-k}^B&-\gamma_m&G&0&-G&0\\
0&-G&0&-G&0&G&0&G&-\gamma_c&\omega^c_q&0&0\\
G&0&-G&0&-G&0&G&0&-\omega^c_q&-\gamma_c&0&0\\
0&-G&0&-G&0&G&0&G&0&0&-\gamma_c&\omega^c_{-q}\\
-G&0&G&0&G&0&-G&0&0&0&-\omega^c_{-q}&-\gamma_c
\end{array}
\right).
\end{equation}
\endgroup
\end{widetext}

The drift matrix in the zero momentum case:

\begin{widetext}
\begin{eqnarray}
\bm A^{(k=0)}=
\begin{pmatrix}
-\gamma_{m} & A_{0}-2C & 0 & -B_{0} & 0 & -2G\\
-(A_{0}+2C) & -\gamma_{m} & -B_{0} & 0 & 0 & 0\\
0 & -B_{0} & -\gamma_{m} & A_{0}-2C & 0 & 2G\\
-B_{0} & 0 & -(A_{0}+2C) & -\gamma_{m} & 0 & 0\\
0 & -2G & 0 & 2G & -\gamma_{c} & \omega^c_{-q}\\
0 & 0 & 0 & 0 & -\omega^c_{-q} & -\gamma_{c}
\end{pmatrix},
\end{eqnarray}
\end{widetext}
where photon wave vectors are finite $\omega^c_{q}=\omega^c_{-q}=c|q|$. The reduced matrices belong to the two classes $\textbf{A}_\text{I}$ and $\textbf{A}_\text{II}$. The class $\textbf{A}_\text{I}$ includes the set of reduced matrices shown in the first column of TABLE I. For this class Eq.(\ref{LL4}) takes form:
\begin{eqnarray}
    \textbf{A}_\text{I}\mathcal{V}_\text{I}+\mathcal{V}_\text{I}\textbf{A}_\text{I}^\text{T}+\textbf{W}_\text{I}=0,
\end{eqnarray}
with the $\textbf{A}_\text{I}$-matrix of the form
\begin{eqnarray}
 &&  \textbf{A}_\text{I} = \begin{vmatrix}
        a & c & f & e \\
        -c & a & e & -f \\
        f & e & b & d \\
        e & -f & -d & b \\
    \end{vmatrix}, 
\end{eqnarray}

$\text{W}_\text{I}=\text{diag}[-a\text{W}_c,-a\text{W}_c,-b\text{W}_d,-b\text{W}_d]$ and the resulting $\mathcal{V}_\text{I}$-matrix   

\begin{eqnarray}
 &&  \mathcal{V}_\text{I} = \begin{vmatrix}
        \mu & 0 & \psi & \phi \\
        0 & \mu & \phi & -\psi \\
        \psi & \phi & \nu & 0\\
        \phi & -\psi & 0 & \nu  \\
    \end{vmatrix}, 
\end{eqnarray}
where
\begin{eqnarray}
 &&   \mu = 1/2\ \text{W}_c-1/2\ b\alpha\sigma^2(\text{W}_c+\text{W}_d)/\Delta, \nonumber\\
 &&   \nu = 1/2\ \text{W}_d-1/2\ a\alpha\sigma^2(\text{W}_c+\text{W}_d)/\Delta, \nonumber\\
 &&  \phi = 1/2\ ab(e\alpha+f\beta)(\text{W}_c+\text{W}_d)/\Delta, \nonumber\\
 &&  \psi = 1/2\ ab(f\alpha-e\beta)(\text{W}_c+\text{W}_d)/\Delta, \nonumber\\
 &&   \alpha = a+b, \beta = c+d, \delta^2 = \alpha^2 + \beta^2,\nonumber\\
 &&   \sigma^2 = e^2 + f^2, \Delta = \alpha^2\sigma^2-ab\delta^2, \nonumber\\
\end{eqnarray}
and the entanglement Eqs.(\ref{1entanglement helical weak}) and (\ref{2entanglement helical weak}) may be calculated using
\begin{eqnarray}
 &&   \text{det}(\mathcal{V}_\text{I}) =  (\phi^2+\psi^2-\mu\nu)^2, \nonumber\\
 &&  \Sigma(\mathcal{V}_\text{I}) =  \mu^2+\nu^2+2(\phi^2+\psi^2), \nonumber\\
 &&  \eta=2^{-1/2}\lbrace\Sigma(\mathcal{V_\text{I}})-[\Sigma(\mathcal{V}_\text{I})^2-4\det \mathcal{V}_\text{I}]^{1/2}\rbrace^{1/2}. \nonumber\\
\end{eqnarray}

\begin{table}[h]
    \centering
    \begin{tabular}{|c|c|c|c|c|c|c|c|c|}
    \hline
    $\textbf{A}_\text{I}$ & $a$ & $b$ & $c$ & $d$ & $e$ & $f$ & $W_c$& $W_d$ \\
    \hline
    $\textbf{A}_{TB}^{+-}$ & $-\gamma_m$ & $-\gamma_m$ & $\textbf{A}_{k}^{T}$ & $\textbf{A}_{k}^{T}$ & $-B^{Re}_k$ & $B^{Im}_k$ & $W_T$& $W_T$\\        
    \hline
    $\textbf{A}_{TB}^{-+}$ & $-\gamma_m$ & $-\gamma_m$ & $\textbf{A}_{k}^{B}$ & $\textbf{A}_{k}^{B}$ & $-B^{Re}_k$ & $-B^{Im}_k$& $W_B$& $W_B$\\
    \hline
    $\textbf{A}_{TT}^{+-}$ & $-\gamma_m$ & $-\gamma_m$ & $\textbf{A}_{k}^{T}$ & $\textbf{A}_{k}^{B}$ & $-2C$       & $0$        & $W_T$& $W_B$\\
    \hline                                                                                                                        
    $\textbf{A}_{BB}^{+-}$ & $-\gamma_m$ & $-\gamma_m$ & $\textbf{A}_{k}^{B}$ & $\textbf{A}_{k}^{T}$ & $-2C$       & $0$        & $W_B$& $W_T$\\
    \hline                                                                                                                        
    $\textbf{A}_{TC}^{+-}$ & $-\gamma_m$ & $-\gamma_c$ & $\textbf{A}_{k}^{T}$ & $\hbar\omega_{-k}$    & $-G$        & $0$        & $W_T$& $W_-$\\
    \hline                                                                                                                        
    $\textbf{A}_{TC}^{-+}$ & $-\gamma_m$ & $-\gamma_c$ & $\textbf{A}_{k}^{B}$ & $\hbar\omega_{k}$     & $-G$        & $0$        & $W_B$& $W_+$\\
    \hline                                                                                                                        
    $\textbf{A}_{BC}^{+-}$ & $-\gamma_m$ & $-\gamma_c$ & $\textbf{A}_{k}^{B}$ & $\hbar\omega_{-k}$    & $G$         & $0$        & $W_B$& $W_-$\\
    \hline                                                                                                                        
    $\textbf{A}_{BC}^{-+}$ & $-\gamma_m$ & $-\gamma_c$ & $\textbf{A}_{k}^{T}$ & $\hbar\omega_{k}$     & $G$         & $0$        & $W_T$& $W_+$\\
    \hline                                                                                                                        
    $\textbf{A}_{TB}^{++}$ & $-\gamma_m$ & $-\gamma_m$ & $\textbf{A}_{k}^{T}$ & $\textbf{A}_{k}^{B}$ & $0$         & $0$        & $W_T$& $W_B$\\
    \hline                                                                                                                        
    $\textbf{A}_{TB}^{--}$ & $-\gamma_m$ & $-\gamma_m$ & $\textbf{A}_{k}^{B}$ & $\textbf{A}_{k}^{T}$ & $0$         & $0$        & $W_B$& $W_T$\\
    \hline                                                                                                                        
    $\textbf{A}_{CC}^{+-}$ & $-\gamma_c$ & $-\gamma_c$ & $\hbar\omega_k$     & $\hbar\omega_{-k}$      & $0$         & $0$        & $W_+$& $W_-$\\
    \hline
    \end{tabular}
    \caption{Table of coefficients for the matrix class $\textbf{A}_\text{I}$.}
    \label{tab:coeff_AI}
\end{table}
where $W_T = \coth(A^T_k/2k_BT)$, $W_B = \coth(A^B_k/2k_BT)$, $W_+ = \coth(\hbar\omega_k/2k_BT)$ and $W_- = \coth(\hbar\omega_{-k}/2k_BT)$.
\\ \\
In the case  of $\textbf{A}_{TB}^{++}$, $\textbf{A}_{TB}^{--}$ and $\textbf{A}_{CC}^{+-}$ the matrices are block-diagonal, the corresponding $\mathcal{V}_{TB}^{++}$, $\mathcal{V}_{TB}^{--}$ and $\mathcal{V}_{CC}^{+-}$ matrices are diagonal and the entanglement of stationary state can be calculated immediately. In this case $\eta = (1/2)\min(\text{W}_c,\text{W}_d) \geq \frac{1}{2}$ and  we have $(E_N)_{TB}^{++} = (E_N)_{TB}^{--} = (E_N)_{CC}^{+-} = 0$.\\

The class $\textbf{A}_\text{II}$ includes the set of reduced matrices shown in the first column of TABLE II.
For this class Eq.(\ref{LL4}) takes form:
\begin{eqnarray}
\textbf{A}_\text{II}\mathcal{V}_\text{II}+\mathcal{V}_\text{II}\textbf{A}_\text{II}^\text{T}+\textbf{W}_\text{II}=0,
\end{eqnarray}

with the $\textbf{A}_\text{II}$-matrix of the form
\begin{eqnarray}
 &&  \textbf{A}_\text{II} = \begin{vmatrix}
        a & c & 0 & -e \\
        -c & a & e & 0 \\
        0 & -e & b & d \\
        e & 0 & -d & b \\
    \end{vmatrix}, 
\end{eqnarray}

$\text{W}_\text{II}=\text{diag}[-a\text{W}_c,-a\text{W}_c,-b\text{W}_d,-b\text{W}_d]$ and the resulting $\mathcal{V}_\text{II}$-matrix   
\begin{eqnarray}
 &&  \mathcal{V}_\text{II} = \begin{vmatrix}
        \mu & 0 & \psi & \phi \\
        0 & \mu & -\phi & \psi \\
        \psi & -\phi & \nu & 0\\
        \phi & \psi & 0 & \nu  \\
    \end{vmatrix}, 
\end{eqnarray}
where
\begin{eqnarray}
 &&   \mu = 1/2\ \text{W}_c-1/2\ b\alpha e^2(\text{W}_c-\text{W}_d)/\Delta, \nonumber\\
 &&  \nu = 1/2\ \text{W}_d+1/2\ a\alpha e^2(\text{W}_c-\text{W}_d)/\Delta, \nonumber\\
 &&  \phi = -1/2\ ab\alpha e(\text{W}_c-\text{W}_d)/\Delta, \\
 &&  \psi = -1/2\ ab\beta e(\text{W}_c-\text{W}_d)/\Delta, \nonumber\\
 &&   \alpha = a+b, \beta = c-d, \delta^2 = \alpha^2 + \beta^2,\nonumber\\
 &&   \Delta = \alpha^2e^2+ab\delta^2, \nonumber
\end{eqnarray}
and the entanglement Eqs.(\ref{1entanglement helical weak}) and (\ref{2entanglement helical weak}) may be calculated using
\begin{eqnarray}
 &&   \text{det}(\mathcal{V}_\text{II}) =  (\phi^2+\psi^2-\mu\nu)^2, \nonumber\\
 &&  \Sigma(\mathcal{V}_\text{II}) =  \mu^2+\nu^2-2(\phi^2+\psi^2), \nonumber\\
 &&  \eta=2^{-1/2}\lbrace\Sigma(\mathcal{V_\text{II}})-[\Sigma(\mathcal{V}_\text{II})^2-4\det \mathcal{V}_\text{II}]^{1/2}\rbrace^{1/2}. \nonumber\\
\end{eqnarray}

\begin{table}[h]
    \centering
    \begin{tabular}{|c|c|c|c|c|c|c|c|}
    \hline
    $\textbf{A}_\text{II}$& $a$ & $b$ & $c$ & $d$ & $e$ & $W_c$ & $W_d$\\
    \hline
    $\textbf{A}_{TC}^{++}$ & $-\gamma_m$ & $-\gamma_c$ & $\textbf{A}_{k}^{T}$ & $\hbar\omega_k$    & $G$  & $W_T$ & $W_+$\\
    \hline
    $\textbf{A}_{TC}^{--}$ & $-\gamma_m$ & $-\gamma_c$ & $\textbf{A}_{k}^{B}$ & $\hbar\omega_{-k}$ & $G$  & $W_B$ & $W_-$\\
    \hline
    $\textbf{A}_{BC}^{++}$ & $-\gamma_m$ & $-\gamma_c$ & $\textbf{A}_{k}^{B}$ & $\hbar\omega_k$    & $-G$ & $W_B$ & $W_+$\\
    \hline
    $\textbf{A}_{BC}^{--}$ & $-\gamma_m$ & $-\gamma_c$ & $\textbf{A}_{k}^{T}$ & $\hbar\omega_{-k}$ & $-G$ & $W_T$ & $W_-$\\
    \hline
    \end{tabular}
    \caption{Table of coefficients for matrix class $\textbf{A}_\text{II}$.}
    \label{tab:coeff_AII}
\end{table}
\noindent

For all reduced matrices from class $\textbf{A}_\text{II}$ in the case $W_c = W_d$ we have 
$\eta=\frac{1}{2} W_d \geq \frac{1}{2}$ and the entanglement vanishes. In more general case assuming that $W_c = W_d + \delta W$ and expanding the expression for $\eta$ in powers of $\delta W$ we have $\eta=\frac{1}{2} W_d + \frac{1}{2}(a \alpha e^2/\Delta)\delta W+\mathcal{O}(\delta W^2)$. For the parameters used in calculations, the term proportional to $\delta W$ is positive, which increases the value of $\eta$, and the entanglement remains equal to zero.
\\
\bigskip

\noindent
The individual cases are following
\bigskip
\newline
The $\textbf{A}_\text{I}$-matrices 
\smallskip
\begin{eqnarray}
\textbf{A}_{TB}^{+-}=\begin{bmatrix}
-\gamma_m & A^T_k & B^{Im}_k & -B^{Re}_k\\
-A^T_k & -\gamma_m & -B^{Re}_k & -B^{Im}_k\\
B^{Im}_k & -B^{Re}_k & -\gamma_m & A^T_k\\
-B^{Re}_k & -B^{Im}_k & -2A^T_k & -\gamma_m 
\end{bmatrix}.
\end{eqnarray}
\begin{eqnarray}
&&\det(V_{TB}^{+-}) = \frac{1}{16} \text{W}_T^4 \alpha^4 / \Delta, \nonumber\\
&&\det(G_{TB}^{+-}) = \frac{1}{4} \text{W}_T^2 \alpha^4 / \Delta, \nonumber\\
&&\det(B_{TB}^{+-}) = \frac{1}{4} \text{W}_T^2 \alpha^4 / \Delta, \nonumber\\
&&\det(C_{TB}^{+-}) = \frac{1}{4} \text{W}_T^2 \alpha^2 |B_k|^2 / \Delta, \nonumber\\
&&\Sigma_{TB}^{+-} = \frac{1}{2} \text{W}_T^2 \alpha^2 (\alpha^2+|B_k|^2) / \Delta, \nonumber\\
&&\quad\alpha^2 = \gamma_m^2 + 4( A_k^T)^2, \quad \Delta = (\alpha^2 - |B_k|^2)^2.\nonumber
\end{eqnarray}

\begin{eqnarray}
\textbf{A}_{TB}^{-+}=\begin{bmatrix}
-\gamma_m & A^B_k & -B^{Im}_k & -B^{Re}_k\\
-A^B_k & -\gamma_m & -B^{Re}_k & B^{Im}_k\\
-B^{Im}_k & -B^{Re}_k & -\gamma_m & A^B_k\\
-B^{Re}_k & B^{Im}_k & -A^B_k & -\gamma_m 
\end{bmatrix}.
\end{eqnarray}
\begin{eqnarray}
&&\det(V_{TB}^{-+}) = \frac{1}{16} \text{W}_B^4 \alpha^4 / \Delta, \nonumber\\
&&\det(G_{TB}^{-+}) = \frac{1}{4} \text{W}_B^2 \alpha^4  / \Delta, \nonumber\\
&&\det(B_{TB}^{-+}) = \frac{1}{4} \text{W}_B^2 \alpha^4  / \Delta, \nonumber\\
&&\det(C_{TB}^{-+}) =  -\frac{1}{4}  \text{W}_B^2 \alpha^2 |B_k|^2  / \Delta, \nonumber\\
&&\Sigma_{TB}^{-+} = \frac{1}{2} \text{W}_B^2 \alpha^2 (\alpha^2+|B_k|^2) / \Delta, \nonumber\\
&&\quad\alpha^2 = \gamma_m^2 +  (A^B_k)^2, \quad \Delta = (\alpha^2 - |B_k|^2)^2.\nonumber
\end{eqnarray}

\begin{eqnarray}
\textbf{A}_{TT}^{+-}=\begin{bmatrix}
-\gamma_m & A^T_k & 0 & -2C\\
-A^T_k & -\gamma_m & -2C & 0\\
0 & -2C & -\gamma_m & A^B_k\\
-2C & 0 & -A^B_k & -\gamma_m 
\end{bmatrix}.
\end{eqnarray}
\begin{eqnarray}
&&\det(V_{TT}^{+ -}) = \frac{1}{16} \left( C^2 (\text{W}_T - \text{W}_B)^2 + \alpha^2 \text{W}_T \text{W}_B \right)^2 / \Delta, \nonumber\\
&&\det(G_{TT}^{+ -}) = \frac{1}{4} \left( 2 C^2 (\text{W}_T - \text{W}_B) - \alpha^2 \text{W}_T \right)^2 / \Delta, \nonumber\\
&&\det(B_{TT}^{+ -}) = \frac{1}{4} \left( 2 C^2 (\text{W}_T - \text{W}_B) + \alpha^2 \text{W}_B \right)^2 / \Delta, \nonumber\\
&&\det(C_{TT}^{+ -}) = -\frac{1}{4}  C^2 \alpha^2 (\text{W}_T + \text{W}_B)^2 / \Delta, \nonumber\\
&&\quad\alpha^2 = \gamma_m^2 + (A^T_k + A^B_k)^2, \quad \Delta = (4 C^2 - \alpha^2)^2.\nonumber
\end{eqnarray}

\begin{eqnarray}
\textbf{A}_{BB}^{+-}=\begin{bmatrix}
-\gamma_m & A^B_k & 0 & -2C\\
-A^B_k & -\gamma_m & -2C & 0\\
0 & -2C & -\gamma_m & A^T_k\\
-2C & 0 & -A^T_k & -\gamma_m
\end{bmatrix}.
\end{eqnarray}

\begin{eqnarray}
&&\det(V_{BB}^{+ -}) = \frac{1}{16} \left( C^2 (\text{W}_T - \text{W}_B)^2 + \alpha^2 \text{W}_T \text{W}_B \right)^2 / \Delta, \nonumber\\
&&\det(G_{BB}^{+ -}) = \frac{1}{4} \left( 2 C^2 (\text{W}_T - \text{W}_B) + \alpha^2 \text{W}_B \right)^2 / \Delta, \nonumber\\
&&\det(B_{BB}^{+ -}) = \frac{1}{4} \left( 2 C^2 (\text{W}_T - \text{W}_B) - \alpha^2 \text{W}_T \right)^2 / \Delta, \nonumber\\
&&\det(C_{BB}^{+ -}) = -\frac{1}{4} C^2 \alpha^2 (\text{W}_T + \text{W}_B)^2 / \Delta, \nonumber\\
&&\quad\alpha^2 = \gamma_m^2 + (A_k^T + A_k^B)^2, \quad \Delta = (4 C^2 - \alpha^2)^2.\nonumber
\end{eqnarray}

\begin{eqnarray}
\textbf{A}_{TC}^{+-}=\begin{bmatrix}
-\gamma_m & A^T_k & 0 & -G\\
-A^T_k & -\gamma_m & -G & 0\\
0 & -G & -\gamma_c & \omega_{-k}\\
-G & 0 & -\omega_{-k} & -\gamma_c 
\end{bmatrix}.
\end{eqnarray}

\begin{eqnarray}
&&\det(V_{TC}^{+ -}) = \nonumber\\
&&\frac{1}{16}\left( (\text{W}_T \gamma_m - \gamma_c \text{W}_-)^2 G^2 + \alpha^2 \gamma_m \gamma_c \text{W}_T \text{W}_- \right)^2 / \Delta^2, \nonumber\\
&&\det(G_{TC}^{+ -}) = \frac{1}{4} \left(\text{W}_T - \gamma_c \gamma_+ G^2 (\text{W}_T + \text{W}_-) / \Delta \right)^2 , \nonumber\\
&&\det(B_{TC}^{+ -}) = \frac{1}{4} \left(\text{W}_- - \gamma_m \gamma_+ G^2 (\text{W}_T + \text{W}_-) / \Delta \right)^2 , \nonumber\\
&&\det(C_{TC}^{+ -}) = -\frac{1}{4} \gamma_m^2 \gamma_c^2 G^2 \alpha^2 (\text{W}_T + \text{W}_-)^2 / \Delta^2, \nonumber\\
&&\quad\gamma_+ = \gamma_m +\gamma_c, \quad  \alpha^2 = \gamma_+^2 + (\omega_- k +  A_k^T)^2, \nonumber\\ 
&&\quad\Delta = (-\gamma_+^2 G^2 + \alpha^2 \gamma_m \gamma_c).\nonumber
\end{eqnarray}

\begin{eqnarray}
\textbf{A}_{TC}^{-+}=\begin{bmatrix}
-\gamma_m & A^B_k & 0 & -G\\
-A^B_k & -\gamma_m & -G & 0\\
0 & -G & -\gamma_c & \omega_{k}\\
-G & 0 & -\omega_{k} & -\gamma_c 
\end{bmatrix}.
\end{eqnarray}
\begin{eqnarray}
&&\det(V_{TC}^{-+}) = \nonumber\\
&&\frac{1}{16} \left( (\text{W}_B \gamma_m - \gamma_c \text{W}_+)^2 G^2 + \alpha^2 \gamma_m \gamma_c \text{W}_B \text{W}_+ \right)^2 / \Delta^2, \nonumber\\
&&\det(G_{TC}^{-+}) = \frac{1}{4} \left(\text{W}_B - \gamma_c \gamma_+ G^2 (\text{W}_B + \text{W}_+) / \Delta \right)^2 , \nonumber\\
&&\det(B_{TC}^{-+}) = \frac{1}{4} \left(\text{W}_+ - \gamma_m \gamma_+ G^2 (\text{W}_B + \text{W}_+) / \Delta \right)^2 , \nonumber\\
&&\det(C_{TC}^{-+}) = -\frac{1}{4} \gamma_m^2 \gamma_c^2 G^2 \alpha^2 (\text{W}_B + \text{W}_+)^2 / \Delta^2, \nonumber\\
&&\quad\gamma_+ = \gamma_m +\gamma_c, \quad  \alpha^2 = \gamma_+^2 + (\omega_k + 2 A_k^B)^2, \nonumber\\ &&\quad\Delta = (-\gamma_+^2 G^2 + \alpha^2 \gamma_m \gamma_c).\nonumber
\nonumber
\end{eqnarray}
\begin{eqnarray}
\textbf{A}_{BC}^{+-}=\begin{bmatrix}
-\gamma_m & A^B_k & 0 & G\\
-A^B_k & -\gamma_m & G & 0\\
0 & G & -\gamma_c & \omega_{-k}\\
G & 0 & -\omega_{-k} & -\gamma_c 
\end{bmatrix}.
\end{eqnarray}
\begin{eqnarray}
&&\det(V_{BC}^{+ -}) = \nonumber\\ 
&&\frac{1}{16} \left( (\text{W}_B \gamma_m - \gamma_c \text{W}_-)^2 G^2 + \alpha^2 \gamma_m \gamma_c \text{W}_B \text{W}_- \right)^2 / \Delta^2, \nonumber\\
&&\det(G_{BC}^{+ -}) = \frac{1}{4} \left(\text{W}_B - \gamma_c \gamma_+ G^2 (\text{W}_B + \text{W}_-) / \Delta \right)^2 , \nonumber\\
&&\det(B_{BC}^{+ -}) = \frac{1}{4} \left(\text{W}_- - \gamma_m \gamma_+ G^2 (\text{W}_B + \text{W}_-) / \Delta \right)^2 , \nonumber\\
&&\det(C_{BC}^{+ -}) = -\frac{1}{4} \gamma_m^2 \gamma_c^2 G^2 \alpha^2 (\text{W}_B + \text{W}_-)^2 / \Delta^2, \nonumber\\
&&\quad\gamma_+ = \gamma_m +\gamma_c, \quad  \alpha^2 = \gamma_+^2 + (\omega_{- k} +  A_k^B)^2, \nonumber\\ 
 &&\quad\Delta = (-\gamma_+^2 G^2 + \alpha^2 \gamma_m \gamma_c).\nonumber
\end{eqnarray}
\begin{eqnarray}
\textbf{A}_{BC}^{-+}=\begin{bmatrix}
-\gamma_m & A^T_k & 0 & G\\
-A^T_k & -\gamma_m & G & 0\\
0 & G & -\gamma_c & \omega_{k}\\
G & 0 & -\omega_{k} & -\gamma_c 
\end{bmatrix}.
\end{eqnarray}
\begin{eqnarray}
&&\det(V_{BC}^{-+}) = \nonumber\\
&&\frac{1}{16} \left( (\text{W}_T \gamma_m - \gamma_c \text{W}_+)^2 G^2 + \alpha^2 \gamma_m \gamma_c \text{W}_T \text{W}_+ \right)^2 / \Delta^2, \nonumber\\
&&\det(G_{BC}^{-+}) = \frac{1}{4} \left(\text{W}_T - \gamma_c \gamma_+ G^2 (\text{W}_T + \text{W}_+) / \Delta \right)^2 , \nonumber\\
&&\det(B_{BC}^{-+}) = \frac{1}{4} \left(\text{W}_+ - \gamma_m \gamma_+ G^2 (\text{W}_T + \text{W}_+) / \Delta \right)^2 , \nonumber\\
&&\det(C_{BC}^{-+}) = -\frac{1}{4} \gamma_m^2 \gamma_c^2 G^2 \alpha^2 (\text{W}_T + \text{W}_+)^2 / \Delta^2, \nonumber\\
&&\quad\gamma_+ = \gamma_m +\gamma_c, \quad  \alpha^2 = \gamma_+^2 + (\omega_k +  A_k^T)^2, \nonumber\\ &&\quad\Delta = (-\gamma_+^2 G^2 + \alpha^2 \gamma_m \gamma_c).\nonumber
\end{eqnarray}

\begin{eqnarray}
\textbf{A}_{TB}^{++}=\begin{bmatrix}
-\gamma_m & A^T_k & 0 & 0\\
-A^T_k & -\gamma_m  & 0 & 0\\
0 & 0 & -\gamma_m  & A^B_k\\
0 & 0 & -A^B_k & -\gamma_m  
\end{bmatrix}.
\end{eqnarray}

\begin{eqnarray}
&&\det(V_{TB}^{++}) = \frac{1}{16} \text{W}_T^2 \text{W}_B^2, \nonumber\\
&&\det(G_{TB}^{++}) = \frac{1}{4} \text{W}_T^2, \nonumber\\
&&\det(B_{TB}^{++}) = \frac{1}{4} \text{W}_B^2, \nonumber\\
&&\det(C_{TB}^{++}) = 0,\nonumber\\
&&\eta = \frac{1}{2}\min(\text{W}_T,\text{W}_B) \geq \frac{1}{2}. \nonumber\\
\end{eqnarray}

\begin{eqnarray}
\textbf{A}_{TB}^{--}=\begin{bmatrix}
-\gamma_m & A^B_k & 0 & 0\\
-A^B_k & -\gamma_m  & 0 & 0\\
0 & 0 & -\gamma_m  & A^T_k\\
0 & 0 & -A^T_k & -\gamma_m  
\end{bmatrix}.
\end{eqnarray}

\begin{eqnarray}
&&\det(V_{TB}^{--}) = \frac{1}{16} \text{W}_T^2 \text{W}_B^2, \nonumber\\
&&\det(G_{TB}^{--}) = \frac{1}{4} \text{W}_B^2, \nonumber\\
&&\det(B_{TB}^{--}) = \frac{1}{4} \text{W}_T^2, \nonumber\\
&&\det(C_{TB}^{--}) = 0, \nonumber\\
&&\eta = \frac{1}{2}\min(\text{W}_T,\text{W}_B) \geq \frac{1}{2}. \nonumber\\
\end{eqnarray}

\begin{eqnarray}
\textbf{A}_{CC}^{+-}=\begin{bmatrix}
-\gamma_c & \omega_k & 0 & 0\\
-\omega_k & -\gamma_c & 0 & 0\\
0 & 0 & -\gamma_c & \omega_{-k}\\
0 & 0 & -\omega_{-k} & -\gamma_c 
\end{bmatrix}.
\end{eqnarray}
\begin{eqnarray}
&&\det(V_{CC}^{+ -}) = \frac{1}{16} \text{W}_+^2 \text{W}_-, \nonumber\\
&&\det(G_{CC}^{+ -}) = \frac{1}{4} \text{W}_+, \nonumber\\
&&\det(B_{CC}^{+ -}) = \frac{1}{4} \text{W}_-, \nonumber\\
&&\det(C_{CC}^{+ -}) = 0, \nonumber\\
&&\eta = \frac{1}{2}\min(\text{W}_+,\text{W}_-) \geq \frac{1}{2}. \nonumber\\
\end{eqnarray} 

The $\textbf{A}_\text{II}$-matrices

\begin{eqnarray}
\textbf{A}_{TC}^{++}=\begin{bmatrix}
-\gamma_m & A^T_k & 0 & -G\\
-A^T_k & -\gamma_m & G & 0\\
0 & -G & -\gamma_c & \omega_{k}\\
G & 0 & -\omega_{k} & -\gamma_c 
\end{bmatrix}.
\end{eqnarray}

\begin{eqnarray}
&&\det(V_{TC}^{++}) =  \nonumber\\
&&\frac{1}{16} \left( (\text{W}_T \gamma_m + \gamma_c \text{W}_+)^2 G^2 + \alpha^2 \gamma_m \gamma_c \text{W}_T \text{W}_+ \right)^2 / \Delta^2, \nonumber\\
&&\det(G_{TC}^{++}) = \frac{1}{4} \left( \text{W}_T - \gamma_c \gamma_+  G^2 (\text{W}_T - \text{W}_+) / \Delta \right)^2,\nonumber \\
&&\det(B_{TC}^{++}) = \frac{1}{4} \left( \text{W}_+ + \gamma_m \gamma_+  G^2 (\text{W}_T - \text{W}_+) / \Delta \right)^2,\nonumber \\
&&\det(C_{TC}^{++}) = \frac{1}{4} \gamma_m^2 \gamma_c^2 G^2 \alpha^2 (\text{W}_T - \text{W}_+)^2 / \Delta^2,\nonumber \\
&&\quad\gamma_+ = \gamma_m +\gamma_c, \quad  \alpha^2 = \gamma_+^2 + (\omega_k -  A_k^T)^2, \nonumber \\ &&\quad\Delta = \gamma_+^2 G^2 + \alpha^2 \gamma_m \gamma_c.\nonumber
\end{eqnarray}
\begin{eqnarray}
\textbf{A}_{TC}^{--}=\begin{bmatrix}
-\gamma_m & A^B_k & 0 & -G\\
-A^B_k & -\gamma_m & G & 0\\
0 & -G & -\gamma_c & \omega_{-k}\\
G & 0 & -\omega_{-k} & -\gamma_c 
\end{bmatrix}.
\end{eqnarray}

\begin{eqnarray}
&&\det(V_{TC}^{--}) = \nonumber\\
&&\frac{1}{16} \left( (\text{W}_B \gamma_m + \gamma_c \text{W}_-)^2 G^2 + \alpha^2 \gamma_m \gamma_c \text{W}_B \text{W}_- \right)^2 / \Delta^2, \nonumber\\
&&\det(G_{TC}^{--}) = \frac{1}{4} \left( \text{W}_B - \gamma_c \gamma_+  G^2 (\text{W}_B - \text{W}_-) / \Delta \right)^2,\nonumber \\
  &&\det(B_{TC}^{--}) = \frac{1}{4} \left( \text{W}_- + \gamma_m \gamma_+  G^2 (\text{W}_B - \text{W}_-) / \Delta \right)^2,\nonumber \\
&&\det(C_{TC}^{--}) = \frac{1}{4} \gamma_m^2 \gamma_c^2 G^2 \alpha^2 (\text{W}_B - \text{W}_-)^2 / \Delta^2, \nonumber\\
&&\quad\gamma_+ = \gamma_m +\gamma_c, \quad  \alpha^2 = \gamma_+^2 + (\omega_{- k} - A_k^B)^2, \nonumber\\&&\quad\Delta = \gamma_+^2 G^2 + \alpha^2 \gamma_m \gamma_c.\nonumber
\end{eqnarray}

\begin{eqnarray}
\textbf{A}_{BC}^{++}=\begin{bmatrix}
-\gamma_m & A^B_k & 0 & G\\
-A^B_k & -\gamma_m & -G & 0\\
0 & G & -\gamma_c & \omega_{k}\\
-G & 0 & -\omega_{k} & -\gamma_c 
\end{bmatrix}.
\end{eqnarray}

\begin{eqnarray}
&&\det(V_{BC}^{++}) = \nonumber\\
&&\frac{1}{16} \left( (\text{W}_B \gamma_m + \gamma_c \text{W}_+)^2 G^2 + \alpha^2 \gamma_m \gamma_c \text{W}_B \text{W}_+ \right)^2 / \Delta^2, \nonumber\\
	&&\det(G_{BC}^{++}) = \frac{1}{4} \left( \text{W}_B - \gamma_c \gamma_+  G^2 (\text{W}_B - \text{W}_+) / \Delta \right)^2,\nonumber \\
  &&\det(B_{BC}^{++}) = \frac{1}{4} \left( \text{W}_+ + \gamma_m \gamma_+  G^2 (\text{W}_B - \text{W}_+) / \Delta \right)^2,\nonumber \\
&&\det(C_{BC}^{++}) = \frac{1}{4} \gamma_m^2 \gamma_c^2 G^2 \alpha^2 (\text{W}_B - \text{W}_+)^2 / \Delta^2, \nonumber\\
&&\quad\gamma_+ = \gamma_m +\gamma_c, \quad  \alpha^2 = \gamma_+^2 + (\omega_k -  A_k^B)^2, \nonumber\\ &&\quad\Delta = \gamma_+^2 G^2 + \alpha^2 \gamma_m \gamma_c.\nonumber
\end{eqnarray}

\begin{eqnarray}
\textbf{A}_{BC}^{--}=\begin{bmatrix}
-\gamma_m & A^T_k & 0 & G\\
-A^T_k & -\gamma_m & -G & 0\\
0 & G & -\gamma_c & \omega_{-k}\\
-G & 0 & -\omega_{-k} & -\gamma_c 
\end{bmatrix}.
\end{eqnarray}

\begin{eqnarray}
&&\det(V_{BC}^{--}) = \nonumber\\
&&\frac{1}{16} \left( (\text{W}_T \gamma_m + \gamma_c \text{W}_-)^2 G^2 + \alpha^2 \gamma_m \gamma_c \text{W}_T \text{W}_- \right)^2 / \Delta^2, \nonumber\\
&&\det(G_{BC}^{--}) = \frac{1}{4} \left( \text{W}_T - \gamma_c \gamma_+  G^2 (\text{W}_T - \text{W}_-) / \Delta \right)^2,\nonumber \\
  &&\det(B_{BC}^{--}) = \frac{1}{4} \left( \text{W}_- + \gamma_m \gamma_+  G^2 (\text{W}_T - \text{W}_-) / \Delta \right)^2,\nonumber \\
&&\det(C_{BC}^{--}) = -\frac{1}{4} \gamma_m^2 \gamma_c^2 G^2 \alpha^2 (\text{W}_T - \text{W}_-)^2 / \Delta^2, \nonumber\\
&&\quad\gamma_+ = \gamma_m +\gamma_c, \quad  \alpha^2 = \gamma_+^2 + (\omega_{- k} -  A_k^T)^2, \nonumber\\ &&\quad\Delta = \gamma_+^2 G^2 + \alpha^2 \gamma_m \gamma_c.\nonumber
\end{eqnarray}

\section{The time-evolution of the covariance matrix.}

The time-evolution of the deviation $\delta\mathcal{X}$ from the stationary state is determined by the eigenvalues if the $\mathcal{Y}$ matrix. These eigenvalues are related to the characteristic polynomial of the reduced matrices.\\ 
For the $\textbf{A}_\text{I}$ matrix  the characteristic polynomial is
\begin{eqnarray}
 &&  P_\text{I}(z) = a_4z^4+a_3z^3+a_2z^2+a_1z+a_0, 
\end{eqnarray}
where
\begin{eqnarray}
 &&  a_4 = 1,\nonumber\\
 &&  a_3 = -2(a+b),\nonumber\\
 &&  a_2 = -2(e^2+f^2)+a^2+b^2+c^2+d^2+4ab,\\
 &&  a_1 = 2((a+b)(e^2+f^2)-a(b^2+d^2)-b(a^2+c^2)),\nonumber\\
 &&  a_0 = (e^2+f^2)^2-2(ab+cd)(e^2+f^2)+\nonumber\\
 &&(b^2+d^2)(a^2+c^2)).\nonumber
\end{eqnarray}
\\ 
The $\mathcal{Y}_\text{I}$ matrix, $\mathcal{Y}_\text{I}=\textbf{I}\otimes\textbf{A}_\text{I}+\textbf{A}_\text{I}\otimes\textbf{I}$ have four double degenerated complex eigenvalues
\begin{eqnarray}
&& z_{1,2}=(a+b)\pm i(c-d),\\
&& z_{3,4}=(a+b)\pm1/\sqrt{2}\sqrt{\Phi -\sqrt{\Phi^2+4(a-b)^2(c+d)^2}},\nonumber
\end{eqnarray}
with a real parts equal to $(a+b)$, a pair of double degenerated real eigenvalues
\begin{eqnarray}
&& z_{5,6}=(a+b)\pm\nonumber\\
&&1/\sqrt{2}\sqrt{\Phi +\sqrt{\Phi^2+4(a-b)^2(c+d)^2}},
\end{eqnarray}
where
\begin{eqnarray}
&& \Phi = 4(e^2+f^2)+(a-b)^2-(c+d)^2,\nonumber
\end{eqnarray}
and the remaining four eigenvalues are roots of polynomial $P_\text{I}(z/2)$. \\

\section{Symplectic spectrum and logarithmic negativity}

To calculate the logarithmic negativity, the reduced subsystem $\mathcal S$
must first be divided into two parties  \cite{PhysRevLett.93.220504}:
\begin{eqnarray}
 \mathcal S=\mathcal A\cup\mathcal B,\qquad \mathcal A\cap\mathcal B=\varnothing.
 \label{eq:bipartition}
\end{eqnarray}
Partial transposition with respect to party $\mathcal B$ is represented in
phase space by reversing the sign of every momentum quadrature belonging to
$\mathcal B$, while leaving all position quadratures unchanged:
\begin{eqnarray}
 \hat x_n\longrightarrow\hat x_n,\qquad\hat p_n\longrightarrow-\hat p_n,
 \qquad n\in\mathcal B.
 \label{eq:partial-transpose-action}
\end{eqnarray}
The partially transposed covariance matrix is
\begin{eqnarray}
 \mathcal{V}_{\mathcal S}^{\Gamma_{\mathcal B}}=\Lambda_{\mathcal B}\mathcal{V}_{\mathcal S}\Lambda_{\mathcal B}^{\mathrm T}=\Lambda_{\mathcal B}\mathcal{V}_{\mathcal S}\Lambda_{\mathcal B},
 \label{eq:partial-transposed-covariance}
\end{eqnarray}
where $\Lambda_{\mathcal B}=\Lambda_{\mathcal B}^{\mathrm T}
=\Lambda_{\mathcal B}^{-1}$ is diagonal. In the quadrature ordering it can be written as
\begin{eqnarray}
 \Lambda_{\mathcal B}
 =\bigoplus_{n=1}^{N_{\mathcal S}}L_n,
 \qquad
 L_n=
 \begin{cases}
  \operatorname{diag}(1,-1),&n\in\mathcal B,\\
  \mathbb I_2,&n\notin\mathcal B.
 \end{cases}
 \label{eq:lambda-general}
\end{eqnarray}
Let $N_{\mathcal S}$ be the number of modes contained in the reduced covariance
matrix $\mathcal{V}_{\mathcal S}$. Its symplectic form is
\begin{eqnarray} \label{eq:reduced-symplectic-form}
 &&\Omega_{N_{\mathcal S}} =\bigoplus_{n=1}^{N_{\mathcal S}}J, \quad  J=\begin{pmatrix}0&1\\-1&0\end{pmatrix}.
\end{eqnarray}
The partially transposed symplectic eigenvalues $\tilde\nu_j$ are obtained from
the eigenvalues of $i\Omega_{N_{\mathcal S}}
\mathcal{V}_{\mathcal S}^{\Gamma_{\mathcal B}}$. They occur in opposite pairs,
\begin{eqnarray}
&&\operatorname{Spec}\!\left( i\Omega_{N_{\mathcal S}}\mathcal{V}_{\mathcal S}^{\Gamma_{\mathcal B}}
 \right)=\{\pm\tilde\nu_1,\pm\tilde\nu_2,\ldots,\pm\tilde\nu_{N_{\mathcal S}}\},
 \label{eq:partial-transpose-spectrum}
\end{eqnarray}
for $\tilde\nu_j>0$. Here, $\operatorname{Spec}(M)$ denotes the set of eigenvalues of the matrix
$M$. Equivalently, $\tilde\nu_j$ are the positive absolute values of the
eigenvalues of $i\Omega_{N_{\mathcal S}}
\mathcal{V}_{\mathcal S}^{\Gamma_{\mathcal B}}$, with one value retained from each
$\pm$ pair. In the convention in which the vacuum variance is $1/2$, a Gaussian state is
non-positive under partial transposition when at least one partially
transposed symplectic eigenvalue satisfies
\begin{eqnarray}
 \tilde\nu_j<\frac{1}{2}.
 \label{eq:ppt-threshold}
\end{eqnarray}
The logarithmic negativity for the bipartition
$\mathcal A|\mathcal B$ is
\begin{eqnarray}
 E_N(\mathcal A|\mathcal B)
 =\sum_{j=1}^{N_{\mathcal S}}
  \max\!\left\{0,-\ln\!\left(2\tilde\nu_j\right)\right\}.
 \label{eq:multimode-log-negativity}
\end{eqnarray}
The index $j$ labels the symplectic eigenvalues of the partially transposed
covariance matrix; it does not directly label a physical layer, propagation
direction, or photon mode. For a $4\times4$, $8\times8$, or $12\times12$
covariance matrix, $j$ runs over two, four, or six symplectic eigenvalues,
respectively. It is essential to specify the bipartition for every reported value of
$E_N$. In particular, a logarithmic negativity cannot be assigned to the full
six-mode covariance matrix without stating which set of modes is partially
transposed. Examples of well-defined collective bipartitions are
\begin{eqnarray}
&& \{T_+,T_-\}\,|\,\{B_+,B_-\},\quad\{T_+,T_-\}\,|\,\{C_+,C_-\},
 \label{eq:collective-bipartitions}
\end{eqnarray}
and
\begin{eqnarray}
\{B_+,B_-\}\,|\,\{C_+,C_-\},
 \label{eq:collective-bipartitions22}
\end{eqnarray}
after the third subsystem has been traced out. Pairwise examples include
$T_+|B_-$, $T_-|B_+$, $T_+|C_-$, and $B_-|C_+$.
For a two-mode state ordered as
$\hat{\boldsymbol u}_{12}=(\hat x_1,\hat p_1,\hat x_2,\hat p_2)^{\mathrm T}$,
partial transposition with respect to the second mode is implemented by
\begin{eqnarray}
 \Lambda_2=\operatorname{diag}(1,1,1,-1).
 \label{eq:lambda-two-mode}
\end{eqnarray}
and problem reduces to the Eqs.(\ref{1entanglement helical weak}), (\ref{2entanglement helical weak}).

\section{Derivation of the drift matrix at strictly zero momentum}

At strictly zero momentum, the counterpropagating modes
with wave vectors \(+k\) and \(-k\) coincide. Therefore, the
finite-\(k\) twelve-dimensional problem cannot simply be evaluated
by setting \(k=0\), because this would count each zero-momentum mode
twice. Instead, one introduces the three independent bosonic modes
\[
\hat a_T\equiv \hat a_{0,T},\qquad
\hat a_B\equiv \hat a_{0,B},\qquad
\hat c\equiv \hat c_0 .
\]

At \(k=0\), the structure factors satisfy
\[
\gamma^{\mathrm{DM}}_0=0,\qquad
\gamma_0=6,\qquad
\eta_0=3.
\]
Consequently, the DMI-induced difference between the two layers
vanishes and
\[
A_0^T=A_0^B\equiv A_0,
\]
where
\begin{equation}
\begin{split}
A_0&=S\left(6J_2+\frac{D_y}{2}+D_z\right),\quad B_0=2\eta_0^*J_2S=6J_2S,\\
C&=-\frac{D_yS}{4}.
\end{split}
\end{equation}
In particular, \(B_0\) is real at zero momentum.

Using units in which \(\hbar=1\), the strictly uniform-mode
Hamiltonian is
\begin{equation}
\begin{split}
\hat H^{(0)}={}&
A_0\left(
\hat a_T^\dagger\hat a_T+
\hat a_B^\dagger\hat a_B
\right)
+C\sum_{\alpha=T,B}
\left(
\hat a_\alpha^2+\hat a_\alpha^{\dagger 2}
\right)\\
&+
B_0\left(
\hat a_T\hat a_B+
\hat a_T^\dagger\hat a_B^\dagger
\right)
+\omega_0\hat c^\dagger\hat c
+\hat V^{(0)} .
\end{split}
\label{eq:H0}
\end{equation}
where the zero-momentum magnon--photon interaction obtained from
Eq.~(10) reads
\begin{equation}
\begin{split}
\hat V^{(0)}={}&
G(\hat c-\hat c^\dagger)
   (\hat a_T-\hat a_T^\dagger)\\
&+
G(\hat c-\hat c^\dagger)
   (\hat a_B^\dagger-\hat a_B).
\end{split}
\label{eq:V0}
\end{equation}

We introduce the quadrature operators
\begin{equation}
\begin{split}
\hat x_\alpha&=
\frac{\hat a_\alpha+\hat a_\alpha^\dagger}{\sqrt{2}},\qquad
\hat p_\alpha=
\frac{\hat a_\alpha-\hat a_\alpha^\dagger}{i\sqrt{2}},
\qquad \alpha=T,B,\\
\hat x_c&=
\frac{\hat c+\hat c^\dagger}{\sqrt{2}},\qquad
\hat p_c=
\frac{\hat c-\hat c^\dagger}{i\sqrt{2}}.
\end{split}
\label{eq:quadratures0}
\end{equation}
The following identities are then useful:
\begin{equation}
\hat a_\alpha^\dagger\hat a_\alpha
=
\frac{1}{2}
\left(
\hat x_\alpha^2+\hat p_\alpha^2-1
\right),
\end{equation}
\begin{equation}
\hat a_\alpha^2+\hat a_\alpha^{\dagger 2}
=
\hat x_\alpha^2-\hat p_\alpha^2,
\end{equation}
\begin{equation}
\hat a_T\hat a_B+\hat a_T^\dagger\hat a_B^\dagger
=
\hat x_T\hat x_B-\hat p_T\hat p_B.
\end{equation}
Moreover, Eq.~\eqref{eq:V0} becomes
\begin{equation}
\hat V^{(0)}
=
2G\hat p_c\left(-\hat p_T+\hat p_B\right).
\label{eq:V0quadrature}
\end{equation}
Thus, apart from an irrelevant constant, the Hamiltonian can be
written as
\begin{equation}
\begin{split}
\hat H^{(0)}={}&
\frac{A_0+2C}{2}
\left(\hat x_T^2+\hat x_B^2\right)
+
\frac{A_0-2C}{2}
\left(\hat p_T^2+\hat p_B^2\right)\\
&+
B_0\left(
\hat x_T\hat x_B-\hat p_T\hat p_B
\right)
+
\frac{\omega_0}{2}
\left(
\hat x_c^2+\hat p_c^2
\right)\\
&+
2G\hat p_c\left(-\hat p_T+\hat p_B\right).
\end{split}
\label{eq:H0quadrature}
\end{equation}

The corresponding Heisenberg--Langevin equations are obtained from
\[
\dot{\hat a}_\alpha
=
-i[\hat a_\alpha,\hat H^{(0)}]
-\gamma_m\hat a_\alpha
+\sqrt{2\gamma_m}\,\hat a_\alpha^{\mathrm{in}},
\]
and
\[
\dot{\hat c}
=
-i[\hat c,\hat H^{(0)}]
-\gamma_c\hat c
+\sqrt{2\gamma_c}\,\hat c^{\mathrm{in}}.
\]
Equivalently, using
\begin{equation}
\dot{\hat x}_j=\frac{\partial \hat H^{(0)}}{\partial \hat p_j}
-\gamma_j\hat x_j+\sqrt{2\gamma_j}\,\hat x_j^{\mathrm{in}},
\end{equation}
\begin{equation}
\dot{\hat p}_j=-\frac{\partial \hat H^{(0)}}{\partial \hat x_j}
-\gamma_j\hat p_j+\sqrt{2\gamma_j}\,\hat p_j^{\mathrm{in}},
\end{equation}
one obtains:
\begin{equation}
\dot{\hat x}_T=
-\gamma_m\hat x_T
+(A_0-2C)\hat p_T
-B_0\hat p_B
-2G\hat p_c
+\sqrt{2\gamma_m}\,\hat x_T^{\mathrm{in}},
\end{equation}
\begin{equation}
\dot{\hat p}_T=
-(A_0+2C)\hat x_T
-\gamma_m\hat p_T
-B_0\hat x_B
+\sqrt{2\gamma_m}\,\hat p_T^{\mathrm{in}},
\end{equation}
\begin{equation}
\dot{\hat x}_B=
-B_0\hat p_T
-\gamma_m\hat x_B
+(A_0-2C)\hat p_B
+2G\hat p_c
+\sqrt{2\gamma_m}\,\hat x_B^{\mathrm{in}},
\end{equation}
\begin{equation}
\dot{\hat p}_B=
-B_0\hat x_T
-(A_0+2C)\hat x_B
-\gamma_m\hat p_B
+\sqrt{2\gamma_m}\,\hat p_B^{\mathrm{in}},
\end{equation}
and
\begin{equation}
\dot{\hat x}_c=
-2G\hat p_T
+2G\hat p_B
-\gamma_c\hat x_c
+\omega_0\hat p_c
+\sqrt{2\gamma_c}\,\hat x_c^{\mathrm{in}},
\end{equation}
\begin{equation}
\dot{\hat p}_c=
-\omega_0\hat x_c
-\gamma_c\hat p_c
+\sqrt{2\gamma_c}\,\hat p_c^{\mathrm{in}}.
\end{equation}

Introducing the phase-space and noise vectors
\begin{equation}
\hat{\boldsymbol u}_0=\left(\hat x_T,\hat p_T,\hat x_B,\hat p_B,\hat x_c,\hat p_c\right)^{T},
\end{equation}
\begin{widetext}
\begin{equation}
\hat{\boldsymbol n}_0=(\sqrt{2\gamma_m}\hat x_T^{\mathrm{in}},\sqrt{2\gamma_m}\hat p_T^{\mathrm{in}},\sqrt{2\gamma_m}\hat x_B^{\mathrm{in}},
\sqrt{2\gamma_m}\hat p_B^{\mathrm{in}},\sqrt{2\gamma_c}\hat x_c^{\mathrm{in}},\sqrt{2\gamma_c}\hat p_c^{\mathrm{in}})^{T},
\end{equation}
\end{widetext}
the Langevin equations take the matrix form
\begin{equation}
\dot{\hat{\boldsymbol u}}_0=\mathbf A^{(0)}\hat{\boldsymbol u}_0
+\hat{\boldsymbol n}_0,
\end{equation}
where
\begin{widetext}
\begin{equation}
\mathbf A^{(0)}
=
\begin{pmatrix}
-\gamma_m
& A_0-2C
& 0
& -B_0
& 0
& -2G
\\
-(A_0+2C)
& -\gamma_m
& -B_0
& 0
& 0
& 0
\\
0
& -B_0
& -\gamma_m
& A_0-2C
& 0
& 2G
\\
-B_0
& 0
& -(A_0+2C)
& -\gamma_m
& 0
& 0
\\
0
& -2G
& 0
& 2G
& -\gamma_c
& \omega_0
\\
0
& 0
& 0
& 0
& -\omega_0
& -\gamma_c
\end{pmatrix}.
\label{eq:drift-k0}
\end{equation}
\end{widetext}
This is precisely the zero-momentum drift matrix given in
Eq.~(B2).

\section{Conversion of drift matrix to the uniform-mode model}

In the uniform-mode limit, \(k=0\), the counterpropagating
sectors coincide and the system reduces to three bosonic modes:
the top-layer magnon, the bottom-layer magnon, and the cavity
photon. Using the quadrature ordering
\begin{eqnarray}
    \boldsymbol{u}_{0}
    =
    \left(
    x_{T},p_{T},
    x_{B},p_{B},
    x_{c},p_{c}
    \right)^{T},
\end{eqnarray}
we introduce the \(2\times2\) matrices
\begin{eqnarray}
    J=
    \begin{pmatrix}
        0 & 1\\
       -1 & 0
    \end{pmatrix},
    \qquad
    \sigma_{x}=
    \begin{pmatrix}
        0 & 1\\
        1 & 0
    \end{pmatrix},
    \qquad
    E=
    \begin{pmatrix}
        0 & 1\\
        0 & 0
    \end{pmatrix}.
\end{eqnarray}
The zero-momentum drift matrix given in Eq.~(B2) can then be
written in the compact block form
\begin{eqnarray}
    A_{\mathrm{W}}^{(0)}
    =
    \begin{pmatrix}
        D_{m}              & -B_{0}\sigma_{x} & -2GE\\
        -B_{0}\sigma_{x}   & D_{m}            &  2GE\\
        -2GE               & 2GE              & D_{c}
    \end{pmatrix},
    \label{eq:drift_block_k0}
\end{eqnarray}
where
\begin{eqnarray}
&&D_{m}=-\gamma_{m}I_{2}+A_{0}J-2C\sigma_{x},\\
&&D_{c}=-\gamma_{c}I_{2}+\omega_{0}J.\nonumber
\end{eqnarray}
This block structure can be compared with the drift matrix
introduced for a uniform-mode cavity-coupled antiferromagnet in
Ref.~\cite{PhysRevB.101.014419}, Eq.~(8). In the quadrature ordering
\(\left(X_{a},Y_{a},X_{b},Y_{b},X_{c},Y_{c}\right)^{T}\), that
matrix can be written as
\begin{eqnarray}
    \overline{M}_{\mathrm{F}}
    =
    \begin{pmatrix}
        D_{a}                  & -g_{ab}\sigma_{x}
                               & -g_{ac}\sigma_{x}\\
        -g_{ab}\sigma_{x}      & D_{b}
                               & g_{bc}J\\
        -g_{ac}\sigma_{x}      & g_{bc}J
                               & D_{c}^{\mathrm{F}}
    \end{pmatrix},
    \label{eq:ficek_block}
\end{eqnarray}
with
\begin{eqnarray}
    D_{\mu}
    =
    -\gamma_{\mu}I_{2}
    +\omega_{\mu}J,
    \qquad
    \mu=a,b,
\end{eqnarray}
and
\begin{eqnarray}
    D_{c}^{\mathrm{F}}
    =
    -\gamma_{c}I_{2}
    +\omega_{c}J.
\end{eqnarray}
In the symmetric zero-field limit, the correspondence between
the parameters of the two models is
\begin{eqnarray}
    \gamma_{a}=\gamma_{b}=\gamma_{m},
    \qquad
    \omega_{a}=\omega_{b}=A_{0},
    \qquad
    g_{ab}=B_{0},
\end{eqnarray}
together with
\begin{eqnarray}
    g_{ac}=g_{bc}=2G,
    \qquad
    \omega_{c}=\omega_{0}.
\end{eqnarray}
Thus, the two drift matrices possess the same three-mode
organization, the same damped-oscillator structure, and the same
anomalous antiferromagnetic magnon-pair block,
\begin{eqnarray}
    -g_{ab}\sigma_{x}
    \longleftrightarrow
    -B_{0}\sigma_{x}.
\end{eqnarray}
They also exhibit the same opposite-sign coupling of the cavity field to the two antiferromagnetic components. The matrices are structurally analogous, but they are not identical. In particular,
\begin{eqnarray}
    \sigma_{x}=E+E^{T},
    \qquad
    J=E-E^{T}.
\end{eqnarray}
Consequently, after setting \(g_{ac}=g_{bc}=2G\), the magnon--photon coupling blocks in Ref.~\cite{PhysRevB.101.014419} are
\begin{eqnarray}
    -2G\left(E+E^{T}\right),
    \qquad
    2G\left(E-E^{T}\right),
\end{eqnarray}
whereas the corresponding blocks in Eq.~\eqref{eq:drift_block_k0}
are
\begin{equation}
    -2GE,
    \qquad
    2GE.
\end{equation}
This difference can be seen more directly at the Hamiltonian level. For equal magnon--photon coupling strengths, the interaction used in Ref.~\cite{PhysRevB.101.014419} can be expressed as
\begin{eqnarray}
    H_{mc}^{\mathrm{F}}
    =
    2G\left[
        x_{c}\left(x_{T}+x_{B}\right)
        +
        p_{c}\left(-p_{T}+p_{B}\right)
    \right],
    \label{eq:ficek_interaction_quadratures}
\end{eqnarray}
whereas the \(k=0\) limit of the interaction in our model gives
\begin{eqnarray}
    H_{mc}^{\mathrm{W}}
    =
    2G\,p_{c}\left(-p_{T}+p_{B}\right).
    \label{eq:our_interaction_quadratures}
\end{eqnarray}
Our interaction therefore retains the same sign-alternating
\(p\)-quadrature channel, while the complementary
\(x_{c}(x_{T}+x_{B})\) channel is absent. This distinction is
consistent with the different cavity-field polarizations: the
model of Ref.~\cite{PhysRevB.101.014419} considers circularly polarized
light, whereas the present model employs a linearly polarized
field. In addition, the \(C\) term in \(D_{m}\) introduces local
quadrature anisotropy, or equivalently a single-mode squeezing
contribution, which is absent from the drift matrix of
Ref.~\cite{PhysRevB.101.014419}. Therefore, Eq.~(B2) should be regarded as
structurally analogous to the uniform-mode drift matrix of Ref.~\cite{PhysRevB.101.014419}.


\bibliography{bibliography}

\end{document}